\documentclass[aps,prx,twocolumn,superscriptaddress,nofootinbib,floatfix]{revtex4-2}
\usepackage{amsmath,amssymb,graphicx,bm}
\usepackage[colorlinks,allcolors=blue]{hyperref}
\hypersetup{pdftitle={Broadening of the Quantum Butterfly Front Near Maximal Chaos},pdfauthor={Shiyong Guo and Brian Swingle}}
\newcommand{\g}{\mathsf{g}}
\newcommand{\vB}{\mathsf{v}_B}
\newcommand{\vrel}{\mathsf{v}_{\rm rel}}
\newcommand{\diag}[1]{\vcenter{\hbox{\includegraphics[page=#1]{figures/sketches/diagrams_inline}}}}

\begin{document}
\raggedbottom
\title{Broadening of the Quantum Butterfly Front Near Maximal Chaos}
\author{Shiyong Guo}
\email{shiyongguo@brandeis.edu}
\affiliation{Department of Physics, Brandeis University, Waltham, Massachusetts 02453, USA}
\author{Brian Swingle}
\email{bswingle@brandeis.edu}
\affiliation{Department of Physics, Brandeis University, Waltham, Massachusetts 02453, USA}
\date{\today}

\begin{abstract}
A local perturbation in a chaotic many-body system spreads behind a butterfly front. In systems with a large number $N$
of local degrees of freedom the front has a fixed shape at leading order in $1/N$. In weakly chaotic systems it is
known to broaden diffusively at finite $N$, through branching at its leading edge. Near the chaos bound this process is
absent: the growth of the out-of-time-order correlator (OTOC) $F$ is coherent, and the term linear in $1-F$ cancels
from the squared commutator $C$. In one spatial dimension, we find that the leading finite-$N$ correction broadens the front diffusively. The OTOC is a superposition of translated copies of one
front, and in a chain what broadens it are interactions between pairs of the collective modes that mediate
scrambling. These occur at a uniform rate in a region of width $\propto\ln N$ between the two operators, which gives a front diffusion constant $D_f\propto(\ln N)/N$ with a coefficient fixed by a pair
coupling $\Gamma$. The edges of the region add a term of order $1/N$ without the logarithm. In
the large-$q$ SYK chain
we obtain $\Gamma$ in closed form and compute the edge term for heavy operators, which can exceed the logarithmic contribution at fixed $N$ close to the chaos bound.
 In a CFT$_2$ the vacuum sector does not broaden at any order in $1/c$, because the mode
that mediates scrambling moves with the front; in gravity this reflects the absence of propagating gravitons in three
dimensions. After a $T\bar T$ deformation the front meets stress fluctuations moving the other way, and in the sector
continued from the vacuum $D_f=\pi c\,\sigma_{T\bar T}^2T^3/6$, with $\sigma_{T\bar T}$ the coupling of the deformation, without a logarithm. The growth of $C/(1-F)^2$ ahead of
the front measures both the rate of broadening and $\Gamma$, a signature testable in a quantum simulation
of an SYK chain at moderately low temperature.
\end{abstract}
\maketitle

\begin{figure*}[t]
\centering
\includegraphics{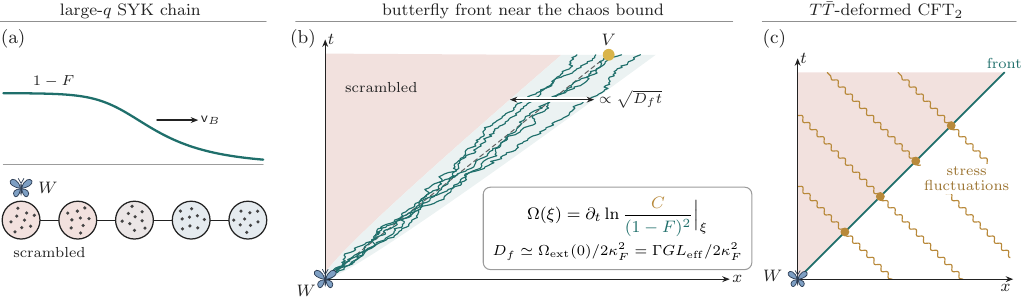}
\caption{Overview. A local perturbation $W$ scrambles a large-$N$ system inside a front that moves at the butterfly
velocity $\vB$ [(b), dashed]. Near the chaos bound the OTOC averages over translations of one front (thin lines: sample paths that illustrate the averaging kernel, not trajectories of a front), with variance
$2D_ft$ (band, exaggerated). The translations come from pair interactions of
scramblons in a strip between the operators, with a pair coupling $\Gamma$ computed in closed form in (a)~the large-$q$ SYK chain. The
variance is read off from the growth rate $\Omega$ of the ratio of the squared commutator $C$ (ochre) to the squared
amplitude $(1-F)^2$ (teal), measured ahead of the front and extrapolated linearly to it, $\xi=0$, Eq.~\eqref{eq:ratio}.
(c)~Broadening of another kind: in a $T\bar T$-deformed CFT$_2$ the front meets stress fluctuations moving the other
way, at relative speed $2$ for a weak deformation (dots), which shift all scramblons together and give no logarithm; in the undeformed theory
there is nothing to meet.}
\label{fig:overview}
\end{figure*}

\section{Introduction}
\label{sec:intro}
How a local perturbation spreads is a basic question about a chaotic many-body system. In the Heisenberg picture an
initially local operator $W(t)$ grows, and the region it has reached is bounded by a front that moves at the butterfly
velocity $\vB$~\cite{ShenkerStanford2014,RSS2015} [Fig.~\ref{fig:overview}(b)]. The front is seen in the out-of-time-order correlator (OTOC) $F(x,t)$ of $W(t)$ with a probe $V$ at distance $x$: with $F$ normalized to one where the perturbation has not arrived,
 $1-F$ grows as the front approaches and saturates behind it~\cite{KHN2018}. 
This paper concerns the structure of the front: its shape, and how its width changes with time. We focus on one-dimensional systems with many degrees of freedom near the chaos bound~\cite{MSS2016} and show that the front is broadened by quantum fluctuations.

To place this result in context, it is useful to distinguish three cases. The first, our main interest, is chaos at large $N$. When each site holds $N\gg1$ degrees of freedom, $1-F$
starts at order $1/N$ and grows exponentially, as $e^{\lambda_Lt}$. The local scrambling time is defined by $e^{\lambda_L t_*}/N \sim 1$, so $t_*\simeq\lambda_L^{-1}\ln N$. In this case, the front is a traveling wave of fixed shape at leading order in $1/N$. The MSS chaos bound states that $\lambda_L\le2\pi T$ at temperature
$T$~\cite{MSS2016}, and in holographic theories, which saturate the chaos bound, the wave is a gravitational
shock~\cite{ShenkerStanford2014,RSS2015}. The opposite extreme is a random unitary circuit with a few degrees of freedom
per site evolving effectively at infinite temperature. It has no regime of exponential growth, and the front of the circuit-averaged OTOC broadens diffusively in one
dimension, as $\sqrt t$, and maps onto a growth problem in the Kardar--Parisi--Zhang (KPZ) class in higher
dimensions~\cite{NVH2018,vKRPS2018,KPZ1986}. Between the two are large-$N$ chains at high temperature, or with couplings
that fluctuate in time. There the wave obeys a Fisher--Kolmogorov--Petrovsky--Piskunov (FKPP) equation, and corrections
in $1/N$ act as a multiplicative noise~\cite{AFI2016,XuSwingle2019,ZGXCS2023,CJY2026,XuSwingle2024,ZBQ2025}: the front has a fixed shape at infinite $N$
and broadens diffusively at finite $N$, as in the random circuit. In the language of population waves, such a front is pulled by its leading edge, where the perturbation has reached only a few of the $N$ degrees of freedom of a site, and its position performs a random walk with diffusion constant $D_f\propto(\ln N)^{-3}$~\cite{BDMM2006,vanSaarloos2003,Panja2004}; the same cutoff at the tip shifts its velocity~\cite{BrunetDerrida1997}. Population waves whose speed is set behind the leading edge, called pushed, have $D_f\propto1/N$ or a power of $N$ in between~\cite{RCEvS2002,MSK2011,BHK2018}. 

The central question we address is, do theories in one spatial dimension with OTOCs controlled by the chaos bound also exhibit diffusive broadening of the butterfly front at large but finite $N$? Our main result is that they do: interactions between pairs of the collective modes that mediate scrambling broaden the front, with front diffusion constant $D_f\propto(\ln N)/N$ in a chain [Eq.~\eqref{eq:main}]. 

This result is physically sensible based on the following picture. A front that moves steadily can be translated at no cost, so its position is a collective coordinate without a restoring force~\cite{RCEvS2002}. Fluctuations that are local in space and have a short memory in time
kick this coordinate at a steady rate, and independent kicks add up to a random walk. One therefore expects a front to
broaden diffusively quite generally, and the question is how large the diffusion constant is. We also emphasize that the noise in this picture is the effect of the quantum fluctuations, physically that the Heisenberg operator is a superposition of many operator strings. This physical picture can be formulated as an ansatz for the OTOC at large but finite $N$: with $F_0$ its leading large-$N$ form,
\begin{gather*}
F(x,t)\simeq\int\!dX\,p_t(X)\,F_0(x-X,t),\\
{\rm Var}\,X={\rm const}+2D_ft ,
\end{gather*}
Here $p_t$ is a normalized kernel, and the growth rate of its variance defines the front diffusion constant $D_f$ [Eq.~\eqref{eq:smear}]. In effect, the OTOC is an average over sharp fronts at different positions, which together make up a broadened front. This ansatz has been derived for the third case, FKPP-type OTOCs, described above, and it maps onto so-called pulled fronts in population dynamics. However, it was not understood how to obtain such a formulation for fronts whose growth is capped by the chaos bound.

The problem is an obstacle related to the chaos bound. In a pulled front the kicks come from branching at the leading
edge, and the quantity that counts branching is the squared commutator $C$. At infinite temperature, $C$ carries the same  information as $F$, since $C=2(1-{\rm
Re}\,F)$ for unitary $W$ and $V$. However, the finite temperature versions of the two differ in where the operators sit on the
thermal circle [Fig.~\ref{fig:relation}(a)], and a term of $1-F$ that grows as $e^{\lambda t}$ enters $C$ with the
weight $\cos(\lambda/4T)$, which vanishes at $\lambda=2\pi T$. Growth at the bound is in this sense coherent: at first
order it changes the phase of the state that the two operators create and not the probability of leaving it; in
terms of operator size this phase is the size winding of Refs.~\cite{Brown2019,Nezami2021,ZGZ2024}. The
squared commutator then loses its leading exponential growth~\cite{ShenkerStanford2015,BlakeLiu2021}, which Blake and
Liu interpreted as the absence of branching~\cite{BlakeLiu2021}. Further results point the same way. Stanford,
Vardhan and Yao (SVY) studied the large-$q$ Sachdev--Ye--Kitaev (SYK)~\cite{SachdevYe1993,Kitaev2015,MaldacenaStanford2016} chain, which behaves as a Brownian chain at high
temperature and approaches the chaos bound on cooling, and found that at low temperature the loop diagrams that generate the
FKPP noise cancel. They described scrambling in this regime as coherent, an amplitude and not a probability, concluded
that the classical stochastic picture of the front should not apply, and asked what picture replaces
it~\cite{SVY2023}. Shenker and Stanford estimated the inelastic production of gravitons in the collision
of shocks to be suppressed by $G_N\propto1/N$~\cite{ShenkerStanford2015}. Nor is coherent growth confined to the bound
itself: in a range of temperatures the OTOC at a fixed position ahead of the front grows at exactly $2\pi T$, although
the Lyapunov exponent of the homogeneous system is smaller~\cite{MezeiSarosi2020,CMS2021}. So the question again is what, if anything,
broadens a front whose scrambling is coherent, and how fast? We answer this for systems in one spatial dimension; our logic should be relevant in higher dimensions as well, but the problem is sufficiently different that we leave it for future work  (Sec.~\ref{sec:discussion}).

The answer depends on how the front is selected. In a chain the modes that mediate scrambling grow at a rate
$\lambda_L(p)$ that depends on their momentum. The leading edge of a front decays in space as $e^{-\kappa x}$, and it
grows at the continuation $\Lambda(\kappa)=\lambda_L(i\kappa)$ of this rate to imaginary momentum, which exceeds the
homogeneous exponent $\lambda_L(0)$. If the leading edge grows below $2\pi T$, the front is pulled and is expected
to behave as in the noisy FKPP equation. As the chaos bound is approached, the growth rate that a pulled front would
need at its leading edge exceeds $2\pi T$; the bound caps it, and at late times the front is carried instead by a pole of the OTOC that grows at exactly $2\pi T$,
which is the coherent growth ahead of the front described above~\cite{MezeiSarosi2020,CMS2021}. This can happen while
$\lambda_L(0)$ is still well below $2\pi T$. Ahead of such a pole-dominated front there are two sources of incoherent
scrambling: modes below the bound, inherited from the region behind the front, and the coherent growth itself, at
second order. Where the first dominates, the front is semi-pushed in the sense of population waves. Its noise is then
dominated by rare events far ahead of it, each of which shifts the front by about its own width, and an estimate
borrowed from population waves gives a $D_f$ that is a power of $N$ between $N^0$ and $N^{-1}$. Where the second
dominates, which includes the approach to the bound, the noise is of a new kind. It is spread over the whole region
between the two operators rather than concentrated at the tip, and this is what makes it computable at first order in
$1/N$ (Sec.~\ref{sec:discussion}). We call this class of fronts marginal, and it is the subject of this paper. Which
class a front belongs to is fixed by $\Lambda(\kappa)$ alone (Sec.~\ref{sec:diagnostic} and Fig.~\ref{fig:classes}).

In the marginal class the front broadens diffusively at first order in $1/N$, by a process of second order in the
coherent growth
(Fig.~\ref{fig:overview}). At large $N$ scrambling is mediated by a collective mode, the scramblon, whose exchange between
$W$ and $V$ makes $1-F$ grow~\cite{GKZ2022,SVY2023,KitaevSuh2018}. When the leading edge of the front grows at $2\pi T$,
the OTOC is a superposition of translated copies of one profile, so the picture of a collective coordinate applies
literally, and it remains to find what kicks it. A single scramblon cannot, because it is coherent, and in this class
the incoherent scrambling inherited from behind the front decays too fast to compete. The first scramblon process
that can is one in which two scramblons emitted by $W$ turn into two scramblons absorbed by $V$; we call it a pair
interaction. It is the lowest process by which coherent growth produces incoherent scrambling. A pair interaction has the
same weight wherever it takes place between the region that $W$ has already scrambled and the region that $V$, evolved
backwards, has scrambled. At a given time this is a strip whose width is the distance $L\simeq\ln N/\kappa_F$ that the
front travels in a scrambling time, with $\kappa_F$ the decay rate of $1-F$ ahead of the front. We find
\begin{equation}
D_f=\frac{\Gamma G}{2\kappa_F^{2}}\,L_{\rm eff},\qquad L_{\rm eff}=L+\ell_W+\ell_V ,
\label{eq:main}
\end{equation}
where $G\propto1/N$ is the strength of a single scramblon exchange, $\Gamma G$ is the weight per unit area of the
strip (a length times a time) of a pair interaction, and $\ell_W$ and $\ell_V$ are corrections from the two edges of the
strip, where the scrambling by $W$ and by $V$ saturates. (These edges are not the leading edge of the front: one of
them is the front itself, and the other lies a distance $L$ ahead of it.) The interior term broadens the whole
profile. The edge terms are computed for the rate of Eq.~\eqref{eq:ratio} below; for heavy operators they broaden the profile in the same way, as we derive on the side of $W$ and as follows on the side of $V$ by the symmetry between the operators (Sec.~\ref{sec:syk-max}). Equation~\eqref{eq:main} is the contribution of pair interactions; other sources of noise, such as the second kind of fluctuation below, can add further corrections.

Equation~\eqref{eq:main} has three consequences. First, at large enough $N$ the interior of the strip dominates and
$D_f\simeq\Gamma G\ln(1/G)/2\kappa_F^3\propto(\ln N)/N$: the logarithm is the width of the strip, and the microscopic
theory enters its coefficient only through the pair coupling $\Gamma$. This holds wherever
$\Gamma\neq0$, away from the boundary with the semi-pushed class, where $\Gamma$ diverges; in population waves the same scaling occurs only at the boundary between two
classes~\cite{KMS2020}. A holographic two-dimensional conformal field theory (CFT$_2$), maximally chaotic at every
momentum and with a front on the light cone, is a limiting case of the marginal class, with no pair coupling in its
vacuum sector (Sec.~\ref{sec:cft}). Second, the edges add a term of order $1/N$ without the logarithm to the growth
rate of $C/(1-F)^2$ from which $D_f$ is read off [Eq.~\eqref{eq:ratio} below], and this term need not be small. In the SYK chain close to the bound the interior is the small remainder
of a cancellation, and the edges exceed it unless $\ln N\gg0.5/[1-\lambda_L(0)/2\pi T]$. Third, there is a second kind
of fluctuation, one that shifts all the scramblons together, as after a $T\bar T$ deformation of the CFT$_2$. It also
gives $D_f\propto1/N$ without the logarithm. All of this is of first order in the accumulated variance, valid while
the broadening is smaller than the width $1/\kappa_F$ of the front, and diffusion at later times assumes that pair
interactions at different places act independently. Section~\ref{sec:checks} recaps what is derived and what is
assumed.

The diffusion constant, and with it the pair coupling, can be read off from the OTOC $F$ and the squared commutator $C$
far ahead of the front, where the amplitude $1-F$ is small and $C$ starts at its square; that term is present
at leading order in $1/N$ and fixes a constant value of the ratio $C/(1-F)^2$. The signal is a correction to this ratio
of relative order $1/N$ that grows with time: pair interactions raise $C$ relative to $(1-F)^2$, and because the front
is made of translated copies the same coefficient sets the smearing of the whole front. With $\xi$ the distance ahead
of the front, measured from the point where the single-scramblon exchange equals one,
\begin{equation}
\Omega(\xi)\equiv\frac{\partial}{\partial t}\ln\frac{C}{(1-F)^2}\bigg|_{\xi},\qquad
D_f\simeq\frac{\Omega_{\rm ext}(0)}{2\kappa_F^2},
\label{eq:ratio}
\end{equation}
where $\Omega_{\rm ext}(0)$ is the rate measured well ahead of the front (Sec.~\ref{sec:applies}) and extrapolated linearly to the front; the slope
of the rate in $\xi$ is $\Gamma G$. For the interior of the strip this relation follows at first order; for the edges
it identifies the tail with the profile, which holds for heavy operators (Sec.~\ref{sec:syk-max}) and which the profile test of Sec.~\ref{sec:discussion} checks directly. A
fluctuation common to all the scramblons gives a rate independent of $\xi$.

The physical picture just sketched is made concrete in two models defined in Sec.~\ref{sec:setting}. The first, a large-$q$ SYK chain, is the controlled example: at large $N$
it is described by a classical equation for a collective field, which we solve with the operators as sources. Its front
is already marginal when the Lyapunov exponent of the homogeneous chain is well below $2\pi T$. The pair coupling
$\Gamma$ follows in closed form. A solution with one operator as a source of full strength gives the density of pair
interactions across the front of that operator, and with it one edge of the strip; the other edge follows from the
symmetry between the operators when both are heavy. At the bound, where the
scramblon becomes a reparametrization of time at each site, the edges follow in closed form. The second, the holographic CFT$_2$, shows the other kind of fluctuation. In its vacuum sector the mode that mediates scrambling moves
with the front, the front meets nothing it couples to as it advances, and it does not broaden. After a $T\bar T$ deformation the
front couples to stress fluctuations moving the other way; they shift all the scramblons together, and $D_f\propto1/c$
without a logarithm. In the dual gravity in three dimensions the first statement reflects the absence of propagating
gravitons (Sec.~\ref{sec:cft}).

Finally, before proceeding with the analysis, we comment on the relation to prior work. The first-order cancellation of the growth at $2\pi T$ in $C$ and the
elastic eikonal structure at maximal chaos were found in Refs.~\cite{ShenkerStanford2015,BlakeLiu2021},
and the cancellation in the SYK chain at finite temperature in Ref.~\cite[App.~G]{GP2026}; the split of $C$
into elastic and inelastic parts is an identity; the representation of the OTOC by scramblons is that of
Ref.~\cite{GKZ2022}, and its effective description in the SYK chain that of Ref.~\cite{CHMS2023}. Our starting point is the work of SVY~\cite{SVY2023}, who found the cancellation at low temperature, the incoherent remainder that we
call the background part, the pair diagram and the strip to which saturation confines it, and expected a broadening of
order $\sqrt{t/N}$; Sec.~\ref{sec:svy} says what we take from them and what we add. The broadening of
the light-cone fronts of a quench by irrelevant perturbations of a CFT$_2$ (there the $T^2$ and $\bar T^2$
terms)~\cite{Cardy2016} and thermal transport in
$T\bar T$-deformed theories~\cite{MPY2021a,MPY2021b} were studied before. New in this paper are the mechanism and the
marginal class it defines; Eq.~\eqref{eq:main}, whose logarithm is the width of the strip; the relation~\eqref{eq:ratio};
in the large-$q$ SYK chain, the pair coupling, the edge of the strip on the side of one operator, and their closed
forms at the bound; and, in the CFT$_2$, the absence of broadening in the vacuum sector and the diffusion constant
after a $T\bar T$ deformation.

Section~\ref{sec:setting} defines the correlators and the two models. Section~\ref{sec:born} describes the front at leading order and the classes of fronts, and
Sec.~\ref{sec:noise} derives Eqs.~\eqref{eq:main} and~\eqref{eq:ratio}. Section~\ref{sec:syk}
computes the broadening in the SYK chain, and Sec.~\ref{sec:cft} treats the CFT$_2$, its $T\bar T$ deformation and
their interpretation in gravity. Section~\ref{sec:discussion} summarizes the assumptions and results, and discusses some open questions. Derivations are in the appendices.

\section{Models and observables}
\label{sec:setting}
We consider systems in one spatial dimension with many degrees of freedom at each point, in the thermal state
$\rho_\beta=e^{-\beta H}/Z$ at temperature $T=1/\beta$. This section defines the two correlators we use and the two
models in which we compute: the large-$q$ SYK chain, the controlled example of Sec.~\ref{sec:syk}, and a two-dimensional
conformal field theory with its $T\bar T$ deformation, treated in Sec.~\ref{sec:cft}. The argument of
Secs.~\ref{sec:born} and~\ref{sec:noise}, which lie between, is general.

\subsection{Correlators}
\label{sec:observables}
\begin{figure*}[t]
\centering
\includegraphics{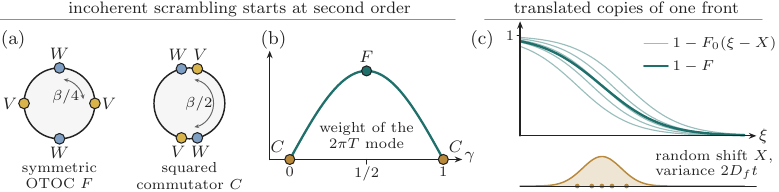}
\caption{Two properties of a pole-dominated front. (a)~Operators on the thermal circle: quarter spacing in the
symmetric OTOC $F$, each $V$ next to a $W$ in the squared commutator $C$. (b)~Weight $\propto\sin(\pi\gamma)$ of a mode
growing at $2\pi T$ as the $V$ insertions are moved along the thermal circle, from quarter spacing in $F$
($\gamma=\frac12$) to the positions next to a $W$ in the two orderings that make up $C$ ($\gamma=0,1$)
(Appendix~\ref{app:criterion}); in $C$ the mode is a pure phase, so incoherent scrambling starts at the square of the
coherent amplitude. (c)~The pole makes $F$ a superposition of translated copies of one front, so noise acts as a random
translation $X$ of the leading-order front $F_0$ (thin lines: quantiles of $X$) and smears the observed front [thick
line, Eq.~\eqref{eq:smear} with $2D_ft=0.5\,\kappa_F^{-2}$].}
\label{fig:relation}
\end{figure*}

Let $W$ and $V$ be local operators a distance $x$ apart. The symmetrically regularized OTOC is~\cite{MSS2016}
\begin{equation}
F={\rm Tr}[\rho_\beta^{1/4}V\rho_\beta^{1/4}W(t)\rho_\beta^{1/4}V\rho_\beta^{1/4}W(t)],
\label{eq:Fdef}
\end{equation}
divided by its disconnected value
\begin{equation}
\langle WW\rangle_{\beta/2}\,\langle VV\rangle_{\beta/2},\qquad
\langle AA\rangle_{\beta/2}\equiv{\rm Tr}\big[\rho_\beta^{1/2}A\,\rho_\beta^{1/2}A\big],
\label{eq:disc}
\end{equation}
the product of the two-point functions of $W$ and of $V$, each pair half a thermal circle apart as in
Eq.~\eqref{eq:Fdef}. This value is a constant, independent of $t$ and $x$, so $F\simeq1$ before the perturbation
reaches the probe, and $1-F$ measures scrambling. The squared commutator is
\begin{equation}
C={\rm Tr}\big(\rho_\beta^{1/2}[W(t),V]^\dagger\rho_\beta^{1/2}[W(t),V]\big),
\label{eq:Cdef}
\end{equation}
with each of its four terms divided by the same constant~\eqref{eq:disc}: in each term the two $W$'s, and the two
$V$'s, are again half a thermal circle apart. We take $W$ and $V$ Hermitian and commuting at $t=0$. Expanding the
commutators,
\begin{equation}
C=2F_d-F_+-F_-,
\label{eq:Cexpand}
\end{equation}
where, with $W=W(t)$ and each correlator divided by the constant~\eqref{eq:disc},
\begin{gather*}
F_d={\rm Tr}\big[\rho_\beta^{1/2}VW\rho_\beta^{1/2}WV\big],\\
F_+={\rm Tr}\big[\rho_\beta^{1/2}VW\rho_\beta^{1/2}VW\big],\qquad F_-=F_+^* .
\end{gather*}
The correlator $F_d$ is time ordered and does not grow. The orderings $F_\pm$ are out of time order, like $F$, but in
them each $V$ sits next to a $W$, whereas in $F$ the four operators are a quarter of the thermal circle apart
[Fig.~\ref{fig:relation}(a)]. The two are related by a continuation in time, $F_\pm(t)=F(t\mp
i\beta/4)$~\cite{MSS2016}, so a term that grows as $e^{\lambda t}$ enters them with different weights, and $C$ is not
$2(1-F)$ (Sec.~\ref{sec:bornrule}). The ratio $C/(1-F)^2$ of Eq.~\eqref{eq:ratio} compares the two. The front diffusion
constant $D_f$ is defined through $F$, as in the Introduction: $2D_f$ is the rate at which the variance of the kernel
that smears the leading large-$N$ form $F_0$ grows [Eq.~\eqref{eq:smear}]. The time-ordered $F_d$ is not exactly one: it
contains a connected part of order $G$ that does not grow, the response of $V$ to the energy that $W$ injects. It
cancels from $C$ at first order (Sec.~\ref{sec:bornrule}), and its effect on the ratio is of relative order $G/(1-F)$,
negligible in the window $G\ll1-F\ll1$ in which the ratio is read.

\subsection{The large-\texorpdfstring{$q$}{q} SYK chain}
\label{sec:chain-def}
The chain~\cite{GQS2017,SVY2023}, one of a family of SYK lattices in which chaos and energy transport have been
studied~\cite{GLQ2017,GGS2019}, has sites $x$ with lattice spacing one. Each site carries $N$ Majorana fermions $\psi_{i,x}$, and the Hamiltonian couples $q$ of them at a time, within a site
and between neighboring sites,
\begin{equation}
H=i^{q/2}\sum_x\Big[\sum_{I}J^{(x)}_{I}\,\Psi_{I,x}+\sum_{I',I''}K^{(x)}_{I'I''}\,\Psi_{I',x}\Psi_{I'',x+1}\Big],
\label{eq:H}
\end{equation}
where $\Psi_{I,x}=\psi_{i_1,x}\cdots\psi_{i_n,x}$ is the product of the fermions of site $x$ in the ordered set $I$, of
$n=q$ elements in the first term and $q/2$ in the second. The couplings $J$ and $K$ are independent Gaussian variables
of zero mean, with variances
\begin{equation}
\begin{split}
\overline{\big(J^{(x)}_{I}\big)^2}&=(1-a)\,\frac{2^{q-1}(q-1)!}{q\,N^{q-1}}\,\mathcal J^2,\\
\overline{\big(K^{(x)}_{I'I''}\big)^2}&=a\,\frac{2^{q-2}\,(q/2)!\,(q/2-1)!}{q\,N^{q-1}}\,\mathcal J^2 .
\end{split}
\label{eq:variances}
\end{equation}
Of the squared coupling $\mathcal J^2$ of the large-$q$ limit, a fraction $1-a$ thus acts within a site and a fraction
$a\in(0,1]$ between neighbors. At $a=0$ each site is the large-$q$ SYK model in the
normalization of Ref.~\cite{MaldacenaStanford2016}, in which $\overline{J_I^2}=J^2(q-1)!/N^{q-1}$ with
$\mathcal J^2=qJ^2/2^{q-1}$. Reference~\cite{SVY2023} writes this Hamiltonian for couplings that fluctuate in time
[their Eqs.~(3.2)--(3.5)]; for fixed couplings it gives the action [their Eq.~(4.1)], which is our
Eq.~\eqref{eq:action} with their $\lambda$ our $G$.

After the average over the couplings, the two-point function of the fermions at site $x$ is $\tfrac12{\rm
sgn}(\tau_{12})\,[e^{g_x(\tau_1,\tau_2)}/\mathcal J^2]^{1/q}$, which defines a field $g_x$ of two times. At large $q$,
with
\begin{equation}
G\equiv\frac{2q^2}{N}\ll1 ,
\label{eq:G}
\end{equation}
this field is classical: its action is $1/G$ times a function of $g$ alone [Eq.~\eqref{eq:action}], so that $G$ plays
the role of $\hbar$, and the corrections in $1/N$ of this paper are corrections in $G$. In real time the two arguments
of $g_x$ lie on two folds of the time contour (Appendix~\ref{app:coef-rule}). With $t_a$ and $t_b$ the times on the two
folds, the equation of motion is
\begin{equation}
\partial_{t_a}\partial_{t_b}g_x=2(1-a)\,e^{g_x}+a\big[e^{(g_x+g_{x+1})/2}+e^{(g_x+g_{x-1})/2}\big].
\label{eq:eom}
\end{equation}
It is local in the two times, which is what allows it to be solved with the operators as sources
(Sec.~\ref{sec:syk}). Its thermal solution is the same at every site,
\begin{equation}
e^{\g}=\frac{(\pi v/\beta)^2}{\cosh^2[\pi v(t_a-t_b)/\beta]},\qquad \beta\mathcal J=\frac{\pi v}{\cos(\pi v/2)} ,
\label{eq:thermal}
\end{equation}
where $v\in(0,1)$ is the standard parameter of the large-$q$ model. It is not a velocity (velocities are set in sans
serif, as in $\vB$), and it increases from $0$ to $1$ on cooling. The fluctuation $h_x=g_x-\g$ is the scramblon field.
Linearizing Eq.~\eqref{eq:eom} gives modes $e^{ipx+\lambda_L(p)t}$ that grow in $t=(t_a+t_b)/2$ with the
momentum-dependent Lyapunov exponent~\cite{SVY2023,CHMS2023}
\begin{equation}
\lambda_L(p)=2\pi vT\left[\sqrt{\tfrac94-a(1-\cos p)}-\tfrac12\right],
\label{eq:syk}
\end{equation}
so that $\lambda_L(0)=2\pi vT$ approaches the chaos bound as $v\to1$. We write $\Lambda(\kappa)\equiv\lambda_L(i\kappa)$
for its continuation to imaginary momentum, which governs profiles that decay as $e^{-\kappa x}$.

We take $W$ at site $0$ and $V$ at site $x$ to be Hermitian products of $p_W$ and $p_V$ fermions, with $p_W$ and
$p_V$ even so that the two operators commute at $t=0$, and with dimensions $\Delta_{W,V}=p_{W,V}/q$. Two insertions of such an operator on the contour multiply the weight of a configuration by
$e^{\Delta g}$ at the two points, so the operators are sources for the collective field. We call an operator heavy if
$\Delta\gg1$; the amplitude with which it emits scramblons then does not fluctuate, and it acts as a classical source.
For the chain we quote results in units $2\pi T=1$, so that $\vB=1/\kappa_F$; elsewhere $\beta$ is explicit.

\subsection{CFT\texorpdfstring{$_2$}{2} and its \texorpdfstring{$T\bar T$}{TTbar} deformation}
\label{sec:cft-def}
The second model is a conformal field theory on a line, with central charge $c\gg1$; here $1/c$ plays the role of $G$.
We take $W$ and $V$ to be primary operators of dimensions $\Delta_{W,V}\ll c$ and keep the vacuum Virasoro block of
their four-point function, the approximation appropriate to a holographic CFT~\cite{RobertsStanford2015}. In this
sector scrambling is mediated by the exchange of the stress tensor. The OTOC grows at $2\pi T$, and a right-moving front
travels at the speed of light, so that $\vB=1$ and $\kappa_F=2\pi T$. The $T\bar T$
deformation~\cite{Zamolodchikov2004,SmirnovZamolodchikov2017,CNST2016} adds to the action the composite operator
$T\bar T$ with a coefficient $\sigma_{T\bar T}$ of dimension length squared. The deformed theory is solvable: its energy
levels on a circle are known functions of the undeformed ones [Eq.~\eqref{eq:ttbar-spectrum}], and a signal that moves
in one direction travels at a speed set by the energy density moving in the other~\cite{MPY2021a,MPY2021b}. The two
theories are used for what they show about relative motion. In the undeformed theory the mode that mediates scrambling
moves with the front; in the deformed theory the front meets modes that move against it. Our results for the
deformed theory hold in one sector of its states, specified in Sec.~\ref{sec:cft-ttbar}.

\section{The leading-order front}
\label{sec:born}
This section and the next are general. They are written in the notation of a chain, with a scramblon coupling
$G\propto1/N$ and a Lyapunov exponent $\lambda_L(p)$ that depends on momentum, and assume that scrambling is mediated by
a single collective mode; the SYK chain serves as the example.

\subsection{Pole-dominated fronts}
\label{sec:coherent}
The scramblon propagator is of order $G$ and its self-interactions are of order
$1/G$~\cite{GKZ2022,SVY2023,KitaevSuh2018}. Exchanges of any number of scramblons between $W$ and $V$ resum into the
scramblon representation~\cite{GKZ2022},
\begin{equation}
F=\int dy\,P(y)\,e^{-yz},
\label{eq:scramblon}
\end{equation}
where $z(x,t)$ is the exchange of a single scramblon between the positions of $W$ and $V$, and $y\ge0$, distributed
with $P(y)\ge0$ (true in the examples of this paper, an assumption in general), is the product of the amplitudes with which $W$ emits and $V$ absorbs a scramblon. The term with $k$
scramblons is $\propto\langle y^k\rangle z^k$, with $\langle\cdot\rangle$ the average over $P$. This is the form of the
shock-wave calculation~\cite{ShenkerStanford2015}, in which the particles created by $W$ and $V$ carry momenta
distributed according to their wave functions and scatter with an eikonal phase proportional to the product of the two
momenta: $y$ is that product, and $P$ its distribution. In diagrams each scramblon is a line from $W$ to $V$, and at an
interaction we distinguish the lines that arrive from $W$ from the lines that leave towards $V$.

Before saturation, $z\ll1$, the OTOC is governed by the exchange of a single scramblon,
\begin{equation}
1-F\simeq\langle y\rangle z,\qquad z(x,t)\propto G\!\int\!dp\,\frac{e^{ipx+\lambda_L(p)t}}{\cos[\beta\lambda_L(p)/4]},
\label{eq:single}
\end{equation}
up to a factor that is smooth in $p$~\cite{GuKitaev2019}. At late
times the integral over $p$ is dominated in one of two ways. A saddle point gives an ordinary traveling wave, whose
leading edge grows at a rate below $2\pi T$. The alternative is the zero of the cosine at the imaginary momentum
$p=i\kappa_F$ where $\Lambda(\kappa_F)=2\pi T$, which acts as a pole of the
integrand~\cite{GSS2018,BLL2018,BDGL2018,CMS2021}. The pole wins when it lies closer to the real axis than the saddle
point~\cite{SVY2023}, $\kappa_F<\kappa_*$ with $\kappa_*$ the minimizer of $\Lambda(\kappa)/\kappa$~\cite{MezeiSarosi2020,CMS2021},
and then
\begin{equation}
z=GR\,e^{-\kappa_F(x-\vB t)},\qquad \vB=\frac{2\pi T}{\kappa_F},
\label{eq:z}
\end{equation}
with $R$ the residue of the pole. We call such a front pole dominated, and the pole term
$\mathcal A\simeq1-F\simeq\langle y\rangle z$ its coherent amplitude. The leading edge of the front grows at exactly
$2\pi T$ at every fixed position, even when $\lambda_L(0)<2\pi T$: it saturates the bound $\lambda(u)\le2\pi T(1-u/\vB)$ on the
growth rate along a ray $x=ut$~\cite{MezeiSarosi2020}. At finite times the pole contributes only where the saddle point
has passed it, $x/t>\Lambda'(\kappa_F)$; at the front this means
$t>t_*/[1-\kappa_F\Lambda'(\kappa_F)/\Lambda(\kappa_F)]$, with $t_*$ the scrambling time of Sec.~\ref{sec:translate}.
The factor approaches one near maximal chaos and diverges as $\kappa_F\to\kappa_*$.

Because the pole term is a pure exponential in $x$ and $t$, two exchanges in succession compose into one. With
$z(x_1\to x_2)$ the exchange between two points of space-time,
\begin{equation}
z(0\to x')\,z(x'\to x)=GR\,z(0\to x)
\label{eq:compose}
\end{equation}
for any intermediate point. We refer to this as the composition property; it is what leaves the position of an
interaction between scramblons free (Sec.~\ref{sec:marginal}).

\subsection{Translated copies of one front}
\label{sec:translate}
Ahead of a pole-dominated front the pure exponential $z$ can be written as $z=e^{-\kappa_F\xi}$. The distance
$\xi=x-\vB(t-t_*)$ is measured from the point where $z=1$, which fixes the scrambling time $t_*=\ln[1/(GR)]/2\pi T$. The leading edge of a pole-dominated front grows at
$2\pi T$ and not at $\lambda_L(0)$, so this replaces the estimate $\lambda_L^{-1}\ln N$ of the Introduction.
For each $y$,
\begin{equation}
e^{-yz}=\exp\!\big[-e^{-\kappa_F(\xi-\kappa_F^{-1}\ln y)}\big]
\label{eq:mixture}
\end{equation}
is the same front, translated by $\kappa_F^{-1}\ln y$. The OTOC of Eq.~\eqref{eq:scramblon} is therefore a
superposition of rigidly translated copies of one front, $\exp(-e^{-\kappa_F\xi})$ [Fig.~\ref{fig:relation}(c)], and the
position of the front is distributed as $\kappa_F^{-1}\ln y$. A saddle-dominated front has no such structure: different
$y$ give fronts of different shapes. The leading-order front of a pole-dominated system is thus a one-parameter family,
and translating along the family costs nothing: this is the zero mode of the front, the collective coordinate of the
Introduction, Sec.~\ref{sec:intro}. Broadening is a spread of $\ln y$ that grows in time. At leading order the spread is fixed by the tree-level
distribution $P(y)$ and is part of $F_0$; the corrections in $G$ add to the position $\kappa_F^{-1}\ln y$ the
translation $X$ of the Introduction, and $2D_f$ is the growth rate of its variance [Eq.~\eqref{eq:smear}].

\subsection{Incoherent scrambling starts at second order}
\label{sec:bornrule}
For Hermitian $W$ and $V$, let $\Psi_1=\rho_\beta^{1/4}WV\rho_\beta^{1/4}$ and $\Psi_2=\rho_\beta^{1/4}VW\rho_\beta^{1/4}$. The squared
commutator of Eq.~\eqref{eq:Cdef}, in which the two commutators are half a thermal circle apart, is the squared
Hilbert--Schmidt distance $C=\|\Psi_1-\Psi_2\|^2$. In terms of the correlators of Sec.~\ref{sec:observables}, the
overlap is $F_+=\langle \Psi_1,\Psi_2\rangle$ and the norms are $\|\Psi_1\|^2=\|\Psi_2\|^2=F_d$, which gives
Eq.~\eqref{eq:Cexpand}. Splitting $\Psi_2$ along and orthogonal to $\Psi_1$ gives the exact identity
\begin{equation}
C=\frac{|F_d-F_\pm|^2}{F_d}+P_{\rm inel},\qquad P_{\rm inel}=\frac{F_d^2-|F_\pm|^2}{F_d}\ \ge\ 0 .
\label{eq:born}
\end{equation}
The first term is the elastic change of $\Psi_2=\Psi_1^\dagger$ along $\Psi_1$; the second is the probability of a
transition to an orthogonal operator, the incoherent part of scrambling~\cite{GKZ2022}, non-negative by the
Cauchy--Schwarz inequality. Since $F_\pm(t)=F(t\mp i\beta/4)$, a term of $F_d-F$ of the form $\mathcal A(x)e^{2\pi Tt}$, as the pole term
is, enters $F_d-F_\pm$ multiplied by $\mp i$: it is a pure phase~\cite{ZGZ2024} and cancels from $C=2F_d-F_+-F_-$ at first
order~\cite{ShenkerStanford2015,BlakeLiu2021}. Moving the two $V$'s along the thermal circle interpolates between $F$
and the orderings in $C$: a mode growing at $\lambda$ carries the weight $\cos[\beta\lambda(1-2\gamma)/4]$, with
$\gamma=\frac12$ for $F$ and $\gamma=0,1$ for $F_\pm$, which at $\lambda=2\pi T$ is $\sin\pi\gamma$ and vanishes in $C$
[Fig.~\ref{fig:relation}(b); Appendix~\ref{app:criterion}]. The connected part of $F_d$ (Sec.~\ref{sec:observables})
is real and the same in all three orderings, so it cancels from $C$ at first order (Appendix~\ref{app:coef-direct}),
and we write $F_d=1$. An imaginary
first-order overlap is only a phase, so $|F_\pm|=1-O(\mathcal A^2)$, just as a transition probability is the square of an
amplitude. Ahead of a pole-dominated front, with $G\ll\mathcal A\ll1$, the elastic term is $\mathcal A^2$, and
\begin{equation}
P_{\rm inel}(\xi)\simeq P_{\rm back}(\xi)+\sigma^2\mathcal A(\xi)^2,\qquad \sigma^2\ge0 .
\label{eq:floor}
\end{equation}
The first term sums real-momentum modes with $\lambda_L(p)<2\pi T$, each entering at first order with positive weight
$\propto\cos[\beta\lambda_L(p)/4]$~\cite{GKZ2022,BlakeLiu2021}; it is produced by the region behind the front that is already scrambled, and
moves with the front (Sec.~\ref{sec:diagnostic}). We call it the background part. Positivity holds for each mode and
for $P_{\rm inel}$ as a whole, but not for the background part alone: for $2<\kappa_2/\kappa_F<3$, near the
boundary with the semi-pushed class, it is negative ahead of the front (Appendix~\ref{app:born}). The second term is the contribution of the coherent amplitude, which at the
chaos bound creates incoherent scrambling only at second order. In the scramblon representation,
$\sigma^2={\rm Var}\,y/\langle y\rangle^2$: if the scramblon amplitude did not fluctuate, $WV$ and $VW$ would differ
only by a phase. Wherever $\sigma^2\mathcal A^2$ dominates $P_{\rm inel}$, Eq.~\eqref{eq:born} forces $\sigma^2\ge0$.
The value $\sigma_0^2$ at leading order in $G$ (tree level) depends on the operators and fixes an initial spread of
the front; its growth is the noise
(Sec.~\ref{sec:relation}). Appendix~\ref{app:born} gives the details.

\subsection{Classes of fronts}
\label{sec:diagnostic}
\begin{figure}[t]
\centering
\includegraphics{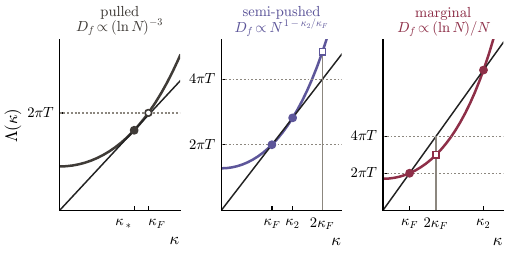}
\caption{How $\Lambda(\kappa)$ fixes the class of a front, for the large-$q$ SYK chain at $a=1$ and
$\lambda_L(0)/2\pi T=0.45$, $0.64$ and $0.85$. Curves: $\Lambda(\kappa)$ from Eq.~\eqref{eq:syk}. Dotted lines: the
chaos bound $2\pi T$, which the curve crosses at the pole $\kappa_F$, and $4\pi T$. Straight line: the ray
$\Lambda=\mathsf{v}\kappa$ of profiles that move with the front. Pulled: the ray is tangent at $\kappa_*$, and the pole
(open circle) lies beyond it. Semi-pushed and marginal: the ray passes through the pole and cuts the curve again at
$\kappa_2$; the square marks $\Lambda(2\kappa_F)$, above $4\pi T$ in the semi-pushed class and below it in the marginal
class. In the vacuum sector of a holographic CFT$_2$ the curve lies on the line $2\pi T$ at every $\kappa$.}
\label{fig:classes}
\end{figure}

Which of the two terms of Eq.~\eqref{eq:floor} dominates ahead of the front decides how large the noise is. This is
fixed by the function $\Lambda(\kappa)$ alone, by a construction on its graph (Fig.~\ref{fig:classes}); in a
kinetic theory of the OTOC the dispersion relation decides in the same way between a pulled front and one locked to
the light cone~\cite{ABM2023a,ABM2023b}. A profile
$e^{-\kappa(x-\mathsf{v}t)}$ that moves at a speed $\mathsf{v}$ must satisfy $\Lambda(\kappa)=\mathsf{v}\kappa$, so it
is a point where the graph meets a ray of slope $\mathsf{v}$ through the origin. Two points of the graph matter. One is
the point of tangency $\kappa_*$, the minimizer of $\Lambda(\kappa)/\kappa$, where the ray has the smallest slope. The
other is the pole $\kappa_F$, where the graph crosses the chaos bound, $\Lambda(\kappa_F)=2\pi T$. There are three
classes, summarized in Eq.~\eqref{eq:classes} below.

\emph{Pulled}, $\kappa_F>\kappa_*$. The pole lies beyond the point of tangency and is not reached
(Sec.~\ref{sec:coherent}). Since $\Lambda$ increases with $\kappa$, this is the same as $\Lambda(\kappa_*)<2\pi T$: the
leading edge that the front selects grows below the bound. The front moves at the minimum of $\Lambda(\kappa)/\kappa$; its leading edge grows at
$\Lambda(\kappa_*)<2\pi T$ and enters $C$ at first order, and the noise is expected to be that of the noisy FKPP
equation, $D_f\propto(\ln N)^{-3}$. This is established for Brownian couplings at infinite
temperature~\cite{XuSwingle2019,CJY2026}; at finite temperature the leading mode enters $C$ with the weight
$\cos[\beta\Lambda(\kappa_*)/4]<1$, and branching is only partly incoherent (Sec.~\ref{sec:discussion}).

For $\kappa_F<\kappa_*$ the leading edge that a pulled front would need grows at $\Lambda(\kappa_*)>2\pi T$, which the
bound forbids. The pole takes over: the front is pole dominated and moves at $\vB=2\pi T/\kappa_F$, faster than the
pulled front would. The ray through the pole cuts the graph a second time, at a steeper root $\kappa_2$,
\begin{equation}
\frac{\Lambda(\kappa_F)}{\kappa_F}=\frac{\Lambda(\kappa_2)}{\kappa_2}=\vB,\qquad \kappa_F\le\kappa_2 ,
\label{eq:roots}
\end{equation}
and the background part $P_{\rm back}$ decays with $\kappa_2$, as in pushed population waves~\cite{BHK2018}; in the
chain it is the leading correction to the single-scramblon exchange found in Ref.~\cite{SVY2023}
(Appendix~\ref{app:budget}). We borrow the names of the classes from population waves~\cite{vanSaarloos2003,BHK2018}: a pushed front is
semi-pushed or fully pushed according to whether the population produced behind the tip decays ahead of the front more
slowly or faster than the square of the leading profile. A pole-dominated front cannot be fully pushed: by
Eq.~\eqref{eq:floor} its incoherent scrambling contains a source that decays exactly as the square of the leading
profile. That leaves two classes.

\emph{Semi-pushed}, $\kappa_2<2\kappa_F$. The background part dominates far ahead of the front, and the noise is
dominated by rare events there, each of which shifts the front by about its own width. An estimate borrowed
from population waves (Appendix~\ref{app:budget}) gives $D_f\propto N^{1-\kappa_2/\kappa_F}$, a power of $N$ that
varies continuously: from $N^0$ at the boundary with the pulled class, where $\kappa_2=\kappa_F=\kappa_*$ and the
logarithms of the pulled front take over, to $N^{-1}$ at $\kappa_2=2\kappa_F$.

\emph{Marginal}, $\kappa_2>2\kappa_F$. The source of Eq.~\eqref{eq:floor} dominates ahead of the front. For convex
$\Lambda$ the condition is
\begin{equation}
\Lambda(2\kappa_F)<4\pi T
\label{eq:criterion}
\end{equation}
(Appendix~\ref{app:criterion}): on the graph, the point at $2\kappa_F$ lies below the ray. The condition also implies
pole dominance. In this class a pair of coherent amplitudes grows at $4\pi T$ and outruns any incoherent mode with the
same spatial decay $e^{-2\kappa_F\xi}$. The name refers to its place between the semi-pushed class, in which the noise
comes from far ahead of the front, and the fully pushed class, in which it comes from the front itself: here every
distance ahead of the front contributes equally, which is the origin of the logarithm (Sec.~\ref{sec:marginal}). Close
enough to the bound Eq.~\eqref{eq:criterion} holds automatically: $\Lambda(2\kappa_F)$ then stays near $2\pi T$, because
$\kappa_F\to0$ in the chain and $\Lambda\equiv2\pi T$ in the vacuum sector of a holographic CFT$_2$.

At fixed $N$ the diffusion constant should be continuous across the boundary between the last two classes. The pair coupling
of the marginal class diverges there as $(\kappa_2/\kappa_F-2)^{-1}$ (Sec.~\ref{sec:syk-gamma}), and the divergence is
cut off once $(\kappa_2/\kappa_F-2)\ln N$ is of order one, when the incoherent mode lives as long as it takes to cross
the strip; at the boundary itself we expect $D_f\propto(\ln N)^2/N$. Only the marginal side of this crossover has been
computed.

In summary,
\begin{equation}
D_f\sim
\begin{cases}
(\ln N)^{-3}, & \text{pulled, }\kappa_F>\kappa_*,\\
N^{1-\kappa_2/\kappa_F}, & \text{semi-pushed, }\kappa_2<2\kappa_F,\\
(\ln N)/N, & \text{marginal, }\Gamma\neq0,\\
\lesssim1/N, & \text{marginal, }\Gamma=0,
\end{cases}
\label{eq:classes}
\end{equation}
with the marginal class $\kappa_2>2\kappa_F$ and $\Gamma$ the pair coupling of Eq.~\eqref{eq:main}, defined in general
by the slope of the rate, Eq.~\eqref{eq:slope}. The four lines rest on different inputs. The marginal law with
$\Gamma\neq0$ is derived, at first order in $c_2$ (Sec.~\ref{sec:relation}). The pulled law is the noisy-FKPP law of
population waves, expected but not derived for a Hamiltonian chain at finite temperature. The semi-pushed exponent
is an estimate from a model of the rare events ahead of the front and of the shift each causes
(Appendix~\ref{app:budget}). The bound for $\Gamma=0$ collects the edges and shared fluctuations. The class is fixed
by $\Lambda(\kappa)$; within the marginal class the size of the noise is set by what the front meets as it advances
(Sec.~\ref{sec:events}). The logarithm needs pair interactions throughout the strip, $\Gamma\neq0$; without them only
terms of order $1/N$ remain, from the edges of the strip or from fluctuations shared by all scramblons
(Sec.~\ref{sec:shared}), or none at all. The large-$q$ SYK chain is marginal with $\Gamma>0$ near the bound. The
CFT$_2$ is marginal with $\Gamma=0$ in the sectors we control, for two different reasons given below. Whether bulk matter, which is at rest and which the front does meet, gives the full theory a nonzero
$\Gamma$ is open (Sec.~\ref{sec:cft-bulk}).

The chain passes through all three classes on cooling. For $a=1$, $\frac12$ and $\frac14$ its
front is pulled for $v<0.55$, $0.60$ and $0.64$, and marginal for $v>0.73$, $0.78$ and $0.83$, that is
$\beta\mathcal J>5.5$, $7.2$ and $9.7$, with the semi-pushed class between. A stronger coupling between the sites moves
both boundaries to higher temperature. The front thus leaves the noisy-FKPP class while the homogeneous chain is far
from maximally chaotic. Sections~\ref{sec:noise} and~\ref{sec:syk} concern the marginal class.

The holographic CFT$_2$ of Sec.~\ref{sec:cft-def} is a limiting case of the marginal class. Its vacuum sector is maximally chaotic at every
momentum, $\Lambda(\kappa)\equiv2\pi T$: the graph lies on the bound, there is no second root and no background part,
and Eq.~\eqref{eq:criterion} holds trivially. But its front is not selected by a crossing. It moves at the speed of
light, $\vB=1$, with $\kappa_F=2\pi T$ fixed by the light cone. A front that moves at the speed of light can be
broadened only by what crosses it, and in a CFT the left-moving modes that cross it are decoupled from the right-moving
ones that carry it. One therefore expects no broadening, and Sec.~\ref{sec:cft-vac} confirms that within the vacuum sector no term
grows in time, at the edges or otherwise, so $D_f=0$. The $T\bar T$ deformation couples the two sets of modes and moves
the front off the light cone. The front now couples to the left-moving modes, but their fluctuations shift all the
scramblons together, so there are still no pair interactions; the broadening appears with $D_f\propto(1-\vB^2)^2$, of
order $1/c$ and without a logarithm [Eq.~\eqref{eq:ttbar-Df}].

\begin{figure}[t]
\centering
\includegraphics{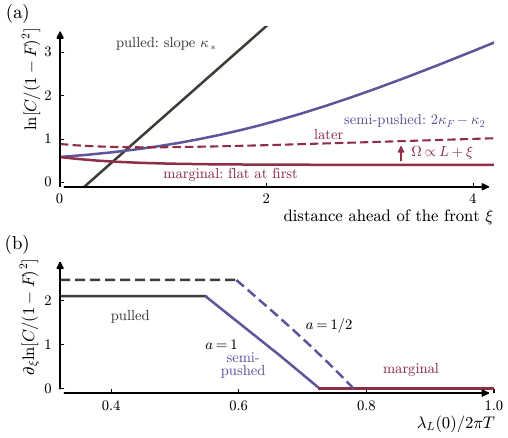}
\caption{The ratio $C/(1-F)^2$ as a diagnostic, in the large-$q$ SYK chain of Sec.~\ref{sec:chain-def} ($\xi$ in lattice
units). (a)~Ahead of the front at $a=1$ for $\lambda_L(0)/2\pi T=0.45$ (pulled), $0.64$ (semi-pushed) and $0.85$
(marginal). Solid: the asymptotic forms of Sec.~\ref{sec:diagnostic}, with slopes computed from Eq.~\eqref{eq:syk} and
illustrative intercepts. Only the marginal ratio starts out flat; dashed: the same at a later time, raised by the noise at
a rate that grows linearly with $\xi$ [Eq.~\eqref{eq:linear}], with illustrative magnitude. (b)~Computed tree-level slope
far ahead of the front for $a=1$ (solid) and $a=\frac12$ (dashed): $\kappa_*$ (pulled), $2\kappa_F-\kappa_2$
(semi-pushed), zero (marginal).}
\label{fig:ratio}
\end{figure}

The ratio $C/(1-F)^2$ tells the classes apart before any noise is computed (Fig.~\ref{fig:ratio}). Far ahead of a
pole-dominated front, $1-F\simeq\mathcal A$ and, by Eq.~\eqref{eq:floor}, $C/(1-F)^2=1+\sigma^2+P_{\rm back}/\mathcal
A^2$ with $P_{\rm back}\propto e^{-\kappa_2\xi}$. In the marginal class the last term decays and the ratio starts out
flat in $\xi$. In the semi-pushed class it grows as $e^{(2\kappa_F-\kappa_2)\xi}$. A pulled front keeps the first-order
term: its leading mode grows at $\Lambda(\kappa_*)<2\pi T$ and enters $C$ at first order,
$C\simeq2\cos[\beta\Lambda(\kappa_*)/4]\,(1-F)$, so the ratio grows as $e^{\kappa_*\xi}$. The slope of
$\ln[C/(1-F)^2]$ ahead of the front therefore falls continuously from $\kappa_*$, where the pole takes over, to zero at
$\Lambda(2\kappa_F)=4\pi T$.

\section{The noise of a marginal front}
\label{sec:noise}
\subsection{What moves the front}
\label{sec:events}
The translation of Sec.~\ref{sec:translate} is the zero mode of the front: it costs nothing. A correction to the OTOC that grows in
time acts on the front through the translation it produces; anything else is a change of shape that the front leaves
behind. In the chain this is seen directly: a disturbance with a tail in the pole mode, started anywhere near the front,
relaxes to a pure translation of the whole profile, whereas one confined to a single site leaves none, because the front
outruns it (Appendix~\ref{app:coef-direct}). Independent translations at a steady rate in the frame of the front make it
diffuse on top of its motion at $\vB$.

The rate can be organized by the independent pieces of the medium that the front meets. If it meets them at a relative
speed $\vrel$ and each translates it by an independent random amount, $2D_f$ is $\vrel$ times the variance
of the translation per unit length of medium met. In a chain with lattice spacing one the pieces are the sites, at rest.
If the front advances by one site in a time $\tau$ of mean $1/\vB$, and the delays of different sites are
independent, the number of sites passed in a time $t$ has variance $\vB^3\,t\,{\rm Var}\,\tau$, so
\begin{equation}
D_f=\tfrac12\,\vB^3\,{\rm Var}\,\tau .
\label{eq:renewal}
\end{equation}
The interior term of Eq.~\eqref{eq:main} takes this form, and so do the edge terms, which for heavy operators also act as translations (Sec.~\ref{sec:syk-max}). In the marginal class a site contributes at a steady rate while it lies in the strip of
Sec.~\ref{sec:marginal}: from the time it leaves the region that $V$, evolved backwards, has scrambled until $W$
scrambles it, while the amplitude of $W$ at the site grows by the factor $1/GR$. It contributes a fixed amount at each
edge of the strip. A mode that moves with the front, by
contrast, is met only once and gives no rate (Sec.~\ref{sec:cft}).

\subsection{Pair interactions and the strip}
\label{sec:marginal}
The structure of the translations follows from power counting. A random translation $X$ of the front multiplies the
$k$-scramblon term by $\langle e^{k\kappa_FX}\rangle$, and for Gaussian $X$ the logarithm of this factor has only a part
linear in $k$ and a part proportional to $k(k-1)/2$, the structure of corrections to single lines and to pairs of lines.
The $k$-scramblon term of $F$, $\propto\langle y^k\rangle z^k$, is of order $G^k$. A classical interaction that joins
$m$ of its lines, $m$ lines in and $m$ out, costs a relative factor $G^{m-1}$, and quantum corrections to a single line
are of relative order $G$. At order $G$ only single lines and pairs are corrected, and since the lines are identical
every pair receives the same correction. Vertices with $m$ lines in and $n\neq m$ out do not contribute to the pair coefficient:
by the composition property, Eq.~\eqref{eq:compose}, their weight varies as $e^{(n-m)\kappa_F(x'-\vB t')}$ across the strip below, so they act only near its edges, and there the counting alone does not fix the dependence on $k$. In diagrams, with wavy lines for the scramblons from $W$ (butterfly) to $V$ (disc), an open
circle for a correction to one line and a filled dot for a vertex that joins two lines, drawn for $k=4$ and each standing
for its ratio to the tree diagram with the same lines,
\begin{equation}
\begin{split}
\ln\langle y^k\rangle&-\ln\langle y^k\rangle_{\rm tree}\\
&=k\,\diag{1}+\frac{k(k-1)}{2}\,\diag{2}\\
&\quad+\binom{k}{3}\,\diag{3}+\dots\\
&=c_1k+c_2\,\frac{k(k-1)}{2}+O(G^2).
\end{split}
\label{eq:kpairs}
\end{equation}
The faded diagram, three lines joined, is of order $G^2$,
so in the interior of the strip corrections beyond the pair structure start at that order. A Gaussian
translation $X$ of the leading-order OTOC $F_0=\int dy\,P_{\rm tree}(y)e^{-yz}$ multiplies $z^k$ by
$\langle e^{k\kappa_FX}\rangle=\exp(k\kappa_F\langle X\rangle+k^2\kappa_F^2\,{\rm Var}\,X/2)$. The two agree term by
term for
\begin{equation}
\kappa_F^2\,{\rm Var}\,X=c_2,\qquad \kappa_F\langle X\rangle=c_1-\frac{c_2}{2}.
\label{eq:gauss}
\end{equation}
To this order the correction to the profile is therefore that of a translation with these two moments,
\begin{equation}
\delta F=-\frac{c_1-c_2/2}{\kappa_F}\,\partial_\xi F_0+\frac{c_2}{2\kappa_F^2}\,\partial_\xi^2F_0 ,
\label{eq:deltaF}
\end{equation}
a drift and a broadening. Near the semi-pushed boundary $\langle y^k\rangle$ diverges for $k>\kappa_2/\kappa_F$
(Appendix~\ref{app:born}), and the comparison term by term is then formal. Equation~\eqref{eq:deltaF} does not need the
moments: it is the statement that the corrections act on $e^{-yz}$ at fixed $y$ as
$c_1z\partial_z+\frac12c_2z^2\partial_z^2$, with the same pair coefficient for every $y$, which is what we assume. This is the controlled statement, valid for $c_2\ll1$, when the broadening is still smaller
than the width of the front, and it can be tested on the profile directly (Sec.~\ref{sec:discussion}). The variance
grows as $2D_ft=c_2/\kappa_F^2$. If the translations accumulated at different times are independent
(Sec.~\ref{sec:relation}), Eq.~\eqref{eq:deltaF} is the first-order form of a Gaussian kernel, whose center lags behind
by an amount locked to its variance,
\begin{equation}
F(x,t)=\int\! dX\,\frac{e^{-(X+\kappa_F D_f t)^2/4D_f t}}{\sqrt{4\pi D_f t}}\,F_0(x-X,t),
\label{eq:smear}
\end{equation}
up to the drift $c_1/\kappa_F$ that single lines add. The coefficient $c_2$ depends on where $V$ sits:
at the order of the edge terms Eq.~\eqref{eq:deltaF} holds at each point of the front, with the value of $c_2$ at that
point, which grows linearly with $\xi$ (Sec.~\ref{sec:relation}). This holds for heavy operators; for a light probe see
Appendix~\ref{app:coef-direct}. The kernel of
Eq.~\eqref{eq:smear} is the one at the point $\mathcal A=1$ of the front (Sec.~\ref{sec:relation}).

\begin{figure}[t]
\centering
\includegraphics{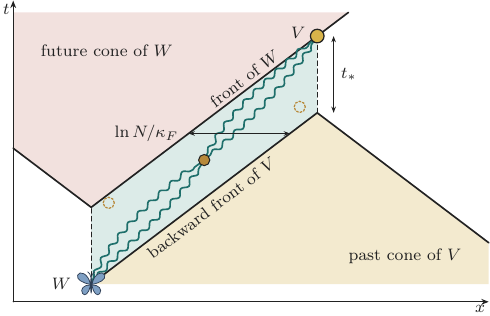}
\caption{Where the logarithm comes from: the strip of Ref.~\cite{SVY2023} (sketch; $x$ and $t$ on different
scales). A vertex joining two scramblons from
$W$ (teal) to two scramblons towards $V$ has the same weight anywhere between the future butterfly cone of $W$ and the
past butterfly cone of $V$ (dotted circles: other vertex positions of equal weight), a strip of width $\ln N/\kappa_F$.
Each operator joins its own cone after the scrambling time $t_*$; near the cones the weight falls off smoothly, which
corrects the width by $\ell_W+\ell_V$.}
\label{fig:strip}
\end{figure}

The pair coefficient grows with the area of a strip. By the composition property, Eq.~\eqref{eq:compose}, a vertex
at $x'$ that joins two scramblons from $W$ to two scramblons towards $V$ has the same weight, the square of the amplitude with which
$W$ reaches the vertex times the square of the response of $V$ to it, anywhere between the future butterfly cone of $W$,
the region that $W$ has already scrambled, and the past butterfly cone of $V$, the region that $V$, evolved backwards,
has scrambled (Fig.~\ref{fig:strip}): its position is free, limited only by saturation, as observed
in Ref.~\cite{SVY2023}. One edge of
this strip is the front of $W$ itself; the other, the past cone of $V$, lies a distance $L$ ahead. That the
strip ends where the amplitudes of $W$ and $V$ reach order one is the prescription of Ref.~\cite{SVY2023}; in the chain we
verify it on the side of $W$, and the side of $V$ follows by the symmetry between the operators
(Sec.~\ref{sec:syk-edges}). This pair vertex is the lowest one that turns the coherent
amplitude into incoherent scrambling: a vertex emitting a single pole scramblon has zero weight, by the same factor
$\cos(\pi/2)$ that makes the pole a pure phase in $C$. With the scramblon coupling $G$ ($G=2q^2/N$ in the SYK chain,
$G\propto G_N$ in holography), the strip has width $L=\kappa_F^{-1}\ln[1/(GR)]=\vB t_*\simeq\ln N/\kappa_F$, the distance
the front travels in a scrambling time. With $V$ at the front, at the point where the coherent amplitude is one, $\mathcal A=\langle y\rangle z=1$, the pair coefficient of Eq.~\eqref{eq:kpairs} is
proportional to the area $Lt$ of the strip,
\begin{equation}
c_2=\Gamma\,G\,L\,t,
\label{eq:c2}
\end{equation}
and Eqs.~\eqref{eq:gauss} and~\eqref{eq:smear} give
\begin{equation}
D_f \simeq \frac{\Gamma\,G\,L}{2\kappa_F^{2}}\simeq\frac{\Gamma}{2\kappa_F^{3}}\,G\ln\frac{1}{G}\qquad[\Lambda(2\kappa_F)<4\pi T].
\label{eq:log}
\end{equation}
Here $\Gamma$ is a rate per unit length: $\Gamma G$ is the weight, per unit area of the strip, of an interaction
between two pole scramblons. It is given by a tree diagram in the presence of $W$ and $V$, a classical interaction of the fields that the two
operators source, and it is the only microscopic input to the coefficient of the logarithm. Positivity requires
$\Gamma\ge0$ (Sec.~\ref{sec:relation}).

Saturation cuts the strip off smoothly. The density of pair interactions at a point depends on the amplitudes of $W$
and $V$ there; it tends to $\Gamma$ where both are small and falls to zero inside either butterfly cone. Its integrated
deviation from a sharp cutoff at each edge is an edge correction $\ell_{W,V}$ to the width, so
$c_2=\Gamma G(L+\ell_W+\ell_V)t$ for the two lines towards $V$ that enter $C$. Equation~\eqref{eq:log} becomes
Eq.~\eqref{eq:main} because, for heavy operators, the edges act on all $k$ as the interior does (Sec.~\ref{sec:syk-max}); the logarithm is the limit
$\ln N\gg|\kappa_F(\ell_W+\ell_V)|$. The edges are of order $G$ without the logarithm,
the order at which $c_2$ varies across the front, so Eq.~\eqref{eq:main} refers to a definite point of the front, $\mathcal A=1$, to which Eq.~\eqref{eq:ratio} extrapolates. In the chain we compute
$\ell_W$, and for heavy operators $\ell_V$ follows from it by the symmetry between the operators
(Sec.~\ref{sec:syk-edges}).

\subsection{Reading the noise from \texorpdfstring{$C$}{C} and \texorpdfstring{$F$}{F}}
\label{sec:relation}
Far ahead of the front only $k=1,2$ matter. By the continuation of Sec.~\ref{sec:bornrule},
$F_\pm=\int dy\,P(y)e^{\pm iyz}$, so
\begin{gather*}
1-F\simeq\langle y\rangle z=\diag{4}\,(1+\dots),\\
C\simeq\langle y^2\rangle z^2=\diag{5}\,\big(1+\diag{6}+\dots\big),
\end{gather*}
where a tree diagram stands for its value and the ellipses for single-line corrections, which cancel in the ratio. The
pair coefficient enters only $C$, and
\begin{equation}
\ln\frac{C}{(1-F)^2}=\ln\frac{\langle y^2\rangle}{\langle y\rangle^2}=\ln(1+\sigma_0^2)+c_2 ,
\label{eq:tail}
\end{equation}
in which $c_1$ cancels. Here $c_2$ is evaluated with $V$ at the probe, a distance $\xi$ ahead of the point $\mathcal A=1$, where the
strip is wider by $\xi$: $c_2=\Gamma G(L_{\rm eff}+\xi)t$; from here on $\xi$ is measured from that point. The time derivative is therefore taken at fixed $\xi$, and the
rate grows linearly with the distance at which it is measured,
\begin{equation}
\Omega(\xi)=\Omega_{\rm ext}(0)+\Gamma G\,\xi,\qquad \Omega_{\rm ext}(0)=\Gamma GL_{\rm eff} .
\label{eq:linear}
\end{equation}
The intercept of this line at the front, $\xi=0$, gives the front diffusion constant,
$D_f=\Omega_{\rm ext}(0)/2\kappa_F^2$, which is Eq.~\eqref{eq:ratio}. It is defined at the point $\mathcal A=1$, where the coherent amplitude $1-F$, continued from ahead of the front, is one, and
which the data therefore locate without a normalization of $z$. For heavy operators the edge of $V$, like that of $W$,
lies where the operator's own amplitude, which includes its strength $y$, is one, so the strip has the width $L_{\rm eff}$
for a probe at this point. The point $z=1$ of Eq.~\eqref{eq:z}, where $\mathcal A=\langle y\rangle$, lies
$\kappa_F^{-1}\ln\langle y\rangle$ behind it, and there the intercept is lower by $\Gamma G\ln\langle y\rangle/\kappa_F$,
an amount of the order of an edge correction. The slope measures the pair coupling itself,
\begin{equation}
\frac{\partial\Omega}{\partial\xi}=\frac{\partial^2}{\partial\xi\,\partial t}\ln\frac{C}{(1-F)^2}=\Gamma\,G ,
\label{eq:slope}
\end{equation}
without the logarithm and without the edges. Since the probe must sit at $\kappa_F\xi\gg1$ for only one and two
scramblons to contribute, the measured rate exceeds the intercept by $\Gamma G\xi$, a relative amount $\xi/L_{\rm eff}$ that is not small
at accessible $N$, and the extrapolation is needed. At finite distance the measured rate has corrections that decay
ahead of the front. The two-scramblon term of $1-F$, which equals $-C/2$ in the scramblon form, multiplies the rate by
$1+C/(1-F)$ and lowers the slope by a relative amount $[C/(1-F)]\,[\kappa_F(L_{\rm eff}+\xi)-1]$, whose second factor
is of order $\ln N$; it also shifts the extrapolated intercept. A second correction comes from the background part.
Ahead of the front the ratio is $1+\sigma^2+B$, with $B=P_{\rm back}/\mathcal A^2\propto e^{-(\kappa_2-2\kappa_F)\xi}$
(Sec.~\ref{sec:diagnostic}), which decays more slowly than $C/(1-F)\propto e^{-\kappa_F\xi}$ when $\kappa_2<3\kappa_F$,
near the boundary with the semi-pushed class. There $B$ is negative (Sec.~\ref{sec:bornrule} and
Appendix~\ref{app:born}), and the ratio approaches its plateau from below. This is restrictive: at $a=\frac12$,
$\lambda_L(0)/2\pi T=0.80$, where $\kappa_2/\kappa_F-2\simeq0.20$ (Appendix~\ref{app:coef-direct}), five widths of the
front reduce $B$ only by a factor $e^{-1}$, and the tree-level ratio of the large-$q$ chain with $\Delta_V=1$ is still
$20\%$ below its plateau at $\kappa_F\xi=8$. With $b=B/(1+\sigma^2)$ the rate measured at fixed $\xi$ is
\begin{equation*}
\Omega_{\rm meas}=\frac{\partial_t\ln(1+\sigma^2)+b\,\partial_t\ln B}{1+b} .
\end{equation*}
If $B$ did not grow, the correction would be the factor $1/(1+b)$; for $b<0$ it raises the rate and, since $|b|$
falls with $\xi$, raises the extrapolated intercept and lowers the slope by a relative amount
$|b|\,[(\kappa_2-2\kappa_F)(L_{\rm eff}+\xi)-1]$, whose second factor is again of order $\ln N$. But $B$ belongs to the
same front. If it is translated with the front, a translation with the moments of Eq.~\eqref{eq:gauss} multiplies
$z^r$, with $r\equiv\kappa_2/\kappa_F$, by $e^{rc_1+r(r-1)c_2/2}$, and $\partial_t\ln B=(r-2)\dot c_1+r(r-1)\dot c_2/2$. At $r\simeq2.2$ the second term alone contributes
$1.3\,b\,\dot c_2$ to the numerator, of the size of the static correction and of opposite sign, and the first involves
the drift. A fit of the initial ratio to $1+\sigma_0^2+B_0e^{-(\kappa_2-2\kappa_F)\xi}$ therefore does not fix the
correction, and neither the sign nor the size of the resulting bias of slope and intercept is universal. The probe needs
$|b|\,(\kappa_2-2\kappa_F)(L_{\rm eff}+\xi)\ll1$; where this cannot be met, the residual should be fitted at several
times, or the rate checked for stability as the nearest probes are removed. Replacing $1-F$ in the ratio by $1-F+C/2$,
or by ${\rm Im}\,F_+$, removes the two-scramblon correction in the scramblon form, but not the background correction.

Equation~\eqref{eq:ratio} identifies the pair coefficient measured far ahead of the front, where only one and two
scramblons contribute, with the one that smears the whole front, where all $k$ contribute. Where the pair structure of
Eq.~\eqref{eq:kpairs} holds, as in the interior of the strip, this follows from the scramblon form alone: a common
Gaussian factor in $\ln y$ raises $\ln(\langle y^2\rangle/\langle y\rangle^2)$ by its variance. At the edges the
counting does not fix the dependence on $k$ (Sec.~\ref{sec:marginal}), and there the identification holds for heavy operators, whose front is fixed by the amplitude of its leading edge (Sec.~\ref{sec:syk-max}).
In the chain it is also seen directly (Sec.~\ref{sec:syk-edges}). The physical input is that $C$ measures $\langle y^2\rangle z^2$ at all. This needs the
pole to cancel from $C$ at first order and the marginal condition, which keeps the background part of $P_{\rm inel}$ below $\sigma^2\mathcal A^2$.

Positivity fixes the sign. Far ahead of the front Eq.~\eqref{eq:tail} reads $1+\sigma^2(t)=(1+\sigma_0^2)e^{c_2(t)}$,
and the bound $\sigma^2\ge0$ of Eq.~\eqref{eq:floor} holds at all times. For operators of large dimension $\Delta$,
$\sigma_0^2\propto1/\Delta\ll1$, and a negative $\partial_tc_2$ would violate it already at first order in $G$. The
pair coupling does not depend on the operators: it is a property of the interior of the strip, where the lines are pure
pole propagators, and the operators enter only through $P(y)$ and the edges. So $\Gamma\ge0$, and at large $N$ a marginal
front cannot sharpen (Appendix~\ref{app:born}).

\paragraph*{When the relation applies.}
\label{sec:applies}
It holds for any large-$N$ chain whose scrambling is mediated by a single collective mode, so that $F$ has the scramblon
form, Eq.~\eqref{eq:scramblon}, under four conditions. (i)~The front is dominated by the pole and late enough for the pole
to have reached it (Sec.~\ref{sec:coherent}); otherwise Eq.~\eqref{eq:mixture} fails. (ii)~It is marginal,
Eq.~\eqref{eq:criterion}, with $(\kappa_2/\kappa_F-2)\ln N\gg1$ so that the background part decays within the
window of (iii); otherwise the background part of $P_{\rm inel}$ dominates ahead of the front, and
$C/(1-F)^2$ is not $\langle y^2\rangle/\langle y\rangle^2$. (iii)~The noise is weak, $c_2\ll1$; the strip has formed,
$t\gg t_*$, so that both operators have scrambled their neighborhoods and the strip has its full width $L$; and the probe is far enough ahead that only $k=1,2$ contribute to the ratio and the background part has decayed, but not so far that the coherent
amplitude falls below $G$: $\kappa_F\xi\ll\ln N$, $[C/(1-F)]\,\kappa_F(L_{\rm eff}+\xi)\ll1$ and
$|b|\,(\kappa_2-2\kappa_F)(L_{\rm eff}+\xi)\ll1$ (Appendix~\ref{app:born} and Sec.~\ref{sec:relation}). The two lower
bounds keep the two-scramblon correction and the background correction to the slope small; where $\kappa_FL_{\rm eff}$
is of order $\ln N$ they read $\kappa_F\xi\gg\ln\ln N$ and $(\kappa_2-2\kappa_F)\xi\gg\ln[(\kappa_2/\kappa_F-2)\ln N]$, but
not where the edges dominate (Sec.~\ref{sec:syk-max}). ${\rm Im}\,F_+$ in place of $1-F$ in the ratio
removes the first of these corrections in the scramblon form. (iv)~The corrections do not depend on
where the operators sit on the thermal circle, up to a phase smaller by $1/\ln N$: moving $V$ along the thermal circle shifts $\ln z$, and with it the width of the
strip, by an imaginary amount of order $1/\kappa_F$ (Appendix~\ref{app:born}). The linear
extrapolation uses, in addition, how the rate depends on $\xi$: linearly for pair interactions in a strip, not at all for
a shared fluctuation (Sec.~\ref{sec:shared}). At first order in $c_2$ these are statements about the variance of
the translation, and the broadening is then still smaller than the width $1/\kappa_F$ of the front. Beyond that order
the shape of the kernel depends on how pair interactions at different points resum: $\ln y$ stays Gaussian for the
Brownian SYK model in zero spatial dimensions~\cite{SVY2023}, as we assume for the chain (Appendix~\ref{app:coef}); in general it need not.
Diffusion at later times, and the Gaussian form of Eq.~\eqref{eq:smear}, rest on this assumption.

\subsection{Fluctuations common to all scramblons}
\label{sec:shared}
A second source of noise does not pass through the pair coupling. All $k$ lines of the $k$-scramblon term are pole
propagators between the same two operators and run along the same path, so a fluctuation of the medium along that path
translates every line by the same amount $X_{\rm sh}$. We call this a shared fluctuation. Each line acquires the factor $e^{\kappa_FX_{\rm sh}}$, and for
Gaussian $X_{\rm sh}$ with zero mean
\begin{equation}
\begin{gathered}
\langle y^k\rangle\to\langle y^k\rangle\,e^{k^2\kappa_F^2{\rm Var}\,X_{\rm sh}/2},\\
c_2=2c_1=\kappa_F^2\,{\rm Var}\,X_{\rm sh},
\end{gathered}
\label{eq:shared}
\end{equation}
since $k^2=k+k(k-1)$. The pair structure of Eq.~\eqref{eq:kpairs} is then automatic, and the noise is a translation that
obeys Eq.~\eqref{eq:ratio}. For fluctuations with short-range correlations ${\rm Var}\,X_{\rm sh}$ grows linearly with the
length of the path, and since the fluctuations of a site are of relative order $N^{-1/2}$, $D_f\propto1/N$, without the
logarithm. The path has length $x=\vB(t-t_*)+\xi$, so the rate $\Omega$ does not depend on $\xi$: a shared fluctuation
adds to the intercept of Eq.~\eqref{eq:linear} but not to its slope. If the two kinds of fluctuation are both present
and add, $\Omega_{\rm ext}(0)=\Gamma GL_{\rm eff}+2\kappa_F^2D_{\rm sh}$, with $2D_{\rm sh}$ the growth rate of
${\rm Var}\,X_{\rm sh}$, while the slope remains $\Gamma G$. In the SYK chain thermal fluctuations of the energy
density are expected to act in this way (Sec.~\ref{sec:syk-other}).

The clearest example is the $T\bar T$-deformed CFT$_2$ of Sec.~\ref{sec:cft}, where a shared fluctuation is the
only source of broadening.

\section{The large-\texorpdfstring{$q$}{q} SYK chain}
\label{sec:syk}
\begin{figure}[t]
\centering
\includegraphics{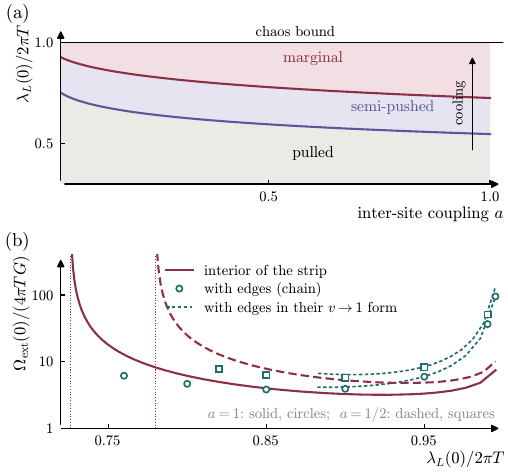}
\caption{Classes and size of the noise in the large-$q$ SYK chain. (a)~Classes against the inter-site coupling $a$ and
$\lambda_L(0)/2\pi T$, which increases on cooling; boundaries $\kappa_F=\kappa_*$ and $\Lambda(2\kappa_F)=4\pi T$.
(b)~Intercept of the rate of Eq.~\eqref{eq:linear}\ at $\mathcal A=1$, $\Omega_{\rm ext}(0)/4\pi TG$, which is the front diffusion
constant in units of $2\pi TG/\kappa_F^2$ where Eq.~\eqref{eq:ratio} applies, for $\ln(1/G)=10$, $G=2q^2/N$, and $a=1$ (solid,
circles) or $a=\frac12$ (dashed, squares). Lines: the interior of the strip, $\Gamma\ln[1/(GR)]/2\kappa_F$ with
Eq.~\eqref{eq:Gamma}, which diverges at the class boundaries (vertical dotted lines). Points: interior plus edges, with $\ell_W$ computed from the solution of
Fig.~\ref{fig:density} and $\ell_V$ inferred from it by Eq.~\eqref{eq:lv}
(Sec.~\ref{sec:syk-edges}); shown where the two edges do not
overlap, $(\kappa_2/\kappa_F-2)\ln(1/G)>3$. Short dashes: interior plus the edges in the form they take at the bound,
$\Gamma\kappa_F(\ell_W+\ell_V)\to R^2$ [Eq.~\eqref{eq:edge}]. No fit.}
\label{fig:size}
\end{figure}

In the chain of Sec.~\ref{sec:chain-def} the inputs of Sec.~\ref{sec:noise} follow from the equation of motion,
Eq.~\eqref{eq:eom}; Sec.~\ref{sec:discussion} summarizes which of them have been computed. Its classes are those of Sec.~\ref{sec:diagnostic} [Fig.~\ref{fig:size}(a)]; the pulled/semi-pushed boundary
coincides with the line at which the pole overtakes the saddle point, the critical line of Ref.~\cite{CMS2021} (Appendix~\ref{app:syk}), and the front is marginal for
$v>0.73$ at $a=1$. We use units $2\pi T=1$, so that $\vB=1/\kappa_F$, and quote the temperature
through $v=\lambda_L(0)/2\pi T$.

\subsection{The pair coupling}
\label{sec:syk-gamma}
\begin{figure}[t]
\centering
\includegraphics{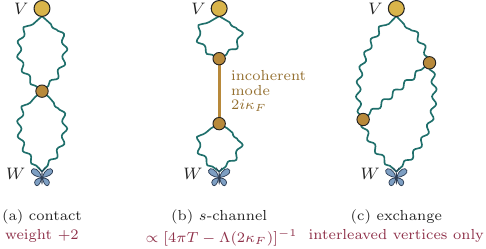}
\caption{The three ways two scramblons can couple inside the strip (time runs upward). (a)~Contact vertex.
(b)~$s$-channel: the pair turns into one incoherent mode at momentum $2i\kappa_F$, fed by the square of the amplitude,
which re-emits the pair; it diverges at $\Lambda(2\kappa_F)=4\pi T$. (c)~Exchange: when one vertex is later than the
other, it emits a single pole scramblon and carries the weight $-2\cos(\pi/2)=0$; interleaved vertices give a local,
negative term.}
\label{fig:channels}
\end{figure}

The pair coupling follows in closed form from Eq.~\eqref{eq:eom} with $W$ and $V$ as sources, expanded to second
order in each (Appendix~\ref{app:coef}). Because the field depends on two times, a vertex is a pair of points, one on
each fold of the contour. Two vertices are either separated, one later than the other on both folds, or interleaved,
earlier on one fold and later on the other. Two scramblons from $W$ can turn into two
scramblons towards $V$ in three ways (Fig.~\ref{fig:channels}): at a contact vertex, through an incoherent mode
(the $s$-channel, by analogy with scattering), or by exchanging a scramblon. The exchange contributes only when its two vertices are interleaved, as a local term like the contact vertex; when
they are separated, the later one emits a single pole scramblon, and its weight vanishes by the same $\cos\frac\pi2=0$ that makes the pole a pure phase in $C$. Altogether
\begin{equation}
\Gamma=R^2Q\left[f_4+\frac{v^2f_3^2}{2+v-v^2f_2}-\frac{2+v}{2v^3}\right],
\label{eq:Gamma}
\end{equation}
with the residue $R$ of the pole, the overlap $Q$ (the integral over the relative time $t_a-t_b$ of the four pole-line
profiles at a vertex, weighted by the thermal solution) and the vertex factors $f_n$ of Appendix~\ref{app:coef}. The prefactor $R^2Q$ is
a positive normalization, and the three terms of the bracket are, in order, the contact vertex, the $s$-channel and the
interleaved exchange. In the $s$-channel the pair turns into one incoherent mode at
momentum $2i\kappa_F$, which grows at $\Lambda(2\kappa_F)$ and therefore decays, relative to the pair that feeds it, at
the rate $4\pi T-\Lambda(2\kappa_F)$, before it turns back into a pair; its denominator vanishes at the class boundary $\Lambda(2\kappa_F)=4\pi T$. The exchange term is negative, but
$\Gamma$ is positive throughout the marginal class (Appendix~\ref{app:coef} gives a short proof), as positivity
requires, and diverges at its boundary with the semi-pushed class. As $v\to1$, $\kappa_F\to0$ and $\Lambda(2\kappa_F)\to2\pi T$, deep in the marginal class. There the
pole mode becomes a reparametrization of the thermal solution of each site, and the three terms in the bracket cancel,
$1+\frac12-\frac32=0$. Each is of order $R^2$ with $R\propto\kappa_F^{-1}$, and what remains is finite,
$\Gamma\to3/(\pi^2a)$. A computation in position space, without the pole approximation, the residue or the vertex
factors, reproduces each of the three terms (Appendix~\ref{app:coef-num}).

\subsection{The strip and its edges}
\label{sec:syk-edges}
\begin{figure}[t]
\centering
\includegraphics{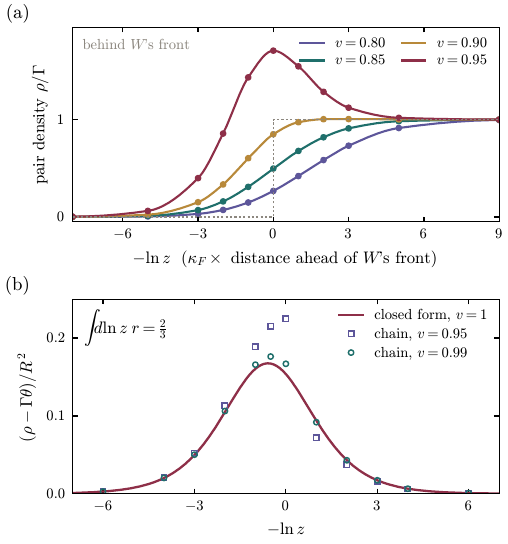}
\caption{Pair events across the front in the large-$q$ SYK chain, from a solution with $W$ a classical source to all
orders. (a)~Density of pair interactions, in units of $\Gamma$ of Eq.~\eqref{eq:Gamma}, against $-\ln z$, the distance ahead of
the point where the single-scramblon amplitude of $W$ is one in units of $1/\kappa_F$; $a=1$, $v=\lambda_L(0)/2\pi T$
as indicated (points: solution; lines: interpolation). Dotted: the sharp strip of the leading-logarithmic picture. Ahead
of the front the density tends to $\Gamma$ at every $v$; near the bound it overshoots at the front. (b)~Near the bound, against the same variable: the density in units of $R^2$, with its plateau $\Gamma/R^2$ subtracted
ahead of $z=1$, approaches the closed form $r(z)$
of the single-site reparametrization problem (line, Appendix~\ref{app:edge}); points: chain at $a=1$. No fit.}
\label{fig:density}
\end{figure}

Equation~\eqref{eq:eom} is local in the two times. With $W$ heavy, a classical source (Sec.~\ref{sec:chain-def}) whose field we keep to all orders, and
$V$ entering through two lines, the lines towards $V$ can be integrated forward in the field of $W$, without a solution on the whole contour (Appendix~\ref{app:coef-direct}). This tests the strip on the side of $W$. The density of pair interactions
depends only on the single-scramblon amplitude $z$ of $W$ at the event [Fig.~\ref{fig:density}(a)]. Far ahead of the
front of $W$ it reproduces $\Gamma$ of Eq.~\eqref{eq:Gamma}, including the exchange term; behind the front it falls as
$1/z$; and it is positive at all twelve parameter points computed. Near the class boundary it approaches $\Gamma$ as
$z^{\kappa_2/\kappa_F-2}$, so the background part, with the second root of Eq.~\eqref{eq:roots}, is seen
directly. The lines emitted by an event reach a probe anywhere through the front multiplied by the derivative of the
front profile there, so every event translates the whole front, as Sec.~\ref{sec:relation} assumes.

The density does not end sharply, and its integrated deviation from a step at $z=1$ is the edge correction $\ell_W$ [Fig.~\ref{fig:density}(a)]. It changes sign inside the marginal class. Near the class boundary $\ell_W<0$, because the
$s$-channel builds up only over a distance $1/(\kappa_2-2\kappa_F)$ ahead of the front; the two edges are then wide and
overlap unless $(\kappa_2/\kappa_F-2)\ln N\gg1$. Near the bound $\ell_W>0$ and large: the three channels, each of order
$R^2$, cancel ahead of the front but not at it, where the density rises above $\Gamma$. Most of $\ell_W$ then comes from behind
the front, where the density is defined after removing the static first-order term, one line of $W$ joining two of
$V$, which does not grow with the area and is removed exactly (Appendix~\ref{app:coef-direct}).

The edge of $V$ follows from that of $W$. The OTOC is symmetric under exchanging the roles of the two operators, and the
two edges are a distance $L$ apart, over which each amplitude changes by a factor of order $N$, so at its own edge each
operator sees the other in its linear regime, which is the
situation computed here. The two calculations differ only in where they place an $s$-channel event, whose two vertices
lie at different points: the one above at the vertex where the lines towards $V$ attach, the one with the operators
exchanged at the other vertex. Counting each event once,
\begin{equation}
\ell_V=\ell_W-\frac{\Gamma_s}{\Gamma}\,\ell_s,
\label{eq:lv}
\end{equation}
with $\Gamma_s$ the $s$-channel term of Eq.~\eqref{eq:Gamma} and $\kappa_F\ell_s$ the mean of $\ln z$ at the vertex where the lines towards $V$ attach minus its value at the
vertex where those from $W$ meet, which changes sign inside the marginal class (Appendix~\ref{app:coef-direct}); the contact and exchange terms need no such correction, because both are local: the exchange term comes from
interleaved vertices. This counting is exact at leading order in $G$, for heavy operators and
$(\kappa_2/\kappa_F-2)\ln N\gg1$. The pair
term is a tree diagram with a single interaction in the strip, and the lines that the interaction emits reach the far
edge as pure pole lines, so its dressings by $W$ and by $V$ multiply; with the edges $\ln N$ e-folds apart, at most one
of the two differs from one at any interaction, and their product is the sum of the two edge corrections. Both
operators are heavy here, each a classical source at its own edge. In the form of Eq.~\eqref{eq:renewal}, with the edges acting as translations (Sec.~\ref{sec:syk-max}),
${\rm Var}\,\tau=\Gamma G\kappa_FL_{\rm eff}$: the interior of the strip contributes $G\Gamma\ln[1/(GR)]$ and the two
edges $G\kappa_F(2\Gamma\ell_W-\Gamma_s\ell_s)$.\ Each edge is measured from the point where the amplitude of its own operator
is one, and the interior is the width $L$ for $V$ at $\mathcal A=1$, so the sum is the intercept of
Eq.~\eqref{eq:linear} at that point (Sec.~\ref{sec:relation}). The logarithm alone describes the chain near $\lambda_L(0)/2\pi T\approx0.86$ at $a=1$, where the two edges together change sign; towards the bound the edges dominate the intercept: for $\ln(1/G)=10$ they are comparable to the interior at $v=0.95$
and about five times larger at $v=0.99$ [Fig.~\ref{fig:size}(b)]. These results come from one formulation, in which the field of $W$ is the front grown from the pure pole mode,
which the actual field approaches for $t\gg t_*$. Its limit ahead of the front reproduces the closed form of $\Gamma$, which
was derived independently. Equation~\eqref{eq:ls} and
the limits at the bound are derived (Appendices~\ref{app:coef-direct} and~\ref{app:edge}).

\subsection{Maximal chaos}
\label{sec:syk-max}
At the bound the edges can be found in closed form. For $v\to1$ the decay rate $\kappa_F\to0$, neighboring sites differ
little, and each site is the single-site problem at $v=1$ with the amplitude $z$ of $W$ as a parameter. This problem is solved by reparametrizations, a standard tool for the SYK
model at strong coupling, and we use three facts about them, derived in Appendix~\ref{app:edge}. The coefficient of the
linearized equation, proportional to $e^{g}$, obeys the Liouville equation~\cite{GKZ2022}, whose solutions are all obtained from the
thermal one by relabeling the times on each fold of the contour, a reparametrization. Relabelings by fractional linear
functions, the M\"obius maps, form a three-parameter family; its infinitesimal members are translations, dilations and
special conformal variations. In these terms the field of $W$ is a M\"obius map of one fold of the contour, and the
line towards $V$ in its background is the mean of two special conformal variations of the equilibrium line. The density of pair interactions, in units of $R^2$, is
then a closed function $r(z)$. It vanishes as $z\to0$, which is the cancellation of the three channels in the interior of
the strip, falls as $1/z$ behind the front, and is peaked at the front of $W$ [Fig.~\ref{fig:density}(b)]. Its integral
over the history of a site is $\int d\ln z\,r=\frac23$, so the edge of $W$ gives $\Gamma\kappa_F\ell_W\to\frac23R^2$.
The $s$-channel term tends to $\Gamma_s=\frac4{15}R^2$ and the separation of its vertices to $\kappa_F\ell_s=\frac54$, so by
Eq.~\eqref{eq:lv} the two edges together give $\Gamma\kappa_F(\ell_W+\ell_V)\to\frac43R^2-\frac13R^2=R^2$, and, with
$R\to3/(\pi a\kappa_F)$,
\begin{equation}
\frac{\Omega_{\rm ext}(0)}{2\kappa_F^2}\to\frac{GR^2}{2\kappa_F^3}=\frac{9\,G}{2\pi^2a^2\kappa_F^5},
\label{eq:edge}
\end{equation}
without the logarithm. The edges dominate when $\ln N\ll R^2/\Gamma\simeq0.5/(1-v)$. Perturbation theory in $c_2$
needs in addition that the edges have not yet translated the front by its width when the strip has formed,
$c_2\ll1$ at $t$ of a few $t_*$, which with Eq.~\eqref{eq:edge} means $\kappa_F^3\gg G\ln N/a^2$. Together,
\begin{equation*}
(G\ln N)^{2/3}\ll1-v\ll\frac{0.5}{\ln N}
\end{equation*}
up to factors of order one, a window that opens at large $N$. The limits $N\to\infty$ and $v\to1$ do not commute: at fixed
$v<1$ the logarithm wins as $N\to\infty$, while for $1-v$ inside this window the edges win.

Equation~\eqref{eq:edge} is the intercept of Eq.~\eqref{eq:ratio}: it was computed with two lines towards $V$, that is
for the ratio. That it equals $D_f$, the rate at which the whole profile broadens, needs the events at the edges to act
on all $k$ as a translation does. For heavy operators they do. The front of
each operator is fixed by the amplitude of its leading edge (Appendix~\ref{app:coef-direct}), so an event at either edge of the strip
changes the profile only through that amplitude, at every order of the response; on the side of $V$ this follows by
the symmetry between the operators, the exchange of $W$ and $V$ of Sec.~\ref{sec:syk-edges}, under which the front of
$V$, evolved backwards, responds to an event at its edge as the front of $W$ does at its own. The asymmetry of
Eq.~\eqref{eq:lv} concerns only where an $s$-channel event is counted, not how a front responds to it, so it changes
$\ell_V$ but not this property. Lines of relative amplitudes $a_i$ then turn the
profile $F_0(z)$ into $F_0(z[1+\sum_ia_i])$, whose term in $a_1a_2$ is $z^2\partial_z^2F_0$, the pair structure of
Eq.~\eqref{eq:kpairs}. For a light probe the edge of $V$ moves with the amplitude of each
scramblon copy, which adds a term of the order of the edges, fixed by $P(y)$ (Appendix~\ref{app:coef-direct}).

\subsection{The ratio, transients and other noise}
\label{sec:syk-other}
The incoherent mode also sets the tree value of the ratio: $\sigma_0^2=2b_2/\Delta_V$ for $W$ heavy and $V$ of dimension
$\Delta_V$, with $b_2$ the second-order field of $W$ (Appendix~\ref{app:channels}), which diverges at the boundary with
the semi-pushed class. Near that boundary the ratio settles only after the incoherent mode has relaxed, at the rate
$4\pi T-\Lambda(2\kappa_F)$. Together with the arrival of the pole at the front (Sec.~\ref{sec:coherent}) and the
approach of the field of $W$ to the front grown from the pole mode (Appendix~\ref{app:coef-direct}), this means the ratio is read a few
scrambling times after the insertion.

Thermal fluctuations of the energy density should act as a shared fluctuation (Sec.~\ref{sec:shared}):
they are of order $N^{-1/2}$ per site and frozen while the front sweeps past, and every scramblon line from $W$ to $V$
crosses the same configuration. A WKB estimate puts the resulting $D_f\propto1/N$ at most at $5\%$ of the leading-logarithmic form,
Eq.~\eqref{eq:log}, for $\ln(1/G)\ge10$ at $a=1$ and $a=\frac12$ (Appendix~\ref{app:energy}).

\section{Two-dimensional CFT and its \texorpdfstring{$T\bar T$}{TTbar} deformation}
\label{sec:cft}
In the chain the modes that host pair interactions sit at the sites, at rest, and the front meets them at $\vB$. The
CFT$_2$ of Sec.~\ref{sec:cft-def} shows the two other cases of Sec.~\ref{sec:events}: a mode that moves with the front,
$\vrel=0$, and modes that move against it [Fig.~\ref{fig:overview}(c)]. Three statements of different standing are
made. The absence of broadening in the undeformed theory is a property of the vacuum block. The broadening in the
deformed theory is derived in the sector of states continued from the vacuum. That it describes the full OTOC of the
deformed theory requires this sector to dominate, which we assume. We assume also that the continued profile of the
deformed theory keeps the tail $z\propto e^{2\pi Tu}$ of the undeformed one (Appendix~\ref{app:ttbar}), as the holographic calculation of Ref.~\cite{BCW2025} finds at leading order in $1/c$ for every value of the deformation; that is the order at which the tail is needed.

\subsection{Vacuum sector: no broadening}
\label{sec:cft-vac}
With the symmetric regularization the vacuum block of the thermal four-point function continues
to~\cite{RobertsStanford2015}
\begin{equation}
F_{\rm vac}(t,x)=\mathcal B^{\rm II}(t-x)\,\bar{\mathcal B}^{\rm I}(t+x),
\end{equation}
with the holomorphic block on the second sheet, the branch reached by the continuation to out-of-time order, and the
antiholomorphic block on the first, where it keeps its time-ordered form. The latter starts at level two, the exchange
of the stress tensor, $\bar{\mathcal B}^{\rm I}=1+O(c^{-1}e^{-4\pi T(t+x)})$, so at large $t+x$ and fixed $u=t-x$ the block tends to a
function $f_c(u)$ and
\begin{equation}
(\partial_t+\partial_x)F_{\rm vac}=O\big(c^{-1}e^{-4\pi T(t+x)}\big).
\label{eq:vac-frame}
\end{equation}
In the frame of the front nothing evolves: evolution at fixed $u$ is generated by $H-P$, which acts on the
antiholomorphic sector, where the block is trivial. A term proportional to $t\,\partial_u^2f_c$ is therefore excluded,
and the front does not broaden at any order in $1/c$ within the vacuum sector. At leading order $f_c$ has the scramblon
form, $f_c(u)=\langle e^{-yz}\rangle$~\cite{CFKLW2017} with $z\propto c^{-1}e^{2\pi Tu}$ and no background part; $y=y_Wy_V$ is the
product of independent Gamma-distributed variables of shapes $\Delta_W$ and $\Delta_V$, so that
${\rm Var}\,y/\langle y\rangle^2=1/\Delta_W+1/\Delta_V+1/\Delta_W\Delta_V$, independent of the distance traveled.
Corrections in $1/c$ change the profile as a function of $u$~\cite{FitzpatrickKaplan2016,CFKLW2017} without such growth.

This is more than the vanishing of the pair coupling: the interior of the strip and its edges are absent together.
The comparison with the chain at the bound makes the point. There the scramblon is a reparametrization of time at each
site, and each site contributes a fixed variance as the front passes over it (Sec.~\ref{sec:syk-max}). Here there is
one such mode~\cite{TuriaciVerlinde2016,HaehlRozali2018}, a function of $u$; it is drawn once and travels with the front. In
the chiral SYK chain of Ref.~\cite{ABCW2025} the same mode arises from a microscopic model, and the OTOC at leading
order depends on $x$ and $t$ only through the light-cone coordinate. Extending these statements beyond the
vacuum block requires control of the other blocks in the Regge limit, the late-time limit of the continued correlator that governs
the OTOC, which we do not have.

One may also compare the lack of broadening to two other cases. In random brickwork circuits with local Hilbert space dimension sent to infinity, the butterfly speed reaches the microcausal speed limit set by the circuit architecture. As a consequence, the diffusion constant vanishes in that limit: the variance of the front is $(1-\vB^2)\,t$, that of a walk biased by the butterfly speed~\cite{NVH2018}. Similarly, in chaotic dual-unitary circuits~\cite{BKP2019} the OTOC also expands in space as rapidly as possible~\cite{ClaeysLamacraft2020}; breaking dual unitarity weakly lowers the butterfly speed below this limit and broadens the front diffusively~\cite{RMC2023}. The commonality in these cases and the holographic CFT$_2$ is the butterfly speed approaching a fundamental state-independent speed limit.

\subsection{\texorpdfstring{$T\bar T$}{TTbar} deformation: a shared fluctuation}
\label{sec:cft-ttbar}
After the deformation a right-moving signal travels at a speed set by the energy density moving the other way, so the
front meets the thermal fluctuations of that density, and they make it wander as a whole. This can be seen in the OTOC
itself. We work in the sector of states that continue the descendants of the vacuum of the undeformed theory, for which
the deformed spectrum is known in closed form (Appendix~\ref{app:ttbar}). At large $c$ with $c\,\sigma_{T\bar T}T^2$
fixed, the energy of such a state of momentum $p$ above the deformed vacuum is
\begin{equation}
\Delta E(p)=\frac{p}{\vB}-\frac{D_f}{\vB^3}\,p^2+\dots,\qquad \vB^2=1-\frac{\pi}{3}\,c\,\sigma_{T\bar T}T^2,
\label{eq:ttbar-dE}
\end{equation}
on the branch $\vB^2>0$, which for $\sigma_{T\bar T}>0$ limits the temperature, and with a curvature coefficient,
named in anticipation of its identification below,
\begin{equation}
D_f=\frac{\pi}{6}\,c\,\sigma_{T\bar T}^2\,T^3=\frac{3(1-\vB^2)^2}{2\pi cT}.
\label{eq:ttbar-Df}
\end{equation}
The linear term sets the speed of the front and $\kappa_F=2\pi T/\vB$, while the growth rate at fixed $x$ stays
$2\pi T$~\cite{HeShu2020,BCW2025}. After the continuation to real time a factor
$e^{pu}$ that depends only on the right-moving variable $u=t-x/\vB$ is multiplied by $1+D_fxp^2/\vB^3$. The multiplier is polynomial in $p$, and acts on
the profile as a differential operator,
\begin{equation}
\delta F=\frac{D_f}{\vB^3}\,x\,\partial_u^2F_0(u).
\label{eq:ttbar-sec}
\end{equation}
This is the term that Eq.~\eqref{eq:vac-frame} excludes in the undeformed theory. With the assumed tail $z\propto e^{2\pi Tu}$, it
multiplies the term in $z^k$ by $1+\kappa_F^2D_f(x/\vB)k^2$: a shared fluctuation in the sense of
Eq.~\eqref{eq:shared}, with $c_2=2c_1=2\kappa_F^2D_fx/\vB$ growing with the distance traveled. The rate
$\Omega=2\kappa_F^2D_f$ does not depend on $\xi$, and Eq.~\eqref{eq:ratio} identifies the curvature coefficient of
Eq.~\eqref{eq:ttbar-dE} as the front diffusion constant, which justifies the name $D_f$ given to it there. It is of order $1/c$, without a logarithm, and positive for
either sign of the deformation.

Two other calculations give the same coefficient (Appendix~\ref{app:ttbar}). At first order in the deformation a
right-moving signal, a characteristic of the deformed equations of motion, has velocity $1-2\sigma_{T\bar T}\rho_L$, with $\rho_L$ the left-moving energy
density~\cite{MPY2021a,MPY2021b}, so that each left-moving excitation it crosses shifts it by an amount
proportional to its energy~\cite{CardyDoyon2022}, and meets the fluctuations of that density at relative speed $2$; its position then
wanders with ${\rm Var}\,\delta X=2\sigma_{T\bar T}^2\chi_Lt$, where $\chi_L=\pi cT^3/6$ is the susceptibility of
$\rho_L$. (At finite deformation the two sets of modes move at $\pm\vB$ in the thermal state, and the relative speed is
$2\vB$.) The estimate of energy fluctuations of Appendix~\ref{app:energy}, applied to the deformed theory, reproduces
Eq.~\eqref{eq:ttbar-Df} for any strength of the deformation. The same scattering of left- and right-movers gives
the diffusion of momentum in the deformed theory found in Ref.~\cite{MPY2021a}, which relates its absence in the
undeformed theory to the absence of propagating degrees of freedom in three-dimensional gravity.\footnote{Since energy does not diffuse, the variance of a right-moving packet grows as $\mathfrak L_{PP}t/4\chi_L$,
with $\mathfrak L_{PP}$ their momentum Onsager coefficient, defined with an integral over all times [their Eq.~(3)];
their coupling is our $\sigma_{T\bar T}$. Their closed form [their Eq.~(45), which agrees with their perturbative
Eq.~(65)] gives $\mathfrak L_{PP}=2\sigma_{T\bar T}^2\chi_L^2$ at second order in the deformation, and so a variance
that grows at the rate $\sigma_{T\bar T}^2\chi_L/2$, four times smaller than the rate $2D_f=2\sigma_{T\bar T}^2\chi_L$
of Eq.~\eqref{eq:ttbar-Df}. The Green--Kubo integral of the connected term $-4\sigma_{T\bar T}\,\delta\rho_R\delta\rho_L$
in the momentum current, which follows from the velocities above, is
$\mathfrak L_{PP}=16\sigma_{T\bar T}^2\chi_R\chi_L\int\!dt\,\delta(2t)=8\sigma_{T\bar T}^2\chi_L^2$, which gives $2D_f$.}

\subsection{Interpretation in gravity}
\label{sec:cft-bulk}
\paragraph*{The shock in three dimensions.}
In the dual description the vacuum block is the shock wave that $W$ sends along the horizon of the BTZ black
hole~\cite{ShenkerStanford2014,RobertsStanford2015}. For heavy $W$ the eikonal formula is~\cite{ShenkerStanford2015}
\begin{equation}
F=\frac{1}{(1+z)^{\Delta_V}},\qquad z=2\pi G_N\Delta_W\,e^{t-|x|},
\label{eq:btz}
\end{equation}
in units of the AdS radius and with $\beta=2\pi$, which with $c=3/2G_N$~\cite{BrownHenneaux1986} is the vacuum block. It has the scramblon
form of Eq.~\eqref{eq:scramblon}: $(1+z)^{-\Delta_V}=\langle e^{-yz}\rangle$ with $y$ Gamma distributed~\cite{GKZ2022}, the
distribution of the momentum with which the quanta of $V$ cross the horizon. In the orderings of $C$, $z$ is replaced
by $\pm iz$, a pure phase at first order, so $C\simeq\Delta_V(\Delta_V+1)z^2$ starts at second order with
$\sigma_0^2=1/\Delta_V$ (Appendix~\ref{app:ss}). The strength of the shock at transverse position $x$ depends on $t$ and
$x$ only through $t-|x|$, which is the statement $\kappa_F=2\pi T$, $\vB=1$.

\paragraph*{Why it does not broaden.}
Gravity in three dimensions has no propagating gravitons, the point made for transport in Ref.~\cite{MPY2021a}. Outside the sources the geometry is locally AdS$_3$, and the
only gravitational degrees of freedom are boundary gravitons~\cite{CotlerJensen2019,HaehlRozali2018}, the Virasoro descendants that the vacuum block sums.
Those excited by a right-moving source are right-moving: they travel with the shock, and a collision of two shocks has
nothing to radiate into. The absence of broadening at every order in $1/c$ is the statement that the shock meets
nothing as it advances. In higher dimensions the collision radiates gravitons into the bulk, which is where a pair
coupling would come from (Sec.~\ref{sec:discussion}). In the same language the chain at the bound is like a lattice of
nearly AdS$_2$ regions, each with its own reparametrization mode at rest, which the front meets one after another
(Sec.~\ref{sec:syk-max}). Bulk matter, dual to the other conformal blocks, is left out: its thermal atmosphere outside
the horizon is at rest relative to the boundary, so the shock does meet it, and whether it scatters the shock at this
order is open.

\paragraph*{The deformed theory.}
The dual of the $T\bar T$-deformed CFT at large $c$ is gravity in AdS$_3$ with mixed boundary conditions for the
metric~\cite{GuicaMonten2021}; for one sign of the deformation and without matter these can
be reinterpreted on shell as Dirichlet
conditions on a surface at finite radius~\cite{MMV2018,GuicaMonten2021}. In this description the deformed solutions are
the undeformed ones written in boundary coordinates that depend on the stress tensor \cite[Eq.~(3.5)]{GuicaMonten2021},
as in the field theory~\cite{CNT2018}. We therefore expect the shock
itself to be unchanged, and the broadening to come from the map between these coordinates and the physical ones, as
for the diffusion of momentum in Ref.~\cite{MPY2021a}: for a
right-moving ray the map involves the left-moving energy crossed along the way, carried by the boundary gravitons that move the other
way. Their thermal fluctuations, of order $c$ per unit length, make the time delay of the shock random, which is the
characteristic calculation of Sec.~\ref{sec:cft-ttbar} and gives $D_f$ of order $1/c$ at fixed
$c\,\sigma_{T\bar T}T^2$. The classical shock wave of the deformed theory is analyzed
in Refs.~\cite{BCW2025,BasuXu2026}; we have not computed the broadening in the bulk.

\section{Discussion}
\label{sec:discussion}

When the butterfly front is pole dominated, as it is near the chaos bound and already well below it, its leading edge
is carried by a pole that grows at $2\pi T$, and the pole makes the front rigid: the OTOC is a superposition of
translated copies of one front. The growth at $2\pi T$ cancels from $C$ at first order, so in the marginal class, which
contains the approach to the bound, the leading processes that translate the front are pair interactions of
scramblons. By the composition property these act uniformly in a strip of width $\propto\ln N$, which
gives the logarithm of Eq.~\eqref{eq:main}, with a coefficient set by the pair coupling alone; the edges of the strip
add model-dependent terms of order $1/N$ without it to the rate $\Omega_{\rm ext}(0)$ of Eq.~\eqref{eq:ratio}. The logarithm is therefore a statement about large $N$: it needs
$\ln N$ large compared with the edge terms. A
fluctuation shared by all scramblons, as in the $T\bar T$-deformed CFT$_2$, gives no logarithm either; and where the
mode that mediates scrambling moves with the front, as in the vacuum sector of a CFT$_2$, there is no broadening at all.
Which class a front belongs to is fixed by $\Lambda(\kappa)$ alone; on cooling, the large-$q$ SYK chain passes from
pulled, through semi-pushed, to marginal while $\lambda_L(0)$ is still well below $2\pi T$. In a chain the front near the bound is
thus neither the noisy FKPP front of weakly chaotic chains, whose branching noise cancels,
nor a wave whose shape stays fixed.

\paragraph*{Relation to Ref.~\cite{SVY2023}.}
\label{sec:svy}
Our analysis starts from the scramblon perturbation theory of SVY for the large-$q$ SYK chain. In particular, the second root $\kappa_2$ is their $\tilde P$ [their Eq.~(4.17)], and the
background part is the remainder that they found once the pole cancels from the first interaction [their
Eq.~(4.16)]. The pair interaction is their diagram (4.18), and the strip of Fig.~\ref{fig:strip} is their Eq.~(4.20).
They estimated the diagram ``very schematically'' as $Gt$ times the two-scramblon term [their Eq.~(4.21)], concluded
that the single-scramblon approximation fails at distances of order $1/G$, and expected a broadening of order
$\sqrt{t/N}$. We highlight four points in our analysis that go beyond Ref.~\cite{SVY2023}. The first is the coefficient: the three channels of Eq.~\eqref{eq:Gamma}, of which
the exchange is negative and cancels the other two at leading order at the bound. The second is the width of the strip
and its edges: the width multiplies their estimate by $L\simeq\ln N/\kappa_F$, which makes the diffusion constant of order
$(\ln N)/N$ and the broadening $\sqrt{t\ln N/N}$. The third is the reading of the correction as the translation of a rigid front. The
single-scramblon approximation then fails at $c_2\sim1$, where our expansion to first order in $c_2$ ends: the front
has moved by its own width. This is our
candidate for the simple picture that SVY asked for in place of the classical stochastic one. The fourth is the
measurement of Eq.~\eqref{eq:ratio}. In the Brownian SYK model in zero spatial dimensions SVY found the factor $e^{Gtk^2}$ for the
$k$-scramblon term and summed it into a Gaussian smearing in time. In our terms $k^2=k+k(k-1)$ is the structure of a
shared fluctuation, Eq.~\eqref{eq:shared}; the chain differs in that the pair part, $c_2$ of Eq.~\eqref{eq:kpairs}, acquires the width of the strip
and the single-line part, $c_1$, does not.

SVY mentioned two further corrections that we have not computed. One is the correction of order $Gt$ to a single
scramblon propagator, our $c_1$. We show that it carries no factor of the width of the strip
(Appendix~\ref{app:coef-rule}), that it cancels from the ratio, and that it enters the profile only as a drift
[Eq.~\eqref{eq:deltaF}]: it shifts the speed of the front by an amount of order $G$ and does not change its width,
which is the question addressed here. Its value is open. It is, however, of the same order as the edge terms, so near
the bound the drift of the front is not known even where its broadening
is. The other is the coupling of the scramblon to fluctuations of the energy density. Here we have only the estimate
of Sec.~\ref{sec:syk-other}, which treats it as a shared fluctuation of a few percent of the logarithmic term. It is
not derived from the diagrams, and part of it may already be contained in the density of pair interactions that we
compute, since the collective field includes the energy mode. The $T\bar T$-deformed CFT$_2$ is the one case in which
an effect of this kind is derived.

\paragraph*{Status of the results.}
\label{sec:checks}
The decomposition of $C$, the pure phase and $P_{\rm inel}\ge0$ are exact, and the criterion~\eqref{eq:criterion} is a lemma for
convex $\Lambda$. That $\Gamma\ge0$ follows under conditions (a)--(c) of Appendix~\ref{app:born}, and in the chain
the proof of Appendix~\ref{app:coef} confirms it. Equations~\eqref{eq:kpairs}--\eqref{eq:smear} follow from power counting at order $G$, and
Eq.~\eqref{eq:ratio} from them under the conditions of Sec.~\ref{sec:relation}. They are of first order in $c_2$;
diffusion at later times assumes that pair interactions at different places act independently. At second order in
the pair coefficient and leading logarithmic order this follows from two properties of a single scramblon line, its
ordering on the contour and its late-time form: two interactions that share a line carry the product of their weights,
which a computation in position space with all lattice momenta confirms to $3\times10^{-3}$ (to be reported
separately). Higher orders are assumed. In population waves
a strongly pushed front wanders diffusively only over times long compared with one of order $N$, before which a few particles
at its tip dominate~\cite{KMS2020}; the OTOC is a thermal average, and its expansion in $G$ has no such particles. In the chain the pair
coupling is derived in closed form and reproduced by two calculations that share none of its steps except the interleaving rule, one in position
space and one with $W$ a classical source of full strength. The edge on the side of $W$ and its closed form at the bound
come from the second of these alone, so their agreement with each other tests its numerics and not its formulation;
within that formulation the edge has been recomputed with an independent code, and its limits at the bound derived a
second time. The
edge on the side of $V$ follows from the symmetry between the operators and the tree structure of the pair term,
for heavy operators. The edges are computed for the intercept $\Omega_{\rm ext}(0)$ of the rate. That the same events broaden the profile follows from the front
of each operator being fixed by the amplitude of its leading edge, derived and checked on the side of $W$ and carried to
the side of $V$ by symmetry; for a light probe the profile at $z=1$ and the extrapolated intercept differ by an
operator-dependent term of the order of the edges, and if the single-line correction $c_1$ differs between copies
at the edges, the intercept itself changes at that order (Appendix~\ref{app:coef-direct}). The absence of broadening in the CFT$_2$ holds within the vacuum sector; the $T\bar T$ coefficient is derived from the spectrum in the
sector continued from the vacuum, whose dominance is assumed, as is the growth of its tail at $2\pi T$, and is reproduced by following a characteristic and by
the estimate of energy fluctuations (Sec.~\ref{sec:cft-ttbar}), and its interpretation in gravity is
an expectation. The pure phase and the sign of the second-order
term are also checked in the eikonal formulas of gravity (Appendix~\ref{app:ss}). The estimates of the semi-pushed
exponent and of energy fluctuations in the chain are heuristic, and the noisy-FKPP law for the pulled class at finite
temperature is an expectation (Sec.~\ref{sec:diagnostic}).

\paragraph*{Proposed tests.}
Equation~\eqref{eq:ratio} suggests a procedure for numerical studies; fronts of local chains at finite temperature
have been computed with matrix-product operators~\cite{SahuSwingle2020}. One first checks that $\ln[C/(1-F)^2]$ starts out
independent of the distance $\xi$ ahead of the front, which places the front in the marginal class. One then measures its
growth rate at several fixed $\xi$. The rate should be linear in $\xi$; its value extrapolated to the front is
$\Omega_{\rm ext}(0)$, and its slope is $\Gamma G$. A rate that does not depend on $\xi$ indicates a shared fluctuation. The slope and the
intercept need the finite-distance corrections of Sec.~\ref{sec:relation}, or a check that they are stable under changes
of the range of $\xi$; using ${\rm Im}\,F_+$ in place of $1-F$ in the ratio removes the two-scramblon correction but not the background correction, whose sign and growth Sec.~\ref{sec:relation} discusses. Near the semi-pushed boundary the background part decays slowly, and the ratio should first be checked to be flat over the range used. The signal has to be separated from the offset $\ln(1+\sigma_0^2)$, which depends on the operators and is of
order one for light operators, but which does not grow. The identification of this intercept with the broadening of the profile has an independent test: the correction to
the OTOC near the front, computed or measured directly, should have the form of Eq.~\eqref{eq:deltaF}, with $c_2$
extrapolated from the tail and the drift coefficient, which involves the unknown $c_1$, left free: the coefficient of
$\partial_\xi^2F_0$ should then be $c_2/2\kappa_F^2$. A term in the correction to $\langle y^k\rangle$ proportional to $\binom k3$ would leave
both tail coefficients unchanged and add $z^3\partial_z^3F_0$ to the profile. For heavy operators a single pair event, at order $G$, produces none, even at the edges; for a light probe one arises
at the order of the edges, with a coefficient fixed by $P(y)$ (Appendix~\ref{app:coef-direct}). The test therefore discriminates best close to the bound, where the edges dominate
the intercept. The pair structure itself can be tested with three scramblons: if only pairs interact,
$\ln(\langle y^3\rangle\langle y\rangle^3/\langle y^2\rangle^3)$ does not grow at leading logarithmic accuracy. Far ahead of the front $\langle
y^3\rangle$ appears in the third-order term of ${\rm Im}\,F_+$, above the background part when
$\Lambda(3\kappa_F)<6\pi T$, which is also the condition $\kappa_2>3\kappa_F$ for $\langle y^3\rangle$ to be finite; the size of the other third-order terms there has not been worked out.

\paragraph*{Outlook.}
Einstein gravity in $d\ge3$ boundary dimensions is the natural next case. There the pair coupling should be the
absorptive part of the eikonal phase, the bremsstrahlung of the colliding near-horizon shocks, which Shenker and
Stanford modeled as a damping of the eikonal phase~\cite{ShenkerStanford2015}; SVY pointed to the corrections of
order $G_N\ln s$, with $s$ the squared center-of-mass energy, to the eikonal approximation in the scattering of gravitons in flat space~\cite{ACV1990} as a possible
analogue of their strip diagram~\cite{SVY2023}. Coincident shocks commute in a consistent theory of
gravity~\cite{KKSZ2020}; how this constrains the pair coupling of separated shocks we have not examined. Topologically
massive gravity, AdS$_3$ gravity with a massive propagating graviton, whose shock waves and butterfly velocities are
known~\cite{ADNT2016,LiuRaju2020}, is an intermediate case between the CFT$_2$ and $d\ge3$. The front is then itself an interface with $d-2$ transverse dimensions, for a planar
source as well as for a local operator, and noise that is local in the transverse directions roughens it. For one and two
transverse dimensions weak noise is relevant for a Kardar--Parisi--Zhang interface~\cite{KPZ1986}, in two only on scales
exponential in the inverse noise strength, so the late-time behavior of a higher-dimensional front need not be
diffusion; we leave it to separate work.

Questions also remain in one dimension. Our calculation was possible because near the bound the noise is perturbative in $1/N$. The estimate
of Appendix~\ref{app:budget} shows how the classes differ: the diffusion constant is an integral over the leading edge
of a density of incoherent events times the square of the shift that each produces. In a pulled front the events are of
first order in the amplitude, the integrand grows towards the tip, and the estimate returns $N^0$. The correction is
then not small where the answer comes from, and the result, $(\ln N)^{-3}$, is not a power series in
$1/N$~\cite{BrunetDerrida1997,BDMM2006}; the failure of the single-scramblon approximation ahead of the front of the
Brownian chain is the same statement in diagrams~\cite{XuSwingle2019,SVY2023}. In the marginal class the first-order
term cancels and the integrand is flat. The integral depends only logarithmically on its upper limit, and that limit is
known: the strip ends where $V$ saturates. One diagram then gives $D_f$, as a first-order correction to a front that is
rigid at leading order. Population waves are in the same position. Fully pushed waves are treated by perturbation
theory about the deterministic front, and pulled waves need a theory of the cutoff at the tip~\cite{BHK2018,BDMM2006}.
So is scattering in QCD at high energy, where the growth of the amplitude with rapidity obeys an FKPP equation and the
interactions among the exchanged modes, the pomeron loops~\cite{IT2005}, make its front stochastic; that
front is pulled, with $\alpha_s^2$ in place of $1/N$, and its diffusion has the form $(\ln\alpha_s^{-2})^{-3}$~\cite{IMM2005,Munier2009}.

The open problems differ from class to class. In the marginal class they are a solution of the chain with both operators at full
strength, the single-line correction $c_1$, which sets the
drift of the front, and finite $q$; closer to the bound than $1-v\sim(G\ln N)^{2/3}$ the edges translate the front by
its width before the strip has formed (Sec.~\ref{sec:syk-max}), and the expansion in $c_2$ has to be summed. The
semi-pushed class needs a finite-$N$ theory of OTOC fronts (for semi-pushed population waves see
Ref.~\cite{Tourniaire2024}). In the pulled class the leading law would
follow from $\Lambda(\kappa)$ alone if the cutoff theory applies. At finite temperature that is not established: the
leading mode enters $C$ with the weight $\cos[\beta\Lambda(\kappa_*)/4]<1$, so branching is only partly incoherent. A
treatment of all temperatures would have to sum the scramblon loops with these weights.

We have followed the simplest mechanism that can broaden a front near the chaos bound, and the calculation is not
fully controlled, for the reasons listed above. Further analytic progress may be possible, but even the classical problem is hard. With
both operators at full strength the real-time equations of the large-$q$ chain become a boundary-value problem on the
folded contour, which we have not been able to solve; and away from large $q$, or at the moderate $N$ at which the
corrections are not small, there is no comparable equation to solve. The question is at the same time sharply posed.
The two inputs of Eq.~\eqref{eq:ratio} are the real and imaginary parts of a single out-of-time-order correlator, since
$C=2(F_d-{\rm Re}\,F_+)$ and, far ahead of the front, $1-F\simeq{\rm Im}\,F_+$; the time-ordered $F_d$, which differs
from one at order $G$, is measured as a reference. Both parts are accessible to interferometric
protocols~\cite{SBSH2016}. OTOCs have been measured with spatial resolution~\cite{Joshi2020,Mi2021} and at finite
temperature~\cite{Green2022}, and the growth of operator size can be probed without reversing time~\cite{QDPS2019}. The predictions are specific: a ratio
that starts out flat, grows at a rate linear in $\xi$, and has a slope $\Gamma G$, given by
Eq.~\eqref{eq:Gamma} in the large-$q$ chain. An SYK chain is a natural system in which to look: its front is
already marginal at moderate temperature, $\beta\mathcal J>5.5$ for $a=1$ in the large-$q$ limit
(Sec.~\ref{sec:diagnostic}), well before the homogeneous chain is maximally chaotic. This makes the
broadening of the butterfly front near the chaos bound an ideal target for quantum simulation: a sharp, though not fully controlled, theoretical prediction for many-body dynamics that, in general, may only be testable in that way.

\emph{Acknowledgments.} We thank Shenglong Xu, Gong Cheng, Mike Winer, and Douglas Stanford for many discussions on this problem over the years. 
We acknowledge support from the U.S. Department of Energy through GeoFlow DE-SC0019380 (S.G. and B.S.) and from
the Heising-Simons Foundation through grant 2024-4849 (B.S.). This work was accomplished in part using AI models including Claude Opus 5.5, Claude Fable 5.2, and GPT Astra 6.2. 
We posed the core question and then checked, developed, and extended the initial results in collaboration with the models.

\appendix

\section{Second-order incoherent scrambling and the sign of the pair coupling}
\label{app:born}

\subsection{Elastic and inelastic parts of the squared commutator}
In the Hilbert--Schmidt inner product $\langle A,B\rangle={\rm Tr}(A^\dagger B)$ the operators $\Psi_{1,2}$ of
Sec.~\ref{sec:bornrule} satisfy $\Psi_2=\Psi_1^\dagger$, so $\langle\Psi_1,\Psi_2\rangle={\rm Tr}\,\Psi_2^2={\rm
Tr}(\rho_\beta^{1/2}VW\rho_\beta^{1/2}VW)=F_+$ and $\|\Psi_1\|^2=\|\Psi_2\|^2=F_d$ exactly; $F_d$ is time ordered and does not grow.
Writing $\Psi_2=g\Psi_1+\Psi_\perp$ with $g=F_+/F_d$ and $\langle\Psi_1,\Psi_\perp\rangle=0$ gives Eq.~\eqref{eq:born} with
$P_{\rm inel}=\|\Psi_\perp\|^2$, the weight of $\Psi_2$ on operators orthogonal to $\Psi_1$; summed over probes, the
squared commutator measures the size of the scrambled operator~\cite{RobertsStanfordStreicher2018,QiStreicher2019,ZhangGu2023}. Its non-negativity is the
Cauchy--Schwarz inequality $|F_\pm|\le F_d$, valid for any system, temperature and pair of operators. In eikonal
language, Eq.~\eqref{eq:born} is the impact-parameter optical theorem, $2(1-{\rm Re}\,S)=|1-S|^2+(1-|S|^2)$, and $P_{\rm inel}\ge0$ is
$|S|\le1$. For the unregularized squared commutator in the thermofield double,
$C=2-2{\rm Re}\langle\psi|\psi'\rangle$ with unit vectors~\cite{RSS2015}, the same split holds with $F_d=1$.

\subsection{The coherent amplitude is a pure phase in the orderings of \texorpdfstring{$C$}{C}}
The symmetric OTOC $F(t)={\rm Tr}[\rho_\beta^{1/4}V\rho_\beta^{1/4}W(t)\rho_\beta^{1/4}V\rho_\beta^{1/4}W(t)]$ is real for Hermitian operators
and analytic in the strip $|{\rm Im}\,t|\le\beta/4$~\cite{MSS2016}. Since $W(t+i\beta/4)=\rho_\beta^{1/4}W(t)\rho_\beta^{-1/4}$, its
continuations to the edges of this analyticity strip are exactly the two orderings that enter $C$: $F(t+i\beta/4)={\rm
Tr}(\rho_\beta^{1/2}WV\rho_\beta^{1/2}WV)=F_-$, so $F_\pm(t)=F(t\mp i\beta/4)$. Consider a term of $F_d-F$ of the form
$A(x)\,e^{\lambda t}$ at fixed $x$, with real $A$ and no power-law prefactor in $t$, uniformly in the analyticity strip. It appears in
$F_d-F_\pm$ as $A\,e^{\mp i\lambda\beta/4}e^{\lambda t}$ and in $C$ with the weight $\cos(\lambda\beta/4)$. At
$\lambda=2\pi T$ the weight vanishes: the term is a pure phase, $\mp iA\,e^{2\pi Tt}$, and contributes to
$C$ only at second order~\cite{ShenkerStanford2015,BlakeLiu2021}. That the pole sits exactly at $2\pi T$ is structural
input, the zero of $\mathcal N(p)\propto\cos[\beta\lambda_L(p)/4]$ that is the pole-skipping point of the energy
channel, where the retarded correlator of the energy density is not uniquely defined~\cite{GSS2018,BLL2018,BDGL2018}; the decomposition holds for a simple pole and fails where the pole merges with
the saddle ($\kappa_F\to\kappa_*$), where terms like $t\,e^{2\pi Tt}$ appear.

Ahead of a pole-dominated front write $1-F/F_d\simeq\mathcal A(x,t)\propto e^{-\kappa_F(x-\vB t)}$ for the pole term, the
coherent amplitude, and set $F_d=1$. Then $F_\pm=1\pm i\mathcal A-\varsigma$ with $\varsigma$ real and of second order, the elastic
term in Eq.~\eqref{eq:born} is $\mathcal A^2$, and $P_{\rm inel}=2\varsigma-\mathcal A^2+O(\mathcal A^3)$ has no first-order term
from the pole. This gives Eq.~\eqref{eq:floor}, where $P_{\rm back}$ collects the real-momentum modes, $\lambda_L(p)<2\pi T$, each entering at first order with the
positive weight $\cos[\beta\lambda_L(p)/4]/\mathcal N(p)$ of Eq.~\eqref{eq:family}; their sum is dominated ahead of the front by
the background part, $\propto e^{-\kappa_2\xi}$ with $\kappa_2$ the second root of Eq.~\eqref{eq:roots}, which at
fixed $x$ grows at $\vB\kappa_2$ (Appendix~\ref{app:criterion}). This rate exceeds $2\pi T$, and by the argument above the tail enters $C$ with the weight
$\cos(\beta\lambda/4)=\cos(\pi\kappa_2/2\kappa_F)$ relative to its weight in $1-F$, which is negative for
$2<\kappa_2/\kappa_F<3$ and changes sign again at larger $\kappa_2$. Positivity refers to the real-momentum modes and to
$P_{\rm inel}$ as a whole, not to the background part alone. In the
scramblon representation, $F_\pm=\int dy\,P(y)e^{\pm iyz}$ (Sec.~\ref{sec:relation}), so $\mathcal A=\langle y\rangle z$, $2\varsigma=\langle
y^2\rangle z^2$ and $\sigma^2={\rm Var}\,y/\langle y\rangle^2$. There the sign of the background part follows for
$2<\kappa_2/\kappa_F<3$ from two elementary bounds, $C=2\langle1-\cos yz\rangle\le\langle y^2\rangle z^2$ and
$1-F\ge\langle y\rangle z-\frac12\langle y^2\rangle z^2$, which give $C/(1-F)^2\le(1+\sigma^2)[1+O(z)]$. The
background part adds to this ratio a term $\propto z^{\kappa_2/\kappa_F-2}$, larger than $z$ at small $z$, so its
coefficient is negative: near the semi-pushed boundary the ratio approaches its plateau from below
(Sec.~\ref{sec:relation}). Such a term also requires a tail of $P(y)$ heavy enough that $\langle y^3\rangle$ diverges
when $\kappa_2<3\kappa_F$: with $\langle y^3\rangle$ finite, $C=\langle y^2\rangle z^2+o(z^3)$. For the single-site large-$q$ form $(1+z)^{-2\Delta}$, which holds
when the other operator is heavy, so that only one amplitude fluctuates, $\sigma_0^2=1/(2\Delta)$ with $\Delta$ the dimension
of the light operator. In the chain the incoherent mode changes the second-order term, and $\sigma_0^2=2b_2/\Delta$ with
$b_2$ of Eq.~\eqref{eq:b2} in place of the single-site $\frac14$; it is larger and diverges at the boundary with the
semi-pushed class. In general $y=y_Wy_V$ is the product of independent amplitudes of the two
operators~\cite{GKZ2022}, and $1+\sigma^2=(1+\sigma_W^2)(1+\sigma_V^2)$; for two light operators with Gamma-distributed amplitudes, as in the
single-site form, $F$ is a confluent hypergeometric function rather than a power. Corrections of order $G$ to
the pole term can add real first-order pieces $\sim G\mathcal A$, which compete with $\sigma^2\mathcal A^2$ only where
$\mathcal A\lesssim G$, beyond the edge of the strip, $\xi\gtrsim L$. The tree value $\sigma_0^2$ sets only an initial spread of the front.

\subsection{Positivity fixes the sign of the pair coupling}
The symmetric OTOC alone does not fix the sign of $\Gamma$: a negative $\Gamma$, a negative variance of $\ln y$, is what
phase fluctuations of a complex amplitude $y$ would produce, and $F$ by itself does not exclude them. The squared
commutator does. We use: (a) the pair structure of Eq.~\eqref{eq:kpairs}, which at first
order multiplies the $k$-scramblon term by $1+\Gamma GLt\,k(k-1)/2$ and leaves the one-scramblon term unchanged (a single
scramblon has no strip correction, Appendix~\ref{app:coef-rule}), and which exponentiation, as in Appendix~\ref{app:coef}, extends to
$e^{\Gamma GLt\,k(k-1)/2}$; (b) that this form is analytic and uniform in $|{\rm Im}\,t|\le\beta/4$,
so that the continuation of the previous subsection applies to it; (c) that $\sigma^2\mathcal A^2$ dominates $P_{\rm inel}$ far ahead of
the front, in the window $G\ll\mathcal A\ll1$, which holds in the marginal class. These correspond to the pair structure
and to conditions (ii) and (iv) of Sec.~\ref{sec:applies}. On (b): for $V$ a distance $\xi$ ahead
of the front the strip width is $L+\xi=\kappa_F^{-1}\ln[1/(GRz)]$ (Appendix~\ref{app:coef}), and the continuation $t\to t\mp i\beta/4$ shifts
$\ln z$ by $\mp i\pi/2$. The exponent then acquires a phase of order $\Gamma Gt/\kappa_F$, smaller than its real part
$\Gamma GLt$ by $1/\ln N$; it only multiplies the second-order real term by a cosine close to one. An explicit
enumeration of vertex placements with the propagator phases of Ref.~\cite{SVY2023} confirms (b) at the level of the
vertices: the loop factor of the two-scramblon term does not depend on where $V$ sits on the thermal circle. Then
$\langle y\rangle$ is unchanged, $\langle y^2\rangle$ grows as $e^{\Gamma G(L_{\rm eff}+\xi)t}$ for $V$ a distance $\xi$ ahead of the point $\mathcal A=1$, and Eq.~\eqref{eq:floor} becomes
\begin{equation}
\begin{gathered}
1+\sigma^2(t)=(1+\sigma_0^2)\,e^{\Gamma G(L_{\rm eff}+\xi)t},\\
D_f=\frac{1}{2\kappa_F^2}\frac{\partial}{\partial t}\ln[1+\sigma^2]\Big|_{{\rm ext},\,\xi=0}=\frac{\Gamma GL_{\rm eff}}{2\kappa_F^2},
\end{gathered}
\label{eq:ratio_sm}
\end{equation}
which is Eq.~\eqref{eq:ratio}: far ahead of the front $C/(1-F)^2=1+\sigma^2$. Positivity, Eq.~\eqref{eq:born}, requires $\sigma^2\ge0$ at all
times. For $\Gamma<0$ this fails once $|\Gamma|GLt>\ln(1+\sigma_0^2)$. For light operators this is after the front has
spread by about its own width, where resummations of different form differ (Sec.~\ref{sec:relation}), so we do not use
this case. For heavy operators, $\sigma_0^2\propto1/\Delta\ll1$, but large compared with
$|\Gamma|GLt_*$,
it happens at $|\Gamma|GLt\simeq\sigma_0^2\ll1$, after the strip has formed, already at first order in $G$: only the first-order correction to the
two-scramblon term is needed. Since $\Gamma$ does not depend on the operators (Sec.~\ref{sec:relation}), $\Gamma\ge0$ in general, and at large $N$ a marginal front cannot
sharpen. $\Gamma=0$ is not excluded. It holds when the front meets nothing it couples to, or only
fluctuations shared by all scramblons, as in the CFT$_2$ (Sec.~\ref{sec:cft}); when the front meets independent modes
it requires a cancellation between the channels. Near the boundary with the
semi-pushed class $\Gamma\to+\infty$ (Appendix~\ref{app:coef}). Analyticity and boundedness in the same strip
of complex time also constrain the corrections to an OTOC that saturates the bound~\cite{Kundu2022}.

In eikonal language, $F_+=\langle e^{i\delta}\rangle$ and
$F_-=F_+^*=\langle e^{-i\delta^*}\rangle$ with the eikonal phase $\delta=\delta_0+\delta_2+\dots$
and $\delta_0=yz$ at tree level, the pair coupling agrees, at first order in $\Gamma GLt$, with a correction
$\propto\delta_0^2$ to the eikonal phase: $e^{-yz}\to e^{-yz+\frac12\Gamma GLt\,y^2z^2}$ reproduces the factor $1+\tfrac12\Gamma GLt\,k(k-1)$ of
the $k$-scramblon term. In the orderings of $C$, $\delta_0$ is real and the correction is imaginary, ${\rm
Im}\,\delta_2=\tfrac12\Gamma GLt\,\delta_0^2$, so the sign of $\Gamma$ is that of the absorptive part. In the Brownian SYK model in zero spatial dimensions the
positive sign comes from exchange diagrams~\cite{SVY2023}; in the pole-dominated chain the exchange survives only for
interleaved vertices and is negative, while the contact and $s$-channel terms are positive, and the sum is positive
throughout the marginal class (Appendix~\ref{app:coef}).

\subsection{Pure phase and positivity in the eikonal formulas of gravity}
\label{app:ss}
The same structure appears in the eikonal formulas of Ref.~\cite{ShenkerStanford2015}. In the BTZ black hole the
correlator with operators at imaginary times $\epsilon_i$ is
$(1-8\pi iG_N\Delta_W e^{t-|x|}/\epsilon_{13}\epsilon_{24}^*)^{-\Delta_V}$, with
$\epsilon_{ij}=i(e^{i\epsilon_i}-e^{i\epsilon_j})$ and $\beta=2\pi$ [their Eq.~(51)]. Placing $V$ at $\epsilon_1=\pi$,
$\epsilon_3=0$ and $W$ at $\epsilon_2=-\pi/2+\tau$, $\epsilon_4=\pi/2+\tau$ gives
$\epsilon_{13}\epsilon_{24}^*=-4ie^{-i\tau}$ and $(1+z\,e^{i\tau})^{-\Delta_V}$ with $z=2\pi G_N\Delta_We^{t-|x|}$: real
and decaying at $\tau=0$, a pure phase at linear order at $\tau=\pm\pi/2$, the same form as in the large-$q$ chain. Hence
$C\simeq\Delta_V(\Delta_V+1)z^2$, with elastic part $\Delta_V^2z^2$ and $\sigma_0^2=1/\Delta_V$, set here by $V$; this
is the $G_N^2e^{4\pi t/\beta}$ onset of the squared commutator noted in Ref.~\cite{ShenkerStanford2015}.

With stringy corrections the eikonal phase is a superposition of modes that grow below the bound,
$\lambda_L(k)=2\pi T[1-\varepsilon(k)]$ with $\varepsilon\propto\ell_{\rm str}^2/\ell_{\rm AdS}^2$, each multiplied by
$(e^{-i\pi/2}\ell_{\rm str}^2s/4)^{-\varepsilon(k)}$, where $\ell_{\rm str}$ is the string length and $s$ the squared
center-of-mass energy of the collision [their Eq.~(68)]. At the symmetric point $s\propto ie^{2\pi t/\beta}$ is
imaginary, which makes $1-F$ real; in the orderings of $C$, $s$ is real and the mode carries the phase
$e^{i\pi\varepsilon/2}$. A fraction $\sin(\pi\varepsilon/2)=\cos[\beta\lambda_L(k)/4]$ of it is inelastic and enters $C$
at linear order, with ${\rm Im}\,\delta\ge0$ in both orderings and the same weight as in the chain. This is consistent
with the stringy onset $C\sim N_c^{-2}\lambda_{\rm tH}^{-1/2}e^{2\pi t/\beta}$ stated in
Ref.~\cite{ShenkerStanford2015}, with $N_c$ the rank of the gauge group and $\lambda_{\rm tH}$ the 't~Hooft coupling.
We follow their Eqs.~(68) and~(70); the phase written in the text after Eq.~(70) has twice
the exponent that Eq.~(70) gives.

\section{The classes of fronts}
\label{app:budget}
\subsection{The semi-pushed estimate}

\begin{figure}[t]
\centering
\includegraphics{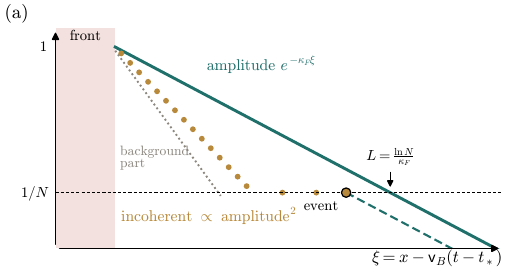}\\[2mm]
\includegraphics{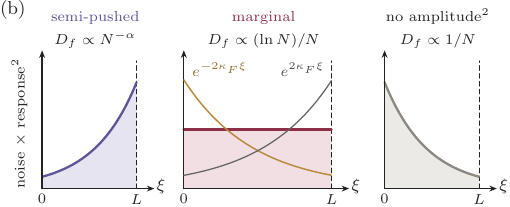}
\caption{The estimate of Eq.~\eqref{eq:Df} (sketches). (a)~Leading edge of a marginal front, logarithmic vertical axis.
The coherent amplitude (teal) decays as $e^{-\kappa_F\xi}$ and continues below $1/N$; the incoherent scrambling it
produces (ochre) starts at its square and is realized in units of $1/N$, while the background part (dotted) decays
faster. An event, one incoherently scrambled degree of freedom, launches a parallel coherent tail. (b)~The integrand of
Eq.~\eqref{eq:Df}; the shaded area is $D_f$ up to a prefactor. Semi-pushed: the far edge dominates. Marginal: flat,
$D_f\propto(\ln N)/N$. Without the amplitude-squared source: decaying, $D_f\propto1/N$.}
\label{fig:budget}
\end{figure}

For the semi-pushed class we use an estimate from population waves~\cite{BHK2018}: the front diffusion constant is the
rate of random events ahead of the front times the square of the shift that each produces. For weak noise the same
structure follows from projecting the noise onto the translation mode of the front~\cite{RCEvS2002,MSK2011}. A degree of freedom that has
been scrambled incoherently at distance $\xi$ ahead of the front launches a coherent amplitude that grows at the same
rate as the front and carries the weight $1/N$ against its tail $e^{-\kappa_F\xi}$. It therefore shifts the front by
$\kappa_F^{-1}\ln[1+e^{-\kappa_F(L-\xi)}]\simeq e^{\kappa_F\xi}/(N\kappa_F)$ for $\xi<L\simeq\ln N/\kappa_F$
[Fig.~\ref{fig:budget}(a)]. Such events occur at a rate per unit length and time of order $2\pi T\,NP_{\rm inel}(\xi)$,
and if they are independent (in lattice units)
\begin{equation}
D_f \sim \frac{2\pi T}{N\kappa_F^{2}}\int_0^{L}\! d\xi\; P_{\rm inel}(\xi)\, e^{2\kappa_F\xi}
\label{eq:Df}
\end{equation}
[Fig.~\ref{fig:budget}(b)]. The inputs are motivated by the leading correction to the single-scramblon exchange in the
chain [Eq.~(3.26) of Ref.~\cite{SVY2023}], which has the form of a density of first interactions times the square of a
response $e^{\kappa_F\xi}$, cut off at $\xi=L$. Its ratio to the single exchange is $e^{-(\kappa_2-\kappa_F)\xi}$ [their
Eq.~(4.16)], the background part of Eq.~\eqref{eq:floor} times one factor of the response. Identifying the density of
events with $P_{\rm inel}$ is heuristic. With $P_{\rm inel}\propto e^{-\kappa\xi}$,
\begin{equation}
\int_0^{L}\!d\xi\,e^{(2\kappa_F-\kappa)\xi}=\frac{N^{\,2-\kappa/\kappa_F}-1}{2\kappa_F-\kappa}.
\label{eq:budget}
\end{equation}
For the background part $\kappa=\kappa_2$. If $\kappa_2<2\kappa_F$ the far edge dominates: the noise comes from rare
events near $\xi\simeq L$, each of which shifts the front by about its width, and
$D_f\propto N^{1-\kappa_2/\kappa_F}$, as for semi-pushed waves~\cite{BHK2018,Tourniaire2024}. If $\kappa_2>2\kappa_F$ the
background part gives only $D_f\propto[N(\kappa_2-2\kappa_F)]^{-1}$, as in fully pushed waves, while the term of
Eq.~\eqref{eq:floor} that decays as $e^{-2\kappa_F\xi}$ makes the integrand flat: every distance up to $L$ contributes
equally, and $D_f\propto(\ln N)/N$. This is the counting behind the marginal class. Its coefficient is not given by
Eq.~\eqref{eq:Df}, in which $P_{\rm inel}$ would have to be read as the incoherent scrambling generated by the front
itself and not as its tree value, but by the pair coupling of Sec.~\ref{sec:marginal}. At $\kappa_2=\kappa_F$ the
estimate fails: the pulled front needs the cutoff theory of Brunet and Derrida, which gives
$(\ln N)^{-3}$~\cite{BDMM2006}.

The semi-pushed exponent is an asymptotic prediction. The weight $e^{\kappa_F\xi}$ summed over the descendants of one
event has a power-law tail with exponent $\kappa_2/\kappa_F$, so in the semi-pushed class its second moment diverges
and a variance estimate such as Eq.~\eqref{eq:Df} is not exact; the same heavy tails appear in semi-pushed population
waves~\cite{Tourniaire2024}. The exponent is still expected to be $\kappa_2/\kappa_F-1$~\cite{Tourniaire2024}. Rigorous finite-$N$ results exist for fully pushed fronts~\cite{EFHP2026}.

\subsection{The marginal-class criterion and the chaos bound}
\label{app:criterion}

\paragraph*{Lemma.} Let $\Lambda(\kappa)$ be convex with $\Lambda(0)>0$, and let $\kappa_F<\kappa_2$ be the two roots of
$\Lambda(\kappa)/\kappa=\vB$, with $\Lambda(\kappa_F)=2\pi T$. Then
\begin{equation}
\kappa_2>2\kappa_F\iff\Lambda(2\kappa_F)<2\Lambda(\kappa_F)=4\pi T .
\label{eq:lemma}
\end{equation}
\emph{Proof.} The derivative of $\Lambda(\kappa)/\kappa$ is $\Theta(\kappa)/\kappa^2$ with $\Theta=\kappa\Lambda'-\Lambda$. Since
$\Theta'=\kappa\Lambda''\ge0$ and $\Theta(0)=-\Lambda(0)<0$, $\Theta$ changes sign at most once: $\Lambda/\kappa$ decreases and then increases.
Hence $\Lambda(\kappa)/\kappa<\vB$ exactly between the two roots. So $\kappa_2>2\kappa_F$ iff $2\kappa_F$ lies between the roots, iff
$\Lambda(2\kappa_F)<2\kappa_F \vB=2\Lambda(\kappa_F)$. $\square$

The condition $\Lambda(2\kappa_F)<4\pi T$ alone implies $\kappa_F<\kappa_*$: if $\kappa_F\ge\kappa_*$, then
$\Lambda(\kappa)/\kappa$ does not decrease beyond $\kappa_F$, and $\Lambda(2\kappa_F)\ge2\Lambda(\kappa_F)$. The marginal
criterion therefore implies pole dominance, and the second root exists whenever $\Lambda(\kappa)/\kappa$ grows without
bound, as in the chain.

At a fixed point ahead of the front, the background part of the squared commutator, $\propto e^{-\kappa_2(x-\vB t)}$, grows at
$\vB\kappa_2=\Lambda(\kappa_2)$, and the criterion reads $\Lambda(\kappa_2)>4\pi T$. (In the marginal class the full $C$
is dominated far ahead by the amplitude-squared term of Eq.~\eqref{eq:floor}, which grows at exactly $4\pi T$.) For the FKPP dispersion $\Lambda(\kappa)=r+D_0\kappa^2$ the boundary
$\kappa_2=2\kappa_F$ lies at $\vB/\mathsf{v}_F=3/(2\sqrt2)$, with $\mathsf{v}_F=2\sqrt{rD_0}$, the known boundary between semi-pushed and fully
pushed population waves~\cite{BHK2018}.

\paragraph*{Why $\Lambda(\kappa_2)>2\pi T$ is allowed.} Consider the family of regularizations~\cite{TSU2018}
$F_\gamma=\tfrac12{\rm Tr}[\rho_\beta^{(1-\gamma)/2}V\rho_\beta^{\gamma/2}W\rho_\beta^{(1-\gamma)/2}V\rho_\beta^{\gamma/2}W]+(\text{reversed})$,
$0\le\gamma\le1$, where $\gamma=\tfrac12$ is the symmetric OTOC of Ref.~\cite{MSS2016} and the end points $\gamma=0,1$ pair each
$V$ with a $W$ [Fig.~\ref{fig:relation}(a,b)]. The end points give the squared commutator, $C=2F_d-F_+-F_-$ [Eq.~\eqref{eq:Cexpand}], with $F_\pm$ the orderings at
$\gamma=0,1$. In the large-$q$ chain the single-scramblon exchange gives
\begin{equation}
\begin{gathered}
F_d-F_\gamma\propto\int\!dp\;e^{ipx+\lambda_L(p)t}\,\frac{\cos[\beta\lambda_L(p)(1-2\gamma)/4]}{\mathcal N(p)},\\
\mathcal N(p)\propto\cos[\beta\lambda_L(p)/4].
\end{gathered}
\label{eq:family}
\end{equation}
At the pole $\lambda_L=2\pi T$ the residue is proportional to $\cos[\pi(1-2\gamma)/2]=\sin(\pi\gamma)$. For $0<\gamma<1$
the OTOC at fixed $x$ grows at $2\pi T$, on the bound. At $\gamma=0,1$ the residue vanishes, and the growth is set by the
saddle point or by the background part, which may exceed $2\pi T$. The theorem of Ref.~\cite{TSU2018} assumes that every
$F_\gamma$ grows as a single exponential, uniformly in $\gamma$, and concludes that the rate is then the same for all
$\gamma$ and at most $2\pi T$, with a coefficient $\propto\cos[\beta\lambda(1-2\gamma)/4]$. The pole term has this form, and
its coefficient vanishes at $\gamma=0,1$. Near the end points $F_\gamma$ is therefore a sum of two exponentials, the
premise fails, and there is no contradiction~\cite{RSS2019,LiaoGalitski2018}. Each mode
enters $C$ with the positive weight $\cos(\beta\lambda_L/4)/\mathcal N(p)$, whereas the symmetric OTOC weights it with
$1/\mathcal N(p)\propto 1/\cos(\beta\lambda_L/4)$, which has its pole exactly at the bound. At $\gamma=0,1$ the pole term is a pure phase,
$e^{\pm i\pi/2}$; this is the precise sense in which the pole is an amplitude (Appendix~\ref{app:born}).

\section{The pair coupling of the large-\texorpdfstring{$q$}{q} SYK chain}
\label{app:coef}

\subsection{Phase boundaries}
\label{app:syk}

\begin{figure}[tb]
\centering
\includegraphics{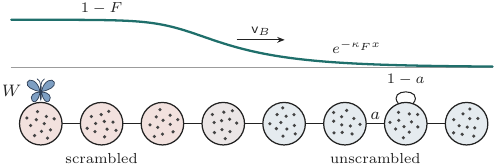}
\caption{The large-$q$ SYK chain: sites of $N$ Majorana fermions each, with on-site coupling weight $1-a$ and nearest-neighbor
weight $a$. The OTOC profile $1-F$ (teal) moves at $\vB$ with the exponential tail $e^{-\kappa_Fx}$.}
\label{fig:chain}
\end{figure}

With $\Lambda(\kappa)=2\pi vT\,\hat\Lambda(\kappa)$, $\hat\Lambda(\kappa)=\sqrt{9/4+a(\cosh\kappa-1)}-\tfrac12$, the pulled/semi-pushed
boundary is $v_*=1/\hat\Lambda(\kappa_*)$, with $\kappa_*$ the minimizer of $\hat\Lambda(\kappa)/\kappa$; it is the line at which the pole overtakes the
saddle point, the critical line of Ref.~\cite{CMS2021}. The semi-pushed/marginal boundary $v_{**}$ follows from $\hat\Lambda(2\kappa_F)=2\hat\Lambda(\kappa_F)$
at the pole, $v\,\hat\Lambda(\kappa_F)=1$. Both lines are drawn in Fig.~\ref{fig:size}(a); both decrease as the inter-site coupling $a$
grows, so stronger spatial coupling moves both boundaries to higher temperature. Figure~\ref{fig:chain} sketches the
chain.

\subsection{The strip}
By the composition property, Eq.~\eqref{eq:compose}, $z(0\to x')\,z(x'\to x)=G R\,z(0\to x)$. Put $V$ on the front of $W$, $z(0\to x)=1$.\ Here the operators have unit strength, $y=1$; otherwise each amplitude carries the strength of its operator, and $V$ is put at $\mathcal A=1$ (Sec.~\ref{sec:relation}). A
vertex that joins two scramblons from $W$ to two scramblons towards $V$ has weight $\propto z(0\to x')^2z(x'\to x)^2=
(G R)^2$, independent of its position, as long as neither propagator is saturated: $z(0\to x')<1$ (outside the
future butterfly cone of $W$) and $z(x'\to x)<1$ (outside the past butterfly cone of $V$). By the composition law the
second condition is $z(0\to x')>G R$. At fixed time the allowed region has width $L=\ln[1/(G R)]/\kappa_F
\simeq\ln N/\kappa_F$, and its area grows as $Lt$ (Fig.~\ref{fig:strip}). The two edges of the strip are the front of
$W$, which passes through $V$, and the backward front of $V$, which passes through $W$. For $V$ a distance $\xi$ ahead of
the front, $z(0\to x)<1$ and the width is $L+\xi=\kappa_F^{-1}\ln[1/(GRz)]$.

Saturation makes both edges of the strip smooth over a distance of order $1/\kappa_F$. With a saturation factor $S(z)$
for each pair of lines, the weight at fixed time depends on the position of the vertex only through $u=\ln z(0\to x')$,
and the width becomes $\kappa_F^{-1}\int du\,S(e^u)S(GRz\,e^{-u})=L+\xi+2c_{\rm e}/\kappa_F$, up to terms that vanish as
$GRz\to0$, with $c_{\rm e}=\int du\,[S(e^u)-\theta(-u)]$; for $S=e^{-z}$ the integral is $2K_0(2\sqrt{GRz})$ and
$c_{\rm e}=-\gamma_E$. The edges therefore shift $L$ by a constant and leave the slope in $\xi$ equal to one. This model takes the density of
pair interactions to be $\Gamma$ times a saturation factor. In the chain the density is computed directly
(Appendix~\ref{app:coef-direct}), and the edge correction $\ell_W$ that replaces $c_{\rm e}/\kappa_F$ is of order $1/\kappa_F$ only in
the middle of the marginal class. The corners near
the operators, where the propagators are not pure exponentials, have a fixed size and do not contribute to the growth at
fixed $\xi$. A direct integration of the weight over all vertex positions, with propagators $e^{-\kappa_F|x|}$ on both
sides of each operator and $S=e^{-z}$ or $(1+z)^{-2}$, confirms that the area grows at fixed $\xi$ at the
time-independent rate $L+\xi+2c_{\rm e}/\kappa_F$, to $10^{-5}$. This gives Eq.~\eqref{eq:slope}.

\subsection{Pair coupling, exponentiation and the smeared front}
Let $y$ be the scramblon variable of Eq.~\eqref{eq:scramblon}, the product of the amplitudes of $W$ and $V$, so that the $k$-scramblon term of $F$ is $\propto\langle
y^k\rangle z^k$, and write $Y=yz$. At one loop, that is at first order in $G$, the $k$-scramblon term receives two kinds of corrections. A self-energy of a
single line gives a correction of order $G t$ without a factor $L$ (Appendix~\ref{app:coef-rule}). A coupling between a pair of lines gives the
strip area. At leading logarithmic order, keeping only the terms proportional to the width $L$,
\begin{equation}
\langle y^k\rangle\to\langle y^k\rangle_{\rm tree}\,\exp\!\Big[\Gamma\,G L\,t\,\frac{k(k-1)}{2}\Big],
\label{eq:moments}
\end{equation}
which defines the pair coupling $\Gamma$, a rate per unit length. At first order in $\Gamma GLt$ this is
Eq.~\eqref{eq:kpairs} with $c_2=\Gamma GLt$. This is the chain analogue of the result for the Brownian SYK model in zero spatial dimensions,
$e^{2kt}\to e^{2kt}e^{G tk^2}$ of Ref.~\cite{SVY2023}. The pair coupling is a tree diagram in the presence of the
sources $W$ and $V$ (one propagator per factor $G$, one vertex per $1/G$), that is, a classical interaction of the two sources in the strip. Beyond second order we assume that couplings at different points of the strip
exponentiate independently, as in Ref.~\cite{SVY2023}; at second order this follows from the contour structure
(Sec.~\ref{sec:checks}), so the loop factor of $\ln Y$ is Gaussian with variance $\Gamma GLt$ and, because the $k=1$ term is
not corrected, mean $-\Gamma GLt/2$. In terms of the front position $x_f=\ln Y/\kappa_F$ this is a Gaussian with
variance $2D_ft$, $D_f=\Gamma GL/(2\kappa_F^2)$, centered at $-\kappa_FD_ft$, which is Eq.~\eqref{eq:smear}; with
$L\simeq\ln(1/G)/\kappa_F$ it gives Eq.~\eqref{eq:log}. The far tail $1-F\propto e^{-\kappa_F(x-\vB t)}$ is unchanged because
$\langle e^{\kappa_F X}\rangle=1$ for this Gaussian. These statements hold at leading logarithmic order; the single-line
correction of order $Gt$ shifts the drift without a factor $L$.

The sign of $\Gamma$ is fixed by positivity (Appendix~\ref{app:born}).

\subsection{Contour rule}
\label{app:coef-rule}
\begin{figure}[t]
\centering
\includegraphics{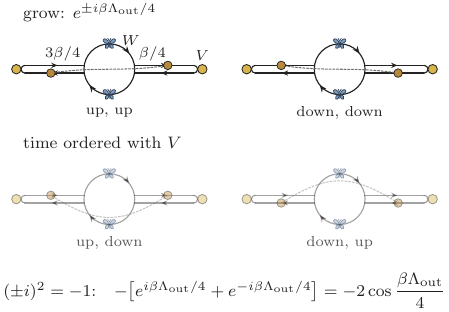}
\caption{Contour rule for the vertices of the large-$q$ chain. The contour is traversed in the direction of the arrows:
$W$ at Euclidean times $0$ and $\beta/2$, real-time folds hanging from $\beta/4$ and $3\beta/4$ with $V$ at their tips. Up
and down are the outgoing and returning branches of each fold. A bilocal vertex has one point on each fold; only (up, up)
and (down, down) grow towards $V$, and with the contour measure $(\pm i)^2=-1$ they give the weight of
Eq.~\eqref{eq:rule}.}
\label{fig:contour}
\end{figure}

We use the chain of Sec.~\ref{sec:chain-def} in the conventions of Ref.~\cite{SVY2023}, with $\mathcal J^2$ absorbed in
$e^{g}$ as there. The Euclidean action and thermal solution are
\begin{equation}
\begin{aligned}
I&=\frac{1}{2G}\sum_x\int\!\!\int d\tau_1d\tau_2\Big[\tfrac14\partial_1g_x\partial_2g_x-(1-a)e^{g_x}\\
&\qquad-a\,e^{(g_x+g_{x+1})/2}\Big],\\
e^{\g(\tau_1,\tau_2)}&=\frac{(\pi v/\beta)^2}{\cos^2[\pi v(\frac12-\frac{\tau_{21}}{\beta})]},
\end{aligned}
\label{eq:action}
\end{equation}
with $g=\g+h$; Eq.~\eqref{eq:eom} is the equation of motion of this action, continued to the real-time folds, and
Eq.~\eqref{eq:thermal} the continuation of $e^{\g}$. Take $W$ at $(0,\beta/2)$ at real time $0$ and $V$ at $(\beta/4,3\beta/4)$ at real time $t$. The real-time
folds hang from the Euclidean points $\beta/4$ and $3\beta/4$, with $V$ at their tips. A bilocal vertex
$(\tau_a,\tau_b)$ at intermediate time must have one point on each fold to couple to $W$ (Fig.~\ref{fig:contour}); we call
the branch of a fold that runs out to $V$ ``up'' and the one that returns ``down''. Of the four branch
assignments, all are out of time order with $W$ (phase $1$), but only (up, up) and (down, down) are out of time order with
anything later. For (up, down) and (down, up) the bilocal straddles the tips of the folds: one of its points precedes
$V$ on the contour and the other follows it, so the pair is time ordered with respect to $V$ and the propagator towards
$V$ does not grow. The two surviving placements carry the phases $e^{\pm i\beta\Lambda_{\rm out}/4}$ in the propagator of
Ref.~\cite{SVY2023}, where
$\Lambda_{\rm out}$ is the total growth rate of the lines the vertex emits towards later times. The contour measure is
$(\pm i)^2=-1$ for both. Each vertex therefore carries
\begin{equation}
-2\cos(\beta\Lambda_{\rm out}/4),
\label{eq:rule}
\end{equation}
the same two placements that give the factor $2\cos(\pi\varkappa/2)$, with $\varkappa=\beta\lambda/2\pi$, in the ladder identity of
Ref.~\cite{GuKitaev2019}. A vertex emitting a single pole line has $\Lambda_{\rm out}=2\pi T$ and weight zero. This
removes single-line self-energies from the strip (in agreement with the expectation of Ref.~\cite{SVY2023} that a single
scramblon receives only $G t$ corrections) and the exchange ($t$- and $u$-channel) diagrams whose later vertex
emits one line. The rule presupposes that one vertex is later than the other; two bilocal vertices that interleave on
the folds give the exchange term of Appendix~\ref{app:channels}. A vertex emitting two pole lines has weight $-2\cos\pi=2$, so the contact diagram survives (as stated in
Ref.~\cite{SVY2023}), and so does the $s$-channel diagram (Fig.~\ref{fig:channels}). For a vertex in the strip the growth rates of the incoming and outgoing lines are equal,
$\Lambda_{\rm in}=\Lambda_{\rm out}$, so attaching the phases to incoming instead of outgoing lines gives the same
result. The incoming attachment is what one finds with the real-time folds on the earlier operator, after a time
translation; it is the form used in Ref.~\cite{SVY2023}. For the strip the rule therefore does not depend on this choice.

\subsection{Normalization of the scramblon}
The quadratic action at momentum $p$ is $(1/2G)\int\!\!\int[\frac14\partial_1h\partial_2h-\frac12f(p)e^{\g}h^2]$
with $f(p)=1-a+a\cos^2(p/2)$. Its growing mode has
$\nu(\nu+1)=2f(p)$, $\lambda_L(p)=(2\pi v/\beta)\,\nu(p)$, which is Eq.~\eqref{eq:syk}, and profile $\phi_\nu=\cosh^{-\nu}(\pi v\vartheta/\beta)$
in the real-time separation $\vartheta$ of the bilocal. Green's identity on the half domain $\tau_1<\tau_2$, applied across a
slice of fixed center-of-mass time and summed over the two placements of Appendix~\ref{app:coef-rule}, fixes the propagator
$-G\,e^{\lambda_L\bar t}\phi\phi/\mathcal N(p)$ with
\begin{equation}
\mathcal N(p)=\nu\,B\!\left(\tfrac12,\nu\right)\cos\frac{\beta\lambda_L(p)}{4},\qquad \nu=\frac{\beta\lambda_L(p)}{2\pi v},
\label{eq:norm}
\end{equation}
with $B$ the Euler beta function.
In the notation of Ref.~\cite{GuKitaev2019} the prefactor equals $2t_B(\Upsilon,\Upsilon)$, with $t_B$ the branching time and $(\Upsilon,\Upsilon)$ the inner
product of vertex functions, as in the ladder identity~\cite{GuKitaev2019}. At $p=0$, $\nu=1$ and $\mathcal N(0)=2\cos(\pi v/2)$;
with $G=2q^2/N$ this reproduces Eq.~(45) of Ref.~\cite{GuKitaev2019} exactly. The pole at $\Lambda(\kappa_F)=2\pi T$,
where $\nu=1/v$, gives $z=G R\,e^{-\kappa_Fx+2\pi Tt}$ with
\begin{equation}
R=\frac{4}{\beta\Lambda'(\kappa_F)\,B(\frac12,\frac1v)/v}.
\label{eq:residue}
\end{equation}

\subsection{Contact, \texorpdfstring{$s$}{s}-channel and exchange}
\label{app:channels}
Expanding $e^{g}$ to third and fourth order, a vertex with fields of momenta $p_j$ carries
$f_n=1-a+a\prod_j\cos(p_j/2)$. Lines from $W$ carry $p=i\kappa_F$, lines towards $V$ carry $p=-i\kappa_F$, and the
$s$-channel mode carries $p=\mp2i\kappa_F$:
\begin{equation}
\begin{aligned}
f_4&=1-a+a\cosh^4\frac{\kappa_F}{2},\\
f_3&=1-a+a\cosh^2\frac{\kappa_F}{2}\cosh\kappa_F,\\
f_2&\equiv f(2i\kappa_F)=1-a+a\cosh^2\kappa_F .
\end{aligned}
\end{equation}
Each pole line has profile $\phi_{1/v}$ at the vertex, and $e^{\g}=(\pi v/\beta)^2\cosh^{-2}(\pi v\vartheta/\beta)$. The
contact diagram gives $\Gamma_{\rm contact}=R^2Qf_4$ with the overlap
$Q=\int d\vartheta\,e^{\g}\phi_{1/v}^4=(\pi v/\beta)B(\frac12,1+\frac2v)$.

In the $s$-channel the pair arriving from $W$ acts as a source $\propto e^{\g}\phi_{2/v}\,e^{4\pi T\bar t}$ for the mode
of momentum $2i\kappa_F$. This source is an eigenfunction of the retarded kernel at growth rate $\omega=4\pi T$: with
$\nu_\omega=\beta\omega/(2\pi v)=2/v$,
\begin{equation}
\Big(\frac{\omega^2}{4}-\partial_\vartheta^2\Big)\phi_{\nu_\omega}=\nu_\omega(\nu_\omega+1)\,e^{\g}\phi_{\nu_\omega},\qquad
k_R=\frac{2f_2}{\nu_\omega(\nu_\omega+1)} ,
\end{equation}
so the retarded resolvent $\sum_nK^n\mathcal G_0$, with $K$ the retarded ladder kernel of the linearized equation and
$\mathcal G_0$ the free retarded propagator, acts on it as $k_R/(1-k_R)$. Its normalization matches Eq.~\eqref{eq:norm} at the
pole $\omega\to\Lambda(2\kappa_F)$. The result is $\Gamma_s=R^2Q(f_3^2/f_2)\,k_R/(1-k_R)$. With the full retarded
propagator $\sum_nK^n\mathcal G_0$ of the incoherent mode drawn as a thick line, as in Fig.~\ref{fig:channels}, and the $f_4$ and
$f_3$ vertices as filled dots,
\begin{equation*}
\begin{split}
\frac{\Gamma_{\rm contact}+\Gamma_s}{R^2Q}&=\diag{7}+\diag{8}\\
&=f_4+\frac{f_3^2}{f_2}\,\frac{k_R}{1-k_R},
\end{split}
\end{equation*}
the first two terms of Eq.~\eqref{eq:Gamma}.

The same forced problem without the lines towards $V$ gives the second-order field of $W$, and with it the tree value of
the ratio. For $W$ heavy and $V$ a probe of dimension $\Delta_V$, $\ln F=\Delta_Vh$ with $h$ the field of $W$ at $V$, and
expanding $h$ to second order in the single exchange gives $\langle y^2\rangle/\langle y\rangle^2=1+\sigma_0^2$ with
\begin{equation}
\begin{gathered}
\sigma_0^2=\frac{2b_2}{\Delta_V},\\
b_2=\frac{f_3}{\nu_\omega(\nu_\omega+1)-2f_2}=\frac{v^2f_3}{2(2+v-v^2f_2)} .
\end{gathered}
\label{eq:b2}
\end{equation}
The single-site form $(1+z)^{-2\Delta_V}$ has $b_2=\frac14$. The $s$-channel term of Eq.~\eqref{eq:Gamma} is
$2R^2Qf_3b_2$: the incoherent mode that feeds the pair coupling also sets the tree value of the ratio, and both diverge
at $\Lambda(2\kappa_F)=4\pi T$.

The exchange diagram needs the mixed second-order field, sourced by one line from $W$ and one line towards $V$. The line
towards $V$ carries the phase $\mp i$ on the up and down branches, so the branch assignments of the two vertices enter
through
\begin{equation}
\mathcal K=\mathcal G^{\rm uu,uu}+\mathcal G^{\rm dd,dd}-\mathcal G^{\rm uu,dd}-\mathcal G^{\rm dd,uu},
\end{equation}
with $\mathcal G^{\mathsf B,\mathsf A}$ the propagator of the exchanged field from a vertex on the branches
$\mathsf A$ to one on $\mathsf B$. If one vertex is later than the other on both folds, take it to be the one on $\mathsf B$; the propagator does not depend
on its branches, $\mathcal G^{\rm uu,uu}=\mathcal G^{\rm dd,uu}$ and $\mathcal G^{\rm uu,dd}=\mathcal G^{\rm dd,dd}$, so $\mathcal K=0$; this is the zero weight of Eq.~\eqref{eq:rule}. If the two vertices
interleave, earlier on one fold and later on the other, $\mathcal K=2G\mathcal R$, with $\mathcal R$ the Riemann function of the
linearized equation, its retarded Green's function as a hyperbolic equation in the two times. It is elementary because
$e^{\g}\propto\cosh^{-2}$ is a reflectionless (P\"oschl--Teller) potential: in units $\beta=2\pi$,
$\mathcal R=1-2\sinh(vu/2)\sinh(vw/2)/[\cosh(vs_1/2)\cosh(vs_2/2)]$, with $u$ and $w$ the separations of the two vertices
along the two folds and $s_{1,2}$ the separations of their bilocal points. The exchanged line has zero momentum and the
vertex factor $f(i\kappa_F)=\nu(\nu+1)/2$, $\nu=1/v$. The interleaving region extends over a time of order one, so the
exchange is a local term per unit area of the strip, like the contact vertex. With $E=2e^{\g}$ and $s_2=s_1+u+w$ for
interleaved vertices, the integral of $\mathcal R$ against the pole profiles is
\begin{equation}
\begin{aligned}
\mathcal T&=2\!\int\!ds_1\,E\phi_{1/v}^2(s_1)\!\int_0^\infty\!\!du\!\int_0^\infty\!\!dw\;\mathcal R\,E\phi_{1/v}^2(s_2)\\
&=\frac{v(4\nu+3)B(\frac12,2\nu+2)}{(\nu+1)^2},\\
\Gamma_{\rm exchange}&=-\frac{R^2}{2}f(i\kappa_F)^2\,\mathcal T\\
&=-R^2Q\,\frac{\nu^2(2\nu+1)}{2}=-R^2Q\,\frac{2+v}{2v^3},
\end{aligned}
\end{equation}
the third term of Eq.~\eqref{eq:Gamma}.

\subsection{Properties and checks}
\begin{itemize}
\item \emph{Sign.} The exchange term is negative, but $\Gamma>0$ throughout the marginal class. To see this, set
$\nu=1/v>1$, $\eta=\sinh^2(\kappa_F/2)$ and $b=a\eta$. The pole condition $\nu(\nu+1)=2f(i\kappa_F)$ gives
$b=(\nu-1)(\nu+2)/2$, and then $f_4=1+2b+b\eta$, $f_3=1+3b+2b\eta$, and the denominator of the $s$-channel term, divided
by $v^2$, is $d=2\nu^2+\nu-f_2=3-\nu-4b\eta$. The marginal class is $d>0$, and $d<2$ always. Hence
\begin{equation}
\begin{aligned}
\frac{\Gamma}{R^2Q}&=f_4+\frac{f_3^2}{d}-\frac{\nu^2(2\nu+1)}{2}\\
&>1+2b+\frac{(1+3b)^2}{2}-\frac{\nu^2(2\nu+1)}{2}\\
&=\frac{(\nu-1)(9\nu^3+19\nu^2+8\nu-8)}{8}>0 .
\end{aligned}
\end{equation}
This agrees with what positivity requires (Appendix~\ref{app:born}), by an argument that does not use it.
\item \emph{Class boundary.} The $s$-channel term diverges when its denominator $d$ vanishes, at $\Lambda(2\kappa_F)\to4\pi T$,
which by Eq.~\eqref{eq:lemma} is the boundary $\kappa_2=2\kappa_F$ with the semi-pushed class. The incoherent mode then
lives forever, and the logarithm is expected to cross over to the power law of Eq.~\eqref{eq:budget}.
\item \emph{One ladder.} The first two terms are $R^2Q[f_4+(f_3^2/f_2)\,k_R/(1-k_R)]$, and
$f_4f_2-f_3^2=a(1-a)(\cosh\kappa_F-1)^2/4$. At $a=1$ the contact term is therefore the zeroth term of the $s$-channel
ladder, and the two together are $R^2Qf_4/(1-k_R)$: the pair turning repeatedly into the incoherent mode, with its
resonance at $\Lambda(2\kappa_F)=4\pi T$. For $a<1$ the ladder form differs from the sum of the two by at most $2\%$
for $a\ge\frac12$ and $8\%$ at $a=0.05$, the smallest value scanned (numerical scan of the marginal class).
\item \emph{Maximal chaos.} As $v\to1$, $\kappa_F\to0$, $R\to3/(\pi a\kappa_F)$ (units $\beta=2\pi$) and $Q\to8/15$, and the
three terms of the bracket tend to $1$, $\frac12$ and $-\frac32$. They cancel: at $v=1$ the pole mode at $\kappa_F=0$ is
a reparametrization of the thermal solution, which does not couple pairs. The bracket is $\frac{15}{4}(1-v)$ to leading
order, and with $\kappa_F^2\simeq6(1-v)/a$ this gives the finite limit $\Gamma\to3/(\pi^2a)$. The coefficient of the logarithm, $\Gamma/2\kappa_F$ in these units [lines in Fig.~\ref{fig:size}(b)],
therefore grows as $\kappa_F^{-1}$: the front becomes wide
and fast.
\item \emph{Validity.} The strip requires $GR\ll1$, and the pair coefficient must be small when the strip has
formed, $c_2\ll1$ at $t$ of a few $t_*$. Near $v=1$, where $R\propto\kappa_F^{-1}$ and $\Gamma$ is finite, the edges dominate $c_2$ once
$\ln N\ll R^2/\Gamma$, and with $\Gamma\kappa_F(\ell_W+\ell_V)\to R^2$ the condition $c_2\ll1$ then means $\kappa_F^3\gg(9/\pi^2a^2)\,G\ln(1/G)$. Near the semi-pushed boundary the incoherent mode must decay before
it crosses the strip: its lifetime $[4\pi T-\Lambda(2\kappa_F)]^{-1}$ must be short compared with $L/\vB\simeq\ln
N/2\pi T$, i.e. $[4\pi T-\Lambda(2\kappa_F)]\ln N\gg2\pi T$; closer to the boundary the logarithm crosses over to the power law of Eq.~\eqref{eq:budget}.
The logarithm alone requires the edges to be small compared with the width, $\ln N\gg|\kappa_F(\ell_W+\ell_V)|$
(Sec.~\ref{sec:syk-edges}); near $v=1$ this is $\ln N\gg R^2/\Gamma\simeq0.5/(1-v)$, and inside the window of
Sec.~\ref{sec:syk-max} Eq.~\eqref{eq:edge} holds instead. The pole reaches the front only after
$t_*/[1-\kappa_F\Lambda'(\kappa_F)/\Lambda(\kappa_F)]$, which at $a=1$ is $1.45\,t_*$ for $v=0.85$ and $2.4\,t_*$ at the
semi-pushed boundary, and grows without bound towards the pulled boundary ($4\,t_*$ at $v=0.65$, in the semi-pushed
class); near the semi-pushed boundary the ratio settles at its tree value only after $[4\pi T-\Lambda(2\kappa_F)]^{-1}$. At finite $N$ the logarithmic regime therefore occupies a window of $\lambda_L(0)$ inside the marginal
class, which shrinks slowly as $N$ decreases; outside it, terms of order $1/N$ without the logarithm, such as the energy
fluctuations of Appendix~\ref{app:energy}, are not parametrically small.
\item \emph{Checks against the literature.} Equation~\eqref{eq:norm} reproduces Ref.~\cite{GuKitaev2019} at $p=0$. The
contour rule reproduces the placements of the ladder identity and the two statements of Ref.~\cite{SVY2023} quoted
above. The divergence of $\Gamma$ sits at the class boundary of Appendix~\ref{app:syk}.
\end{itemize}

\subsection{Numerical check}
\label{app:coef-num}
We recomputed $\Gamma$ with three numerical steps, each replacing one step of the derivation.
(i)~Normalization from the ladder identity~\cite{GuKitaev2019} instead of Green's identity: the retarded kernel
$K_\omega=(\omega^2/4-\partial_\vartheta^2)^{-1}\,2f(p)e^{\g}$ is discretized in $\vartheta$, its leading eigenvalue $k(\omega)$
and eigenfunction are found by power iteration, $\lambda_L(p)$ follows from $k=1$, the branching time from
$t_B=-dk/d\omega$, and $\mathcal N(p)/\cos(\beta\lambda_L/4)=t_B\langle\phi,2f e^{\g}\phi\rangle$; $\Lambda'(\kappa_F)$ and the
residue $R$ follow by numerical differentiation.
(ii)~The $s$-channel from a direct finite-difference solution of the forced problem with the numerical pair source,
instead of the eigenfunction argument.
(iii)~The contour weights by explicit enumeration of the branch and ordering placements of each vertex, with the
out-of-time-order condition and the phase of the propagator of Ref.~\cite{SVY2023} implemented for arbitrary complex
times, instead of Eq.~\eqref{eq:rule}.
Step (iii) returns weight $4$ for the contact vertex, zero (to machine precision) for a vertex emitting one pole line, and
reproduces $-4\cos(\beta\Lambda_{\rm out}/4)$ for the $s$-channel; the factor $2$ relative to Eq.~\eqref{eq:rule} is a
counting convention (ordered rather than unordered placements of each bilocal vertex), common to all vertices, so the
relative weight of the contact and $s$-channel terms is unchanged. Steps (i) and (ii) reproduce the first two terms of
Eq.~\eqref{eq:Gamma} in the whole marginal class; the relative difference decreases as the square of the grid spacing
and is below $10^{-5}$ at our finest grid. The enumeration treats one vertex at a time and cannot see the interleaved
exchange. The propagator combination $\mathcal K$ of the exchange was evaluated on the discretized contour from the action alone:
it vanishes for separated vertices to $10^{-11}$, against single propagators of order $35$, and equals $2G\mathcal R$ for
interleaved ones, with a deviation that falls as the square of the grid spacing to $2\times10^{-5}$.

The full coupling was checked in position space, with none of the steps above. The lines from $W$ are the first-order
propagator summed over all real lattice momenta, without the pole approximation; the lines towards $V$ are its
continuation $t\to t\mp i\beta/4$; the second-order fields of the $s$-channel and the mixed field of the exchange are
obtained by marching the lattice equations; and the density is read in the middle of the strip, where the saddle-point
parts of the lines are below $10^{-6}$. At $(a,v)=(1,0.90)$, $(1,0.95)$, $(\frac12,0.95)$ and $(1,0.98)$ each of the
three terms agrees with its closed form to $8\times10^{-6}$ and $\Gamma$ to $(1$--$6)\times10^{-5}$, after extrapolation
in the grid spacing, which converges at second order. The sum of the first two terms alone is
$3.5$ to $20$ times the result. These checks concern the vertices. The restriction to the strip by saturation is tested on the side of $W$ in
Appendix~\ref{app:coef-direct}; beyond leading order the exponentiation is a separate input (Sec.~\ref{sec:checks}).

\subsection{Direct solution of the chain}
\label{app:coef-direct}
\emph{Weak source.} Equation~\eqref{eq:eom} is local in the two times, so with $W$ as a weak classical source on
the thermal circle it can be marched forward from data on the two time axes, using only the action and its saddle
point. On a ring of 128 sites at $\lambda_L(0)=0.85\times2\pi T$ and $a=1$ this gives, ahead of the front, the decay
rate $\kappa_F$, the growth rate $2\pi T$ and the residue $R$ of Eq.~\eqref{eq:residue} to $2\times10^{-3}$; the orderings
$F_\pm$ as the continuation of the symmetric profile through the front; the cancellation in $C$ of the first-order part
of $F_d$; the coefficient $b_2$ of Eq.~\eqref{eq:b2} to $0.1\%$, approached at the rate $4\pi T-\Lambda(2\kappa_F)$; and
$C/(1-F)^2$ flat at $1+2b_2/\Delta_V$ to $2\%$. At the front the amplitude rises from half the pole form at $1.5\,t_*$ to
$0.99$ of it at $2.4\,t_*$, as expected for the saddle point crossing the pole at $t_*/[1-\kappa_F
\Lambda'(\kappa_F)/\Lambda(\kappa_F)]=1.45\,t_*$. With the fluctuations of the collective field at $V$, the same
solution gives the contact density to $1\%$ and the $s$-channel density to $3\%$ of their closed forms, the latter
difference being the slow approach of $b_2$, and the exchange density, assembled from the propagator between interleaved vertices and the
pole sources, to $10^{-3}$; the solution with $W$ at full strength below computes it directly in the chain, with the
interleaving as input.

\emph{$W$ at full strength.} With $W$ a classical source at full strength and $V$ entering through two lines, the lines
towards $V$ in the background of $W$ differ from the equilibrium lines only through pairs of vertices whose legs
interleave in time, the structure that gives the exchange term. The correction obeys the linearized equation with a
source and can be marched sideways, towards increasing and decreasing time difference, where the equation is stable;
the field of $W$ is the nonlinear solution grown from the pure pole mode, which the solution above shows the field
of $W$ to become once the pole carries the front. At twelve points ($a=1,\frac12$; $\lambda_L(0)/2\pi T=0.76$ to $0.99$): the density of pair
interactions depends only on the single-scramblon amplitude $z$ of $W$ at the event; ahead of the front it tends to $\Gamma$ of
Eq.~\eqref{eq:Gamma} to $2\times10^{-3}$ at nine points, to $0.5\%$ at the two closest to the bound, where $\Gamma$ is a
small remainder, and to $2\%$ at $a=\frac12$, $\lambda_L(0)/2\pi T=0.80$, where the approach is still under way; it falls
as $1/z$ behind the front and is positive at all twelve points. Near the class
boundary it approaches $\Gamma$ as $z^{\kappa_2/\kappa_F-2}$, with exponents $0.328$, $0.197$, $0.425$ against
$0.329$, $0.197$, $0.428$ from the second root of Eq.~\eqref{eq:roots}. A line from an event reaches a probe at the
front multiplied by the derivative of the front profile there, so each event acts on the probe as a shift of the front.
The edge correction $\ell_W=\int d\xi\,[\rho/\Gamma-\theta(\xi)]$, with $\rho$ the density and $\xi$ the distance ahead
of the point $z=1$, is $\kappa_F\ell_W=-4.0$, $-0.08$, $+1.5$, $+5.2$, $+32$ at $\lambda_L(0)/2\pi T=0.76$, $0.85$, $0.90$,
$0.95$, $0.99$ for $a=1$, and $\Gamma\ell_W\kappa_F/R^2\to\frac23$ near the bound for both values of $a$ (Appendix~\ref{app:edge}). Near the bound most of $\ell_W$ comes from behind the front. There the density is defined after removing the static
first-order term, one line of $W$ joining two of $V$, which does not grow with the area; it is removed exactly, with the
linear solution on the same grid, and in the closed form of Appendix~\ref{app:edge} by the term $2z_1\Pi_0^2$. Explicitly, with $h$ the field of $W$, $\Pi_0$ the equilibrium line towards $V$ normalized to a pole mode of unit
amplitude and $\Pi_W$ the same line in the field of $W$, the density before this subtraction is the sum of a site term and a bond term,
\begin{equation}
\begin{split}
\rho_{\rm raw}=R^2\!\int\!d\vartheta\,2e^{\g}\big[&(1-a)(e^{h}-1)\Pi_0\Pi_W\\
&+a\,(e^{\bar h}-1)\bar\Pi_0\bar\Pi_W\big],
\end{split}
\label{eq:rho}
\end{equation}
where bars denote means over the two sites of a bond. The density is $\rho=\rho_{\rm raw}-[\rho_{\rm raw}]_{\rm lin}$, with
$[\rho_{\rm raw}]_{\rm lin}$ the part of $\rho_{\rm raw}$ of first order in the strength of $W$. Each
event is placed where the lines towards $V$ attach. The edge on the side of $V$ then follows from Eq.~\eqref{eq:lv}.
The length $\ell_s$ is a signed displacement along $\ln z$, not a distance in space: $\kappa_F\ell_s$ is the mean of
$\ln z$ at the vertex where the lines towards $V$ attach minus $\ln z$ at the vertex where the lines from $W$ meet, with
$\ln z$ taken at the center of the bond for the inter-site term. It follows from the response of the incoherent mode
of the $s$-channel to a source displaced along the direction of motion of the front, and in units $2\pi T=1$, with
$n=2/v$,
\begin{equation}
\begin{aligned}
\kappa_F\ell_s={}&\frac{(2n+1)/v-a\kappa_F\sinh2\kappa_F}{n(n+1)-2f_2}\\
&-\frac{a\kappa_F\cosh^2(\kappa_F/2)\sinh\kappa_F}{f_3},
\end{aligned}
\label{eq:ls}
\end{equation}
which tends to $\frac54$ at the bound and is negative near the boundary with the semi-pushed class. It follows from
weighting each $s$-channel event by $e^{-\lambda(u_2-u_1)}$, with $u=\ln z$ at its two vertices, which turns the source
of the incoherent mode into one of growth $2+\lambda$ and decay $(2+\lambda)\kappa_F$: with $y=v\vartheta/2$ the
identity $(-\partial_y^2+m^2-2K\,{\rm sech}^2y)\,{\rm sech}^my=[m(m+1)-2K]\,{\rm sech}^{m+2}y$ gives $-\partial_\lambda$
of the logarithm of the weight in closed form, and a direct solution of the forced problem agrees to
$1.4\times10^{-5}$. Two numerical checks
reproduce it: integrating the $s$-channel density with the source of $W$ cut off sharply behind $z=1$ gives
$\Gamma_s\ell_s$, and inserting an exponential weight in the displacement and differentiating gives $\ell_s$, both to
$10^{-2}$ or better at the parameter points tried (five and three). Together the two
edges give $\kappa_F(\ell_W+\ell_V)=-5.3$, $-0.41$, $+2.0$, $+7.5$, $+48$ at the same values of $\lambda_L(0)/2\pi T$.
An independent code, on a grid that moves with the front and extrapolated from three resolutions, gives
$\kappa_F\ell_W=-3.99$, $-0.08$, $+1.52$, $+5.18$, $+32.0$ at the same points, and agrees to $0.02$ at $a=\frac12$ for
$\lambda_L(0)/2\pi T\le0.95$; near the bound the two differ by $0.5\%$, within the accuracy of the remainder $\Gamma$,
while $\Gamma\kappa_F\ell_W/R^2$ agrees to $10^{-3}$.

\emph{Shifts and transients.} Disturbances placed on the characteristics through a point near the front of $W$ and
marched in its background end as a pure shift of the front, the same constant behind, at and ahead of it, whenever they
have a tail in the pole mode, whatever lies behind the front at launch. A disturbance confined to one site leaves no
shift, since the front outruns it; at $v=0.85$ what remains of it is below $10^{-8}$ of the shift. Beyond linear
order, we started the front from the pole mode with amplitude $\epsilon(1+a_1+a_2)$ ahead of two sites and smaller
amplitudes behind them, with $a_1=0.3$ and $a_2=0.2$: two finite disturbances started at different sites. The result is
the front grown from the pure pole mode of amplitude $\epsilon(1+a_1+a_2)$, at every probe, to $10^{-3}$ of the shift
at $16/\kappa_F$ beyond the second site and $10^{-4}$ at $20/\kappa_F$ ($v=0.85$). The amplitudes add, not the shifts:
the translation is $X=\kappa_F^{-1}\ln(1+a_1+a_2)$. This
holds at every order: the front depends only on the amplitude of its leading edge. Ahead of the front the equation is
linear about equilibrium, so that amplitude is fixed by the data there. Everything else decays in the frame of the
front, a localized disturbance at the rate $\mu=\kappa_s\vB-\Lambda(\kappa_s)$ with $\Lambda'(\kappa_s)=\vB$, and the
incoherent mode at $4\pi T-\Lambda(2\kappa_F)$, which is positive in the marginal class; the measured relaxation shows
no slower mode. Because the right side of Eq.~\eqref{eq:eom} increases with the field, the solution is monotone in the
data, which bounds the shift of any finite disturbance by those of the pole data that enclose it. At $(a,v)=(1,0.85)$,
$(1,0.95)$ and $(\frac12,0.85)$, three amplitude steps, real or imaginary, give the front of amplitude
$\epsilon(1+\sum_ia_i)$ to $3\times10^{-4}$, $10^{-13}$ and $10^{-3}$ of the shift, with the remainder decaying at the
predicted rate $\mu$. Finite disturbances started inside the nonlinear front end as the translation fixed by the tail
they add ahead, to $10^{-4}$, whatever their shape behind. The mixed second derivative of the field with respect to two
of them is $s_1s_2z^2H''$, with $s_i$ their linear shifts and $H$ the front, to $2.4\times10^{-4}$, with no term in $zH'$
and a term in $z^3H'''$ below $3\times10^{-4}$ of it. Lines of amplitudes $a_i$ therefore turn the profile into
$F_0(z[1+\sum_ia_i])$ at every order of the response, also for the imaginary amplitudes that the lines towards $V$ carry
on the two branches, since the solution is analytic in them; the term in $a_1a_2$ is $z^2\partial_z^2F_0$, the factor
$k(k-1)$ of Eq.~\eqref{eq:kpairs}, with no single-line drift.
The field of $W$ grown
from a weak source approaches this front from below: at $t=1.7\,t_*$ the density of pair interactions at the front is
$57\%$ of its asymptotic value, and an accuracy of one to two percent needs $t\approx3.5\,t_*$ ($a=1$, $v=0.85$). The
edges are therefore statements about $t\gg t_*$.

\emph{Light probes.} If the amplitude $y$ with which $V$ absorbs scramblons is distributed, each copy $e^{-yz}$ of
Eq.~\eqref{eq:mixture} is translated, but the edge of $V$ sits where $y\,z(x'\to x)=1$, so the pair coefficient of the
copy is $\Gamma Gt[L_{\rm eff}-\kappa_F^{-1}\ln(yz)]$. The correction to the profile is then
$c_1z\partial_zF_0+\frac12\Gamma Gt\langle[L_{\rm eff}-\kappa_F^{-1}\ln(yz)](yz)^2e^{-yz}\rangle$. It differs from
Eq.~\eqref{eq:deltaF} with $c_2$ read from the tail by $-(\Gamma Gt/2\kappa_F)\,\Delta m(z)\,z^2\partial_z^2F_0$, with
$\Delta m(z)=\langle(\ln y-m_2)(yz)^2e^{-yz}\rangle/\langle(yz)^2e^{-yz}\rangle$ and
$m_2=\langle y^2\ln y\rangle/\langle y^2\rangle$; in terms of $k$ it is a term $-(\Gamma Gt/\kappa_F)\binom k2(m_k-m_2)$ in
$\ln\langle y^k\rangle$, with $m_k=\langle y^k\ln y\rangle/\langle y^k\rangle$, which contains $\binom k3$. For
$F_0=(1+z/2)^{-2\Delta_V}$, the form at the bound, $\Delta m=-\ln(1+z/2)$ for every $\Delta_V$; in the chain at $z=1$
and $\Delta_V=1$, $\Delta m=-0.54$ at $\lambda_L(0)/2\pi T=0.95$ and $-1.09$ at $0.85$. For a heavy probe $\Delta m$ vanishes as $1/\Delta_V$ across its front,
which lies at $z\sim1/\Delta_V$. This assumes that the single-line correction $c_1$ is the same for every copy; at the
edges it need not be, and a dependence on $y$ would leave a term of the same order in the ratio.

\subsection{The edge at maximal chaos}
\label{app:edge}

For $v\to1$, $\kappa_F\to0$ and neighboring sites differ little, so each site is the single-site problem at $v=1$ with
the single-scramblon amplitude $z$ of $W$ as a parameter. The plateau $\Gamma/R^2$ vanishes as $\kappa_F^2$, so the edge is the
whole integral of the density, $\Gamma\ell_W\kappa_F/R^2\to\int d\ln z\,r(z)$, with $r=\rho/R^2$ in the single-site problem.

Write $\eta_a=e^{t_a}$ and $\eta_b=e^{t_b}$ for the two times of the bilocal field and scale the strength of $W$ to one. The
coefficient $w_{ab}$ of the linearized equation obeys the Liouville equation $\partial_a\partial_b\ln w_{ab}=w_{ab}$,
whose solutions are $w_{ab}=-2\Phi_a'(t_a)\Phi_b'(t_b)/(\Phi_a-\Phi_b)^2$ (Sec.~6 of Ref.~\cite{GKZ2022}). In equilibrium $\Phi_a=1+\eta_a$ and
$\Phi_b=1-\eta_b$, so $w^{(0)}_{ab}=2\eta_a\eta_b/(\eta_a+\eta_b)^2$; with $W$, $\Phi_b=1/(1+\eta_b)$ and
$w_{ab}=2\eta_a\eta_b/(\eta_a+\eta_b+\eta_a\eta_b)^2$. The field of $W$ is therefore $h=-2\ln(1+z_1)$ with $z_1=\eta_a\eta_b/(\eta_a+\eta_b)$: a
M\"obius reparametrization of one fold, $1-\eta_b\to1/(1+\eta_b)$. Every solution of the linearized equation is a variation of
$\Phi_a$ and $\Phi_b$, $\delta\Pi=\delta\Phi_a'/\Phi_a'+\delta\Phi_b'/\Phi_b'-2(\delta\Phi_a-\delta\Phi_b)/(\Phi_a-\Phi_b)$.
The equilibrium line towards $V$, $\Pi_0=2/(\eta_a+\eta_b)$, is the translation $\delta\Phi_b=1$. In the background of $W$ the
solution that reduces to $\Pi_0$ on one side of the fold is the special conformal variation $\delta\Phi_b=\Phi_b^2$,
$2(1+\eta_a)/(\eta_a+\eta_b+\eta_a\eta_b)$, and the line is the mean of it and its mirror image, the same variation of the other fold,
\begin{equation}
\Pi_W=\frac{\Pi_0+1}{1+z_1},
\end{equation}
which is the interleaved structure of the exchange term in this background. With $\vartheta=t_a-t_b$, $\chi=\cosh(\vartheta/2)$
and $z=e^{(t_a+t_b)/2}$ the linear field of $W$ at the vertex, $z_1=z/2\chi$. The density at the vertex is
$r=\int d\vartheta\,w^{(0)}_{ab}[(e^{h}-1)\Pi_0\Pi_W+2z_1\Pi_0^2]$, where the last term removes the static first-order
part, and
\begin{equation}
r(z)=\int\!d\vartheta\,\frac{10\chi^2-8\chi^4+2\chi z(3-\chi^2)+z^2}{2\chi^5(2\chi+z)^3}.
\label{eq:rz}
\end{equation}
At order $z^0$ it is $\int d\vartheta\,[5/(8\chi^6)-1/(2\chi^4)]=\frac43-\frac43=0$, the cancellation of the contact,
$s$-channel and exchange terms. Ahead of the front $r\to15\pi z/128$, behind it $r\to3\pi/(8z)$, and
$\int d\ln z\,r=\frac23$, by hand, by quadrature, and exactly with a Mellin regulator. The
density depends only on the sum of the weights of the two interleaved orderings, not on how it is split between them,
since by the symmetry $t_a\leftrightarrow t_b$ each half gives the same density. The chain at $v=0.95$, $0.99$ and $0.995$ approaches $r(z)$
[Fig.~\ref{fig:density}(b) shows the first two], and its edge term, linear in $\kappa_F^2$, extrapolates to $0.66667$.
The chain and the closed form use the same formulation, so their agreement tests the numerics, not the formulation.

In the same limit the $s$-channel term of Eq.~\eqref{eq:Gamma}, the bracket term $\frac12$ with $Q\to\frac8{15}$, tends
to $\Gamma_s=\frac4{15}R^2$, and the mean separation of its two vertices to $\kappa_F\ell_s=\frac54$. So
$\Gamma_s\kappa_F\ell_s\to\frac13R^2$, and by
Eq.~\eqref{eq:lv} the two edges give $\Gamma\kappa_F(\ell_W+\ell_V)/R^2\to2\cdot\frac23-\frac13=1$; the chain gives
$1.009$ at $v=0.99$ and $1.006$ at $0.995$.

\subsection{Energy fluctuations}
\label{app:energy}
In the thermal ensemble the energy density on each site fluctuates by order $N^{-1/2}$,
with short-range equal-time correlations. Energy diffuses, so on the scale of the front the configuration is frozen while
the front sweeps past at $\vB$. A single scramblon receives no correction that grows with the width of the strip (Appendix~\ref{app:coef-rule}), so
its sensitivity to the local energy
is spread over a region that the front crosses in a finite time. Independent contributions then add up to
${\rm Var}\,x_f\propto\vB t/N$, a contribution $D_f\propto1/N$ without a logarithm, asymptotically subleading by a
factor $1/\ln N$. Because every scramblon line from $W$ to $V$ crosses the same frozen configuration, the factor it picks
up is common to all lines, and we expect this noise to be a translation that obeys Eq.~\eqref{eq:ratio}
(Sec.~\ref{sec:syk-other}). Its
size follows in a WKB estimate, in which each line accumulates the local decay rate site by site. A local temperature shift $\delta T$ changes the exponent of each line by
$\kappa_F(1-\epsilon_T)\,\delta T/T$ per site, with $\epsilon_T=d\ln\kappa_F/d\ln T$ at fixed $\mathcal J$, since $2\pi T/\vB=\kappa_F$. With
independent sites and ${\rm Var}(\delta T/T)=1/C_{\rm site}$, $C_{\rm site}=Nc_v/q^2$ the specific heat of a site and $c_v=O(1)$ the large-$q$ specific heat per fermion in units of
$1/q^2$,
\begin{equation}
D_f^{\rm energy}=\frac{\vB(1-\epsilon_T)^2}{2C_{\rm site}} .
\end{equation}
In the large-$q$ chain, with $\ln Z/N=\frac12\ln2+(\pi v/q^2)[\tan(\pi v/2)-\pi v/4]$~\cite{MaldacenaStanford2016,Tarnopolsky2018}, $\epsilon_T$ lies between
$0.45$ and $0.50$ throughout the marginal class (nearly $\kappa_F\propto\sqrt T$), and $D_f^{\rm energy}$ is at most $5\%$ of Eq.~\eqref{eq:log}
for $\ln(1/G)\ge10$, at $a=1$ and $a=\frac12$; compared with the interior of the strip with $\ln[1/(GR)]$ in place of
$\ln(1/G)$, as in Fig.~\ref{fig:size}(b), the largest value for $v\le0.995$, the range of that figure, is $6\%$. It is smaller near the class boundary, where $\Gamma$ diverges, and
largest as $v\to1$, where its ratio to Eq.~\eqref{eq:log} tends to $1/[2\ln(1/G)]$: still smaller by the logarithm. The estimate fixes the order of magnitude: the energy correlations and the front both
vary on the scale of a site, where WKB is qualitative, and the frozen approximation is marginal, since energy
diffuses across the front width in a time of order $1/2\pi T$. An error of a few in the coefficient would not change the
conclusion. These fluctuations may be contained in part in the scramblon diagrams, since the
bilocal field includes the energy mode; the hydrodynamic effective theory on the four-fold contour of the OTOC of Ref.~\cite{BJMM2026} makes the
coupling between scramblons and energy density explicit in the maximally chaotic limit.

\section{The \texorpdfstring{$T\bar T$}{TTbar}-deformed CFT\texorpdfstring{$_2$}{2}}
\label{app:ttbar}

The statements of Sec.~\ref{sec:cft} about the deformed theory are derived here.

\subsection{Deformed spectrum and the secular term}
Quantize the Euclidean thermal cylinder along its noncompact direction. With the $W$ pair at $x=0$ and the $V$ pair at
$x>0$, translated around the circle by $\tau$, the normalized correlator is
\begin{equation}
F_E(x,\tau)=\sum_aA_a\,e^{-x\Delta E_a}\,e^{-iP_a\tau},
\end{equation}
with coefficients that depend on the operators and on the deformation but not on $x$ or $\tau$. The OTOC is the analytic
continuation of this correlator, not a sum that is assumed to converge term by term at late real time. On a circle of
circumference $\beta$ the deformed energies are~\cite{SmirnovZamolodchikov2017,CNST2016}
\begin{equation}
E_{\rm def}=\frac{\beta}{\sigma_{T\bar T}}\bigg[\sqrt{1+\frac{2\sigma_{T\bar T}E}{\beta}
+\frac{\sigma_{T\bar T}^2P^2}{\beta^2}}-1\bigg],
\label{eq:ttbar-spectrum}
\end{equation}
with $E$ and $P$ the undeformed energy and momentum; our $\sigma_{T\bar T}$ is twice the parameter $t$ of
Ref.~\cite{CNST2016}. For the states that continue the chiral descendants of the vacuum, $E=E_{\rm vac}+p$ and $P=p$
with $E_{\rm vac}=-\pi c/6\beta$ and $p=2\pi n/\beta$, the energy above the deformed vacuum is
\begin{equation}
\Delta E(p)=\frac{\beta}{\sigma_{T\bar T}}\bigg[\sqrt{\vB^2+\frac{2\sigma_{T\bar T}p}{\beta}
+\frac{\sigma_{T\bar T}^2p^2}{\beta^2}}-\vB\bigg],
\end{equation}
with $\vB^2=1-\pi c\,\sigma_{T\bar T}T^2/3$. At large $c$ with $c\,\sigma_{T\bar T}T^2$ and $p\beta$ fixed, its
expansion in $p$ is Eq.~\eqref{eq:ttbar-dE}, with $D_f$ the constant of Eq.~\eqref{eq:ttbar-Df}. The linear term gives the speed $\vB$ of the front and
$\kappa_F=2\pi T/\vB$. We assume that the growth rate at fixed $x$ is still $2\pi T$, so that the continued profile
keeps the tail $z\propto e^{2\pi Tu}$ of the undeformed theory. The spectral coefficients contain matrix elements of
the deformed operators. At first order in the deformation the Lyapunov exponent of the thermal OTOC in the
large-$c$ theory is unchanged~\cite{HeShu2020}, and in the holographic dual the shock-wave and pole-skipping calculations of Ref.~\cite{BCW2025} give $2\pi T$ and $\vB$ for every value of $c\,\sigma_{T\bar T}T^2$ at leading order in $1/c$, the order at which the tail is needed: corrections of order $1/c$ to the growth rate or to $\vB$ enter $z^k$ linearly in $k$, as a drift, and do not change $D_f$. The perturbative study of correlators in the deformed theory in Ref.~\cite{HSY2025} is at zero
temperature and does not address it. Using the exact spectrum includes the energy
shifts of the nonlinear deformation, which a double insertion of the undeformed operator would miss~\cite{HSY2025}.
After $\tau\to it$ a factor that depends only on the right-moving variable becomes $e^{pu}(1+D_fxp^2/\vB^3+\dots)$ with $u=t-x/\vB$. At this order the
multiplier is polynomial in $p$ and acts as a differential operator, which is Eq.~\eqref{eq:ttbar-sec}.
The $k$th power of $z\propto e^{2\pi Tu}$ is multiplied by $1+\kappa_F^2D_f(x/\vB)k^2$, so that
$c_2=2c_1=2\kappa_F^2D_fx/\vB$, the shared fluctuation of Eq.~\eqref{eq:shared}. At fixed $\xi$ the rate
$\Omega=2\kappa_F^2D_f$ does not depend on $\xi$, and Eq.~\eqref{eq:ratio} gives Eq.~\eqref{eq:ttbar-Df}. The
single-line part changes the spatial decay rate of the tail, $\kappa_F\to\kappa_F(1-\kappa_FD_f/\vB)$, and not the
growth rate $2\pi T$ at fixed $x$. The deformation also changes the matrix elements of the operators, and with them the
profile $F_0$; within the sector considered such changes cannot cancel the explicit growth with $x$ at fixed $u$. The
secular term is of first order, $\kappa_F^2D_fx/\vB\ll1$, and it requires a propagation time long compared with the
scrambling time, $t\gg\beta\ln c$. The result applies to the full OTOC of the deformed CFT if this sector dominates
after the deformation and the continuation, at large distance.

\subsection{Two other calculations of the coefficient}
\emph{Fluctuating characteristics.} At first order in the deformation a right-moving characteristic has velocity
$\dot X=1-2\sigma_{T\bar T}\rho_L$~\cite{MPY2021a,MPY2021b}. Since the left-moving density is a function of $x+t$, along
the undeformed ray $\delta X(t)=-\sigma_{T\bar T}\int_0^{2t}dx'\,\delta\rho_L(x',0)$. In the thermal state
$\langle\rho_L\rangle=\pi cT^2/12$ and
$\chi_L=\int dx'\,\langle\delta\rho_L(x')\delta\rho_L(0)\rangle=T^2\partial_T\langle\rho_L\rangle=\pi cT^3/6$, so for
$tT\gg1$
\begin{equation}
{\rm Var}\,\delta X=2\sigma_{T\bar T}^2\chi_L\,t=2D_ft,
\end{equation}
with $D_f$ of Eq.~\eqref{eq:ttbar-Df}. This is the wandering of a ray rather than a calculation of the OTOC; to the
extent that the front follows the ray, the smearing and the growth of the ratio are here obtained in different ways.

\emph{Energy fluctuations.} In continuum form the estimate of Appendix~\ref{app:energy} is
$D_f=\vB(1-\epsilon_T)^2/2c_V$, with $c_V$ the specific heat per unit length and
$\epsilon_T=d\ln\kappa_F/d\ln T$. The free-energy density of the deformed theory is $f_{\rm th}=(\vB-1)/\sigma_{T\bar T}$, so
$c_V=-T\partial_T^2f_{\rm th}=\pi cT/3\vB^3$, and with $\kappa_F=2\pi T/\vB$ one finds $1-\epsilon_T=-(1-\vB^2)/\vB^2$. This
gives $D_f=3(1-\vB^2)^2/2\pi cT$, which is Eq.~\eqref{eq:ttbar-Df} for any strength of the deformation. Here the
fluctuations are not frozen but move through the front, so the agreement checks the coefficient and not the picture of
Appendix~\ref{app:energy}. In the undeformed theory signals move at the speed of light in every state, and both
calculations give zero.

\bibliography{refs}
\end{document}